\documentclass[a4paper,11pt]{article}
\pdfoutput=1 

\usepackage{jcappub} 

\usepackage[T1]{fontenc} 
\usepackage{multirow}
\usepackage{verbatim}
\usepackage{subcaption}
\usepackage{tablefootnote}
\usepackage{booktabs} 
\usepackage{pdflscape}

\title{\boldmath Calibrating {\it on-site} the nuclear recoil energy scale of dark matter detectors: the ANAIS-112 case}

\author[a,b,c]{T.~Pardo,}
\author[a,b]{J.~Amaré}
\author[a,b]{J.~Apilluelo,}
\author[a,b]{S.~Bharat}
\author[a,b]{S.~Cebrián,}
\author[a,b]{D.~Cintas,}
\author[a,b]{I.~Coarasa,}
\author[a,b]{E.~García,}
\author[a]{S.~Hollick,}
\author[a,b]{M.~Martínez,}
\author[a,b]{Y.~Ortigoza,}
\author[a,b]{A.~Ortiz de Solórzano,}
\author[d]{M.~Pellicer,}
\author[a,b]{J.~Puimedón,}
\author[a,b]{M.L.~Sarsa,}
\author[a,b]{C.~Seoane}
\author[d]{{and A.~Sola}}

\affiliation[a]{Centro de Astropartículas y Física de Altas Energías (CAPA), Universidad de Zaragoza,
Pedro Cerbuna 12, 50009 Zaragoza, Spain}
\affiliation[b]{Laboratorio Subterráneo de Canfranc, Paseo de los Ayerbe s.n., 22880 Canfranc Estación,
Huesca, Spain}
\affiliation[c]{Zaragoza Logistics Center (ZLC), Avenida de Ranillas 5, edificio 5A (EXPO), planta calle, 50018 Zaragoza, Spain}
\affiliation[d]{Facultad de Ciencias, Universidad de Zaragoza,
Pedro Cerbuna 12, 50009 Zaragoza, Spain}

\emailAdd{tpardo@zlc.edu.es}
\emailAdd{japilluelo@unizar.es}
\emailAdd{amare@unizar.es}
\emailAdd{sbharat@unizar.es}
\emailAdd{scebrian@unizar.es}
\emailAdd{cintas@unizar.es}
\emailAdd{icoarasa@unizar.es}
\emailAdd{edgarcia@unizar.es}
\emailAdd{shollick@unizar.es}
\emailAdd{mariam@unizar.es}
\emailAdd{ortigoza@unizar.es}
\emailAdd{alfortiz@unizar.es}
\emailAdd{puimedon@unizar.es}
\emailAdd{mlsarsa@unizar.es}
\emailAdd{cseoane@unizar.es}

\abstract{

Uncertainties in nuclear recoil quenching factors affect the interpretation of low energy signals in dark matter searches and coherent elastic neutrino nucleus scattering experiments. Different quenching factor models can be constrained in situ, at the experiment site, through comparison of neutron calibration data with detailed simulations. We demonstrate here this approach for the ANAIS-112 experiment. ANAIS-112 operates 112.5\,kg of NaI(Tl) detectors at the Canfranc Underground Laboratory in Spain and aims to test the DAMA/LIBRA annual modulation signal using the same target material. 
The analysis of six years of data from the ANAIS-112 experiment strongly disfavours the dark matter interpretation of the long-standing annual modulation observed by DAMA/LIBRA.
The incompatibility between the ANAIS-112 and DAMA/LIBRA results is significant for dark matter interactions resulting in electron recoils. 
However, interactions producing nuclear recoils require confirming the intrinsic nature of the scintillation quenching factor for sodium and iodine recoils in NaI(Tl), or accurately determining them for each detector.
The calibration of the nuclear recoil energy scale is directly dependent upon this understanding and therefore so is then the signal interpretation for deriving exclusion limits of WIMP properties and assessing the incompatibility with DAMA/LIBRA. 
We present in this article the on-site neutron calibrations carried out in ANAIS-112 with $^{252}$Cf sources, a Geant4-based simulation developed and the validation of the simulated detector response against experimental data.
The comparison with data clearly favours sodium and iodine quenching factor models showing a decreasing behaviour towards low recoil energies, and disfavours energy-independent values, in particular those of DAMA/LIBRA.
The favoured quenching factor models are compatible with those derived from previous measurements of small crystals from the same provider as the ANAIS-112 crystals, using a monochromatic neutron beam. This agreement between two independent approaches is a strong support for the validation of the methodology followed in this work. 

}

\begin{document}
\maketitle
\flushbottom

\section{Introduction} \label{sec:intro}

Astrophysical and cosmological observations consistently indicate that dark matter (DM) constitutes about 85\% of the total matter content of the Universe. However, despite the overwhelming evidence, the fundamental nature of DM remains one of the most profound open questions in physics~\cite{ParticleDataGroup:2026mpi}.
Among the different strategies proposed,  
direct detection experiments have been searching for DM in our galaxy for almost forty years. Since the first experiments using HPGe detectors developed for neutrinoless double beta decay searches~\cite{Ahlen:1987mn}, diverse and complementary technologies have been applied, continuously improving performance and sensitivity~\cite{Billard:2021uyg}. 

In most Weakly Interacting Massive Particle (WIMP) DM models, nuclear recoils (NR) are expected to be the main signature of DM interactions, while electron recoils (ER) represent most of the background events.
Therefore, a precise understanding of the response of the detector to the energy deposited by NR is necessary for proper calibration of the region of interest (ROI) in DM searches. However, practical constraints related to the limited availability of suitable calibration sources, together with the experimental challenges associated with NR calibration measurements, often complicate this procedure. In practice, most of the DM direct detection experiments 
use X-rays and gamma rays for calibration.  
The energy calibrated using this approach is referred to as electron equivalent energy, E$_{\textnormal{ee}}$
\footnote{Given the importance of energy scales in this paper, 
electron equivalent energies will be expressed as keV$_{\textnormal{ee}}$,
while the notation keV$_{\textnormal{NR}}$ will be used when referring to NR energies. The energies of the emitted radiation (gamma-ray and X-ray lines) and the total available decay energies are given in keV.}. 

In the following, we will focus on detectors using the scintillation produced by particle interactions. In scintillators only a portion of the energy released by a recoiling particle is 
converted into scintillation, while the remainder can become trapped in long-lived excited states of the crystals or be eventually converted into lattice vibrations (quenched). Although this energy loss occurs for both ER and NR, it is considerably more pronounced for NR, owing to their much higher stopping power. This leads to saturation of the scintillation centers and enhanced non-radiative de-excitation. As a result, for a given deposited energy, a NR yields significantly less scintillation light than an ER of the same energy.
The quenching factor for a recoiling nucleus X (QF$_{\textnormal{X}}$), defined as the ratio of the scintillation light produced by an X recoil to the 
scintillation light produced by an ER of the same energy, describes this effect, $E_{\mathrm{ee}} = \mathrm{QF}_{\textnormal{X}}(E_{\mathrm{NR}})\cdot E_{\mathrm{NR}}$. The QF
can be defined not only for scintillation but also for ionization or heat measurements, being smaller than one for scintillation and ionization, while it can be larger than one when measuring the released energy converted into heat, as in bolometers\,\cite{Coron:2008zz}. Moreover, it typically strongly depends on the recoiling nucleus X properties (mass and charge) and is expected to depend on the energy. 

The determination of scintillation QFs has been a long-standing challenge in the DM direct detection field, but it is also fundamental for coherent elastic neutrino nucleus scattering (CE$\nu$NS) experiments, where a NR is also the signal searched for. 
The lack of a universal description of the scintillation response 
forces experiments using scintillators to determine the QF through dedicated calibration measurements under fast neutron irradiation. 
Two main strategies have been pursued to determine the QF. In dedicated facilities, small test crystals of similar origin to those used in the actual detectors are irradiated with quasi-monoenergetic neutron beams. Alternatively, the detectors themselves can be calibrated on-site using neutron sources, such as $^{252}$Cf, Am-Be or Y-Be. Recently, on-site calibration campaigns using quasi-monoenergetic neutron sources have become feasible due to the availability of portable commercial D-D neutron generators \cite{LZ:2024bsz}. However, this calibration capability is still not readily accessible to most experiments.
Each approach presents specific advantages and limitations. Using a monochromatic neutron source together with an array of neutron detectors at different angles enables a determination of the QF for each nuclear species at specific NR energies,  but requires small crystals to minimize multiple scattering, preventing direct measurements of the crystals used in the experiment. This limitation could be relevant if the QF depended on specific crystal properties. In addition, systematics affecting the data processing can be important and should be scrutinized. For instance, the light readout may differ from that used in the DM search, and the non-proportionality in the light yield observed in most scintillators could affect the results differently depending on the calibration procedure applied. 
In contrast, the on-site source approach allows for calibration of the actual large-mass crystals used in the experiment with the same signal readout, which is a significant advantage. However, this approach does not allow to have information on neither the recoil energy released in the detector nor isolate individual nuclear recoil contributions on an event-by-event basis. Another relevant characteristic of this approach is that the extraction of QF values relies strongly on Monte Carlo simulations, which allow us to take into account consistently the dominant multiple scattering contribution and the different nuclear species involved, but also introduce some systematics related to the nuclear data libraries used to model neutron transport and interactions. 
Despite their respective advantages and disadvantages, both approaches are complementary and are expected to provide consistent results.

The only positive hint of dark matter detection is the observation of an annual modulation in the detection rate of the $\approx$250\,kg of NaI(Tl) detectors of the DAMA/LIBRA experiment. The signal is highly statistically significant and compatible with the expected signature of DM particles 
under the standard halo model~\cite{Bernabei:2020mon,Bernabei:2026fdk}. 
Although the DAMA/LIBRA result can be interpreted as arising from a particle with a relatively large interaction cross-section with nucleons (typically of the order of $10^{-42}$--$10^{-40}$\,cm$^2$ for spin-independent interactions and $10^{-36}$--$10^{-34}$\,cm$^2$ for spin-dependent interactions), this interpretation requires assuming both a particle model for the DM and a halo model describing the velocity distribution of DM particles in the Milky Way. These two assumptions cannot, in general, be decoupled except in simplified scenarios, resulting in model dependences that affect any comparison between experimental results obtained with different target nuclei. Using the same target should remove these dependences completely, provided the detector response is fully accounted for in the comparison. The ANAIS experiment provides an independent test of the DAMA/LIBRA signal using the same detection technique and target material, thereby avoiding systematics related to model dependences in the comparison. For a recent review on all projects using sodium iodide as target and the status of the DAMA/LIBRA signal testing, see Ref.\,\citealp{Martinez:2026thh}. 

The DAMA/LIBRA collaboration determined the sodium and iodine QF in NaI(Tl) from on-site calibrations with a non-monoenergetic neutron source of \textsuperscript{252}Cf\,\cite{Bernabei:1996vj}, following previous work by Fushimi et al.\,\cite{Fushimi:1993nq}.
Their analysis fits the background-subtracted low-energy spectrum with an empirical exponential function based on Monte Carlo simulations and assuming energy-independent QFs.
The derived values were QF\textsubscript{Na}= 0.30 and QF\textsubscript{I}= 0.09 \cite{Bernabei:1996vj}\,\footnote{Neither the uncertainties associated with these QF estimates were quantified by the DAMA/LIBRA collaboration, nor the details of the procedure needed to reproduce this result provided.}, significantly higher than the most recent determinations
which consistently favor smaller, energy-dependent QFs. This discrepancy (in both normalization and energy dependence) is a dominant source of systematic uncertainty when comparing DAMA/LIBRA with other experiments, 
because it directly affects the conversion between the electron-equivalent and nuclear-recoil energy scales. 
In those cases, the main systematics in the comparison arise from the QFs because the energy region where DAMA/LIBRA finds the modulation has to be converted into the NR energy scale for any interpretation of such a signal in terms of DM interactions with detector nuclei.

Extensive research has been devoted to measuring the QFs of NaI(Tl) detectors. In particular,  
several collaborations have recently pursued dedicated measurements using 
monoenergetic neutron beams:
\begin{itemize}
\item at the Triangle Universities Nuclear Laboratory (TUNL, USA), a joint effort involving ANAIS, COSINE, and COHERENT \cite{Cintas:2024pdu,phddavid}, found consistent QF$_{\textnormal {Na}}$ across different crystals. 
However, the measurement identified significant systematics because of the non-proportionality in the light yield and then, the calibration procedure applied; 
\item the COSINE-100 collaboration at the Korea Research Institute of Standards and Science (KRISS, Korea) \cite{Lee:2024unz} has shown a clear energy dependence for QF$_{\textnormal {Na}}$ and a slighter dependence for QF$_{\textnormal {I}}$ with increasing recoil energy, with values smaller than those of DAMA/LIBRA; 

\item and, more recently, the COSINUS and COHERENT collaborations have carried out at TUNL a set of measurements with crystals having different Tl doping levels, finding that lower Tl concentrations are associated with smaller observed QF values, although the dependence is not strong \cite{Angloher:2025fnl}. 
\end{itemize}

In addition, on-site neutron calibrations have also been performed by several experiments, including ANAIS. Among them, the 
COSINUS collaboration, which will employ undoped NaI crystals as cryogenic calorimeters with simultaneous light and phonon readout, has obtained the first QF measurement at mK temperatures and thus an independent model-driven cross-check\,\cite{PhysRevD.110.043010}. However, the QF may depend on the operating conditions of the measurement, such as temperature, because the mechanisms governing light production could differ strongly \cite{McGregor:2018}. Then, the COSINUS measurement in the mK range should not be directly comparable with those carried out at room temperature.

\begin{figure}[t!]
\begin{center}
\includegraphics[width=0.8\textwidth]{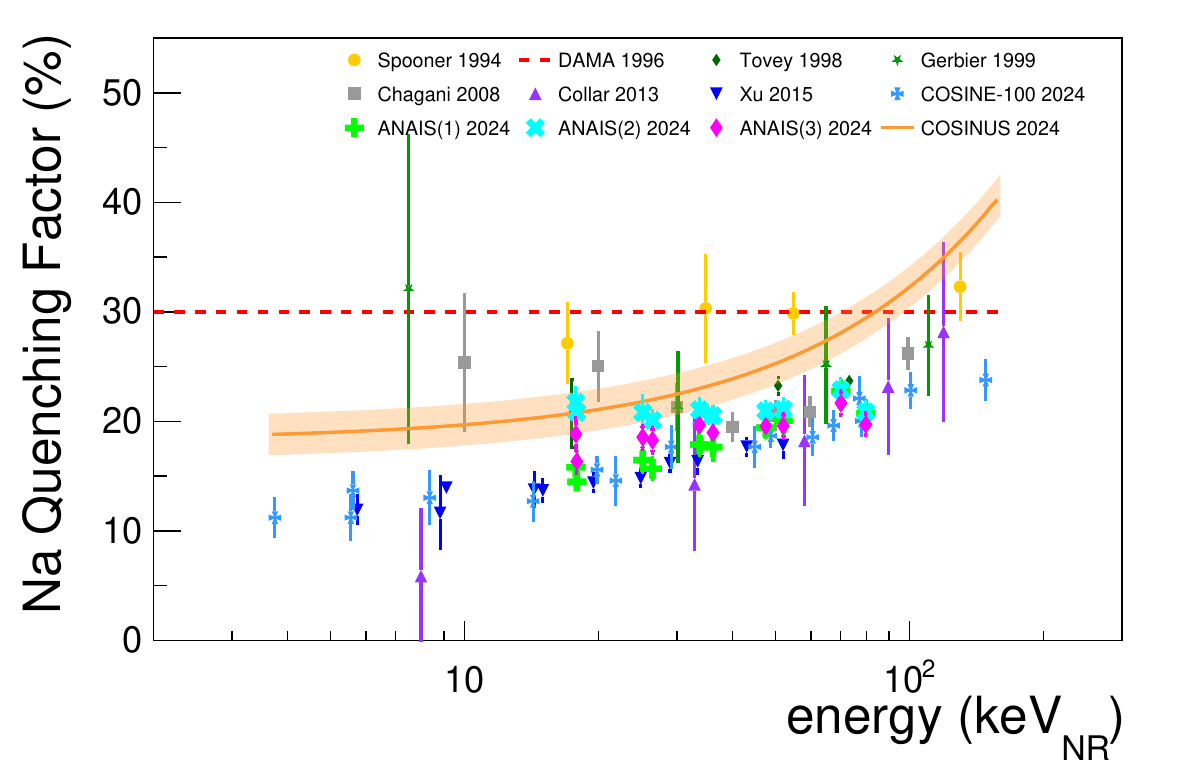}\\
\includegraphics[width=0.8\textwidth]{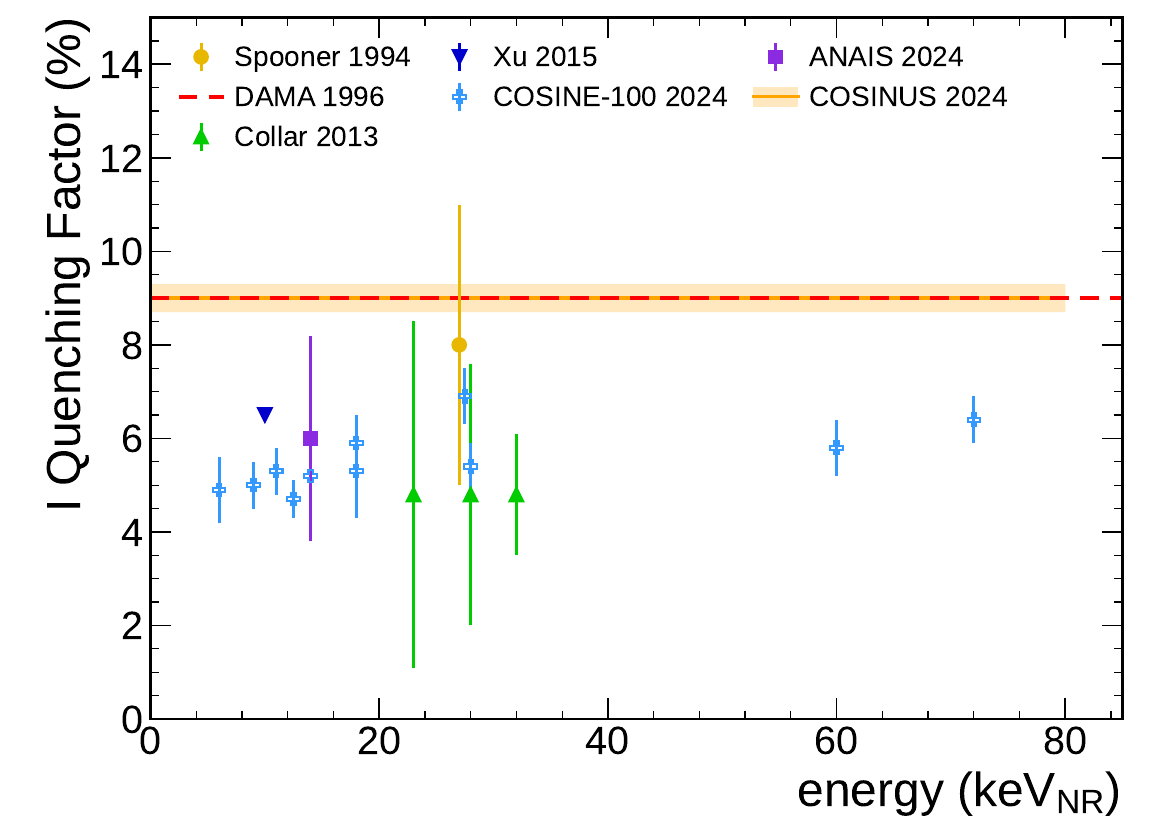}
\caption{\label{fig:NaQFcomparison} Measurements of the QF in NaI(Tl) crystals \cite{Bernabei:1996vj,Spooner,Tovey:1998ex,Gerbier:1998dm,Chagani:2008in,Collar,Xu,Lee:2024unz,Cintas:2024pdu,PhysRevD.110.043010}. Upper panel: QF\textsubscript{Na}. ANAIS(1,2,3) refers to the different calibration methods adopted, explained  in Section\,\ref{sec:TUNL}. Lower panel: QF\textsubscript{I}. }
\end{center}
\end{figure}

These recent results are set against a long history of measurements (see Figure\,\ref{fig:NaQFcomparison}): Spooner et al. \cite{Spooner}, Tovey et al. \cite{Tovey:1998ex}, Gerbier et al. \cite{Gerbier:1998dm}, Chagani et al. \cite{Chagani:2008in}, Collar \cite{Collar} and Xu et al. \cite{Xu}.
Figure\,\ref{fig:NaQFcomparison} presents the results for the QF of sodium (QF$_{\textnormal{Na}}$, upper panel) and iodine (QF\textsubscript{I}, lower panel) from the most relevant measurements, 
revealing most of them a similar trend though some discrepancies. Early measurements, including those by DAMA/LIBRA, reported higher values for QF$_{\textnormal{Na}}$~\cite{Bernabei:1996vj,Spooner,Chagani:2008in}, while the most recent measurements agree on a decreasing QF$_{\textnormal{Na}}$ towards lower nuclear recoil energies, although there is some disagreement in the energy dependence~\cite{Collar,Xu,Lee:2024unz,Cintas:2024pdu} and information is scarce at very low energies. Determining the QF$_{\textnormal{I}}$ in NaI(Tl) is particularly challenging because iodine is a heavy nucleus, leading to lower QF$_{\textnormal{I}}$ and lower-energy recoils, resulting in a limited number of precise measurements 
in the literature~\cite{Bernabei:1996vj,Spooner,Collar,Xu,Lee:2024unz,Cintas:2024pdu,PhysRevD.110.043010}.
The discrepancies in the reported QF values in NaI(Tl) in measurements at room temperature can be attributed to two main reasons. 

\begin{itemize}
    \item The QF could be an inherent material property that remains constant across different crystals, but differences in the experimental procedures applied in the QF measurements have introduced unaccounted for systematic uncertainties, leading to different results. This is supported by recent work pointing to large effect of the electron-equivalent energy calibration method applied in the QF results\,\cite{Cintas:2024pdu,phddavid}. 

    \item Alternatively, the observed differences could be genuine, suggesting that the QF varies depending on crystal quality, impurities content or growing procedure, for instance, as proposed by DAMA/LIBRA~\cite{Bernabei:1996vj,Bernabei:2013cfa}. In this case, dedicated NR energy calibrations for each NaI(Tl) detector should be planned. Recent results \cite{Angloher:2025fnl}, however, only show slight dependence of QF on the Tl content.   
\end{itemize}

To determine the QF of the ANAIS-112 crystals, a dedicated neutron calibration program has been developed within the ANAIS project. This program followed two approaches in parallel, corresponding to the methodologies mentioned previously. On the one hand, QF measurements for small NaI(Tl) crystals, similar to those used in ANAIS-112, were carried out using a monoenergetic neutron beam at TUNL.
On the other hand, neutron calibrations have been conducted on-site since 2021 using low-activity \textsuperscript{252}Cf sources at the Canfranc Underground Laboratory (LSC, Spain), which are the focus of this paper.  

The goal of this work is to report on the estimates of the QF\textsubscript{Na} and QF\textsubscript{I} of the ANAIS-112 crystals, obtained by comparing experimental data with dedicated and detailed simulations of the neutron source used and the full experimental set-up. However, in parallel and beyond the scope of this article, the neutron calibration program has provided a population of WIMP-like signal events, which will serve as the training sample in the machine learning–based filtering protocol, and  will allow the evaluation of the event selection efficiency for NR-dominated bulk scintillation events to be applied in the dark matter search.
Section\,\ref{sec:set-up} introduces the ANAIS-112 experiment, and 
Section\,\ref{sec:neutronCALprogram} presents the neutron calibration program developed within ANAIS-112. 
Section\,\ref{sec:TUNL} summarizes the main results of the measurements of QF\textsubscript{Na} and QF\textsubscript{I} conducted at TUNL for small crystals from the same ANAIS-112 crystals provider, one of them from the same ingot\,\cite{Cintas:2024pdu}. They will be relevant inputs for the simulation described in Section\,\ref{sec:neutronsim},  whose output will be compared with the experimental data.
Section\,\ref{sec:neutronData} outlines the objectives, measurement schedule, and procedure of the on-site calibration program , as well as the strategy for filtering bulk-scintillation events down to the threshold for the neutron population.
Section\,\ref{sec:neutronsim} 
describes the different QF models to be introduced in the simulation. Section\,\ref{sec:comparison} presents the comparison between data and simulation. Finally, conclusions are drawn in Section\,\ref{sec:conclusions}. Appendix\,\ref{app:Geant4libcomparison} examines  
the effect of using different Geant4 neutron physics libraries, and Appendix\,\ref{app:I128prod} the adjustment of the $^{128}$I capture cross-section, which was found to be necessary.

\section{The ANAIS-112 experiment}\label{sec:set-up}

The ANAIS-112 experiment \cite{Amare:2022ncr,coarasa:2018qzs} was proposed to check the DAMA/LIBRA result \cite{Bernabei:2020mon} using the same target and technique but following an independent experimental approach, which could help understand possible systematic effects providing explanations other than DM for the modulation observed. ANAIS-112 has not observed any modulation in the data corresponding to 1.5, 3 and 6 years of measurement \cite{amare:2019jul,Amare:2021yyu,amare2025towards}.

The ANAIS-112 experiment took data at the LSC from August 2017 until January 2026. It consists of 112.5\,kg of NaI(Tl) distributed in nine modules, each with a mass of 12.5\,kg. The crystals are cylindrical in shape, with dimensions of 6.03\,cm in radius and 29.85\,cm in length, and were manufactured by Alpha Spectra Inc. in Colorado (USA). 
The crystals are coated with Teflon film and housed in OFE copper. Each end of the crystals are coupled to an optical window (3 inches of diameter) made of synthetic quartz using a silicone pad as the coupling medium. The window is then coupled to a highly efficient\footnote{Quantum Efficiency exceeding 33\% at 420\,nm.} Hamamatsu R12669SEL2 Photomultiplier Tube (PMT) with optical grease.
The modules were arranged in a 3~$\times$~3 configuration and shielded by a combination of 10\,cm of archaeological lead, 20\,cm of low-activity lead and an anti-radon box continuously flushed with radon-free nitrogen gas to prevent the entrance of airborne radon inside the lead shielding. 
Additionally, a muon veto system composed of 16 plastic scintillators covers the top and four sides of the shielding, followed by 40\,cm of polyethylene bricks and water tanks serving as a neutron moderator. Further technical details of the experimental set-up of ANAIS-112 can be found in \cite{Amare:2018sxx}.

The low energy calibration and the monitoring of the detector gain are performed every two weeks by exposing all modules simultaneously to external $^{109}$Cd sources, which are introduced inside the shielding through a radon-free tube and placed in front of a Mylar window in the copper housing of each module. Because of the low penetration of the low-energy radiation, these calibrations provide a population of scintillation events in the NaI(Tl) crystal produced by electron recoils located close to the crystal surface\footnote{The mean free path of 22\,(88)\,keV photons in NaI(Tl) is $\approx$ 0.16\,(1.1)\,mm.}. This population, together with very low-energy events from $^{22}$Na and $^{40}$K, internal contaminants bulk-distributed, identified by the coincidence with a high-energy gamma in a second module, is used to validate the event selection procedures. 

The ANAIS-112 electronics are based on a standard VME architecture. For each PMT, the anode signal is split into three branches: a fast trigger branch, based on a constant-fraction discriminator (CFD); a low-energy branch, sampled by a waveform digitizer (MATACQ CAEN V1729A); and a high-energy branch, processed by a charge-to-digital converter (QDC). Low-energy waveforms are recorded at a sampling rate of 2\,GS/s over a 1260\,ns acquisition window (2520 samples), with a dynamic range of 1\,V and a vertical resolution of 14 bits (with the least significant bit equivalent to 0.06~mV at the digitizer input). Each triggered event carries a dead time of approximately 4.5~ms, dominated by data transfer to the acquisition PC and module rearming.

The trigger is configured at single-photoelectron (phe) level and remained stable throughout data taking. At the module level, a trigger is generated by the logical AND coincidence of the two PMT signals within a 200\,ns window. The main acquisition trigger then results from the logical OR of the nine individual module triggers within a 1\,$\mu$s window. The trigger efficiency remains above 98\% down to 1\,keV\textsubscript{ee}, decreasing below this energy due to the reduced photoelectron statistics. During offline analysis, the pulse trigger position is determined for each waveform by applying a threshold above the baseline.

To overcome dead time effects and improve the rejection of anomalous noise events, a parallel acquisition system, ANOD (Anais NO Dead time DAQ), has been implemented alongside the standard DAQ. ANOD employs a 32 channel CAEN VX2730 digitizer sampling at 500\,MS/s, with an acquisition window of 8000\,ns, substantially wider than that of ANAIS DAQ. This extended window allows recording the full pulse tail, including afterpulses. Data are transferred asynchronously via USB~3.0, enabling continuous, dead-time-free operation. ANOD shares the same trigger signal as the standard system, with both DAQs synchronized to a common clock, enabling a direct event-by-event correspondence between the two datasets.

Digitized waveforms are analysed offline to reconstruct the energy and other pulse parameters of each event, particularly relevant for pulse shape analysis (PSA). Low-energy spectra are built by integrating the summed PMT waveforms within an integration window (typically 1\,$\mu$s), while a dedicated peak-finding algorithm identifies individual peaks in each PMT trace, associated to the individual photoelectrons that can be distinguished in low-energy events. The most relevant analysis parameters are:

\begin{itemize}
    \item $n_0$, $n_1$: the number of peaks identified in each PMT trace;
    \item $\mu_p$: the amplitude-weighted mean of the times of the peaks identified in the summed pulse combining the two PMT signals, where $A_i$ and $t_i$ are the amplitude and time position in the trace of the $i$-th identified peak, respectively
    \begin{equation}
        \mu_p = \frac{\sum_i A_i\, t_i}{\sum_i A_i}\,;
    \end{equation}
    \item $\mu_\textnormal{ANOD}$ is defined as $\mu_p$ but using the full ANOD acquisition window;
    \item $P_1$: the fractional light collected in a (100--600)\,ns window after the pulse onset with respect to the light collected in the (0--600)~ns window for the summed pulse combining the two PMT signals, either in ANAIS DAQ or ANOD;
    \item $PSV$: The Pulse Shape Variable (PSV) is a bi-parametric discriminator defined from the combined correlation of two pulse-shape parameters, $P_1$ and $\log(\mu_p)$. The PSV enables the application of a geometric selection cut, represented by an ellipsoidal region in the $P_1$--$\log(\mu_p)$ parameter space, effectively suppressing fast events such as Cherenkov-induced signals, random dark-current coincidences, and long-lasting phosphorescence events. Events are classified as valid bulk scintillation candidates when $\mathrm{PSV}<3$, a threshold typically chosen to ensure an acceptance efficiency of approximately $77.7\%$ in the energy range  (1--2)~keV\textsubscript{ee} in the population of $^{22}$Na and $^{40}$K events\,\cite{Amare:2018sxx}.
\end{itemize}

\begin{figure}[t!]
\begin{center}
\includegraphics[width=1.\textwidth]{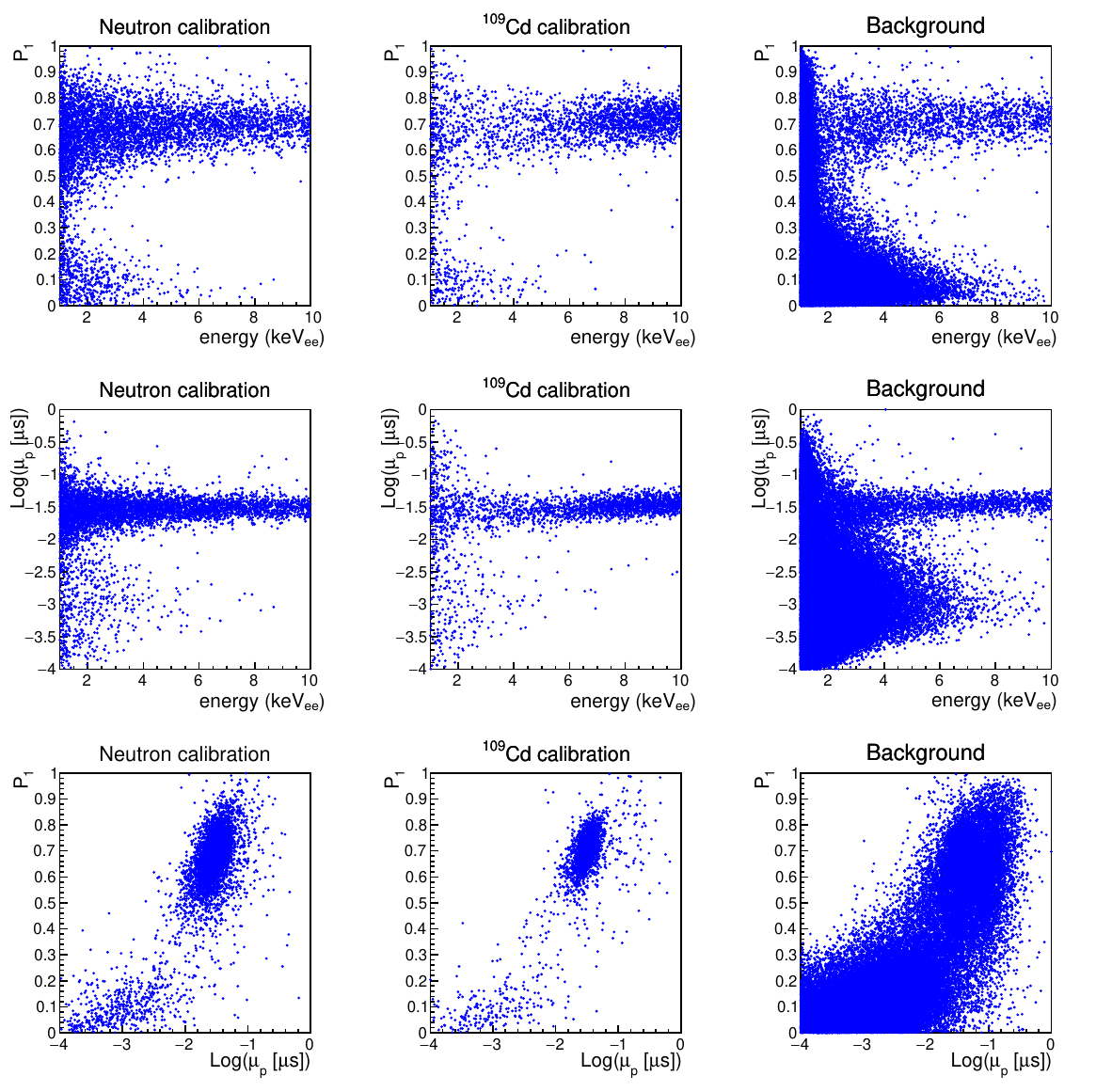}
\caption{\label{fig: $P_1$ muPSVar} Distribution of two representative PSA parameters and their combination showing events in the (1--10)\,keV$_{\textnormal{ee}}$ energy range: $P_1$ as a function of energy (upper panels); 
$\log(\mu_p[\mu s])$ as a function of energy (middle panels); and ($P_1$-$\log(\mu_p[\mu s])$) plane (lower panels). Left panels show the distributions for a neutron calibration run, middle panels for the associated \(^{109}\text{Cd}\) calibration run, and right panels for the corresponding background run (only single-hits).  \vspace{-0.3cm}}
\end{center}
\end{figure}

\begin{figure}[t!]
\begin{center}
\includegraphics[width=1.\textwidth]{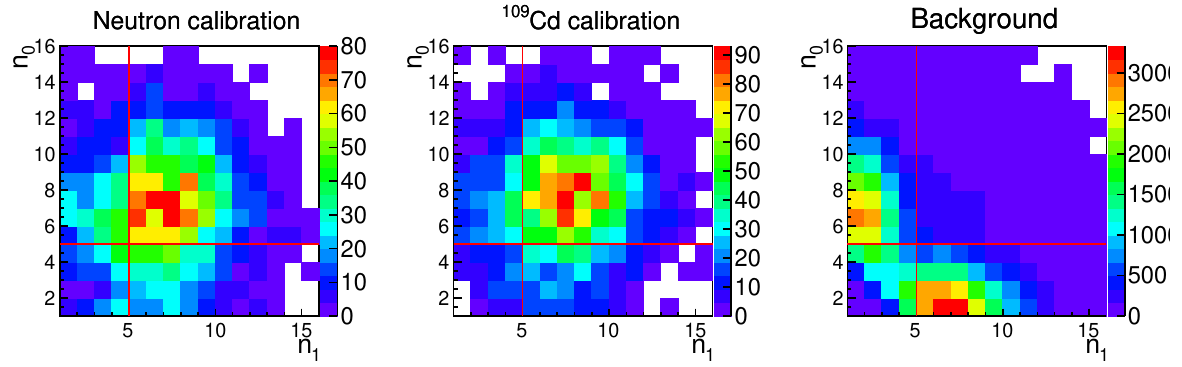}
\caption{\label{fig:n0n1todos} Distribution in the (\(\textnormal{n}_0, \textnormal{n}_1\)) plane for: neutron calibration events (left panel); \(^{109}\text{Cd}\) calibration events (middle panel); single-hit background events (right panel). In all three populations, events were selected in the (1--2)~keV$_{\textnormal{ee}}$ energy range after applying cuts in the pulse shape parameters ($\mathrm{PSV}<3$).}
\end{center}
\end{figure}

These parameters allow for discrimination between the NaI(Tl) scintillation populations associated to interactions in the NaI(Tl) bulk against other anomalous scintillation events. 
Figure~\ref{fig: $P_1$ muPSVar} presents the distributions of $P_1$ and $\log(\mu_p)$ in the energy range from 1 to 10~keV$_{\textnormal{ee}}$ for different event populations before applying any selection procedure. Both neutron-induced and $^{109}$Cd scintillation events cluster around $\log(\mu_p)\approx -1.65$ and $P_1\approx 0.65$, consistent with genuine bulk scintillation signals. In contrast, the low-energy background is dominated by fast events ($P_1<0.2$) and events with pulse shapes incompatible with bulk scintillation.
These events could be produced by Cherenkov-like processes in the PMTs or quartz optical windows, and light emission at or near the PMTs, because many of these anomalous events show asymmetry in the light sharing (see Figure\,\ref{fig:n0n1todos}), but also the tail of highly energetic previous pulses is able to trigger the acquisition system and contributes in this energy range. 

Figure~\ref{fig:n0n1todos} 
represents the light-sharing asymmetry between the two PMTs by the number of identified peaks in each PMT signal, $n_0$ and $n_1$, in the (1--2)~keV$_{\textnormal{ee}}$ energy range after applying the PSV cut. Neutron and $^{109}$Cd calibration events exhibit a highly symmetric distribution, indicating that the scintillation light is shared almost equally between both PMTs, as expected for bulk scintillation produced within the crystal. Conversely, background events display a markedly asymmetric pattern, where one PMT records several peaks while the other detects very few or none. These asymmetric populations can therefore be interpreted as spurious light events originating in or near the PMTs rather than corresponding to genuine crystal scintillation. 

Currently, as already done in the last ANAIS-112 results releases, the PSV-parameter criterion is not used for bulk scintillation events selection, but a Boosted Decision Tree (BDT) algorithm, specifically trained for this purpose\,\cite{Coarasa:2022zak,Coarasa:2024xec}. Applying machine learning techniques significantly improves the efficiency of the selection at the lower energies, while the different event populations retain the features described above. In this work, the PSV parameter is used only to illustrate these populations. The event selection procedure used in this work for the QF analysis will be described in Section\,\ref{sec::analyneutrondata}.
The extended acquisition window of ANOD provides additional information that enables a better discrimination between event populations that overlap in the standard DAQ. This is discussed in Section\,\ref{sec:anod_filtering}.

\subsection{Improvements in the scintillation events selection using ANOD}
\label{sec:anod_filtering}

The ANAIS-112 background model, based on a detailed Geant4 simulation of the contaminations quantified in the crystals and in the surrounding components, reproduces well the measured spectra above 2~keV$_{\textnormal{ee}}$ in different energy ranges and event populations~\cite{Amare:2018ndh}. However, below 2~keV$_{\textnormal{ee}}$ the measured rate is significantly higher than the model prediction: for the unblinded data corresponding to the 10$\%$ of the first year exposure, the model did not account for 48\% of the measured rate in the (1--2)\,keV$_{\textnormal{ee}}$ region, while the deviation was only 7.9\% in the (2--6)~keV$_{\textnormal{ee}}$ region. These unexplained events could be attributed either to non-bulk scintillation events passing the event-selection cuts or to background sources not included in the model. 
After the BDT filtering, the background in (1--2)\,keV\textsubscript{ee} is reduced by 19\% while detection efficiency increased by 29\% for the same dataset~\cite{Coarasa:2022zak}. 
With the revised background model developed in Ref. \citealp{phdtamara}, the agreement in the (2--6)\,keV$_{\textnormal{ee}}$ region improves to a deviation of only --1.3\%, while the discrepancy in the (1--2)\,keV$_{\textnormal{ee}}$ window is reduced to 31.2\%. Furthermore, when incorporating the population of non-bulk anomalous events identified by the new ANOD DAQ system (see below), the residual excess in the (1--2)\,keV$_{\textnormal{ee}}$ region drops further down to 22.1\%. However, the observed event rate still exceeds the background model prediction significantly. 

\begin{figure}[t!]
\begin{center}
 \centering
   \includegraphics[width=1.\textwidth]{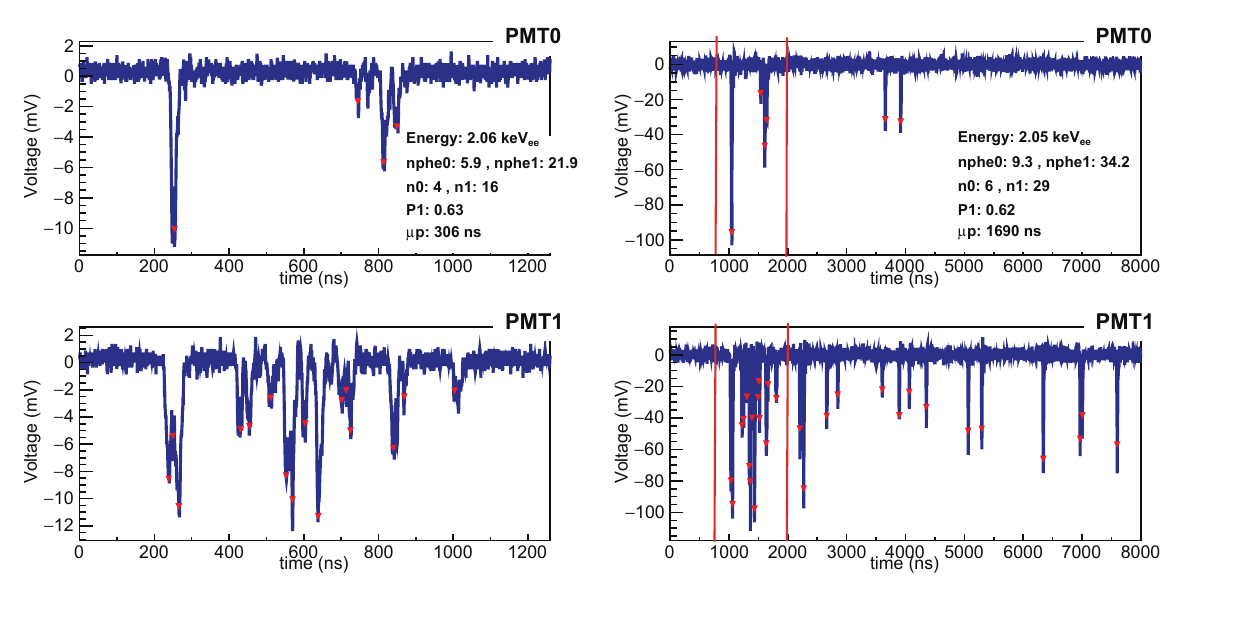}   
\caption{\label{examplePulseANAISAnodAnomalous} Example of an anomalous scintillation event at low energy acquired with the standard ANAIS DAQ (left panel) and ANOD (right panel). The two waveforms in each panel correspond to the two PMT signals, while the legend displays the event energy, the number of photoelectrons detected in each trace (\(\textnormal{nphe}_0, \textnormal{nphe}_1\)), the number of peaks (\(\textnormal{n}_0, \textnormal{n}_1\), shown as red triangles) and the PSA parameters $P_1$ and $\mu_p$. In the ANOD pulses (right panels) the two vertical red lines mark the region digitized by the ANAIS DAQ (shown in the left panels).}
\end{center}
\end{figure}

The ANOD system
enables a more powerful discrimination of the anomalous population of events at the very low energies which limits the sensitivity of the experiment. 
Figure\,\,\ref{examplePulseANAISAnodAnomalous} shows an example of an anomalous 
scintillation event that passes the ANAIS-112 filtering protocols but can be effectively rejected using ANOD.

\begin{figure}[t!]
\begin{center}
\includegraphics[width=0.8\textwidth]{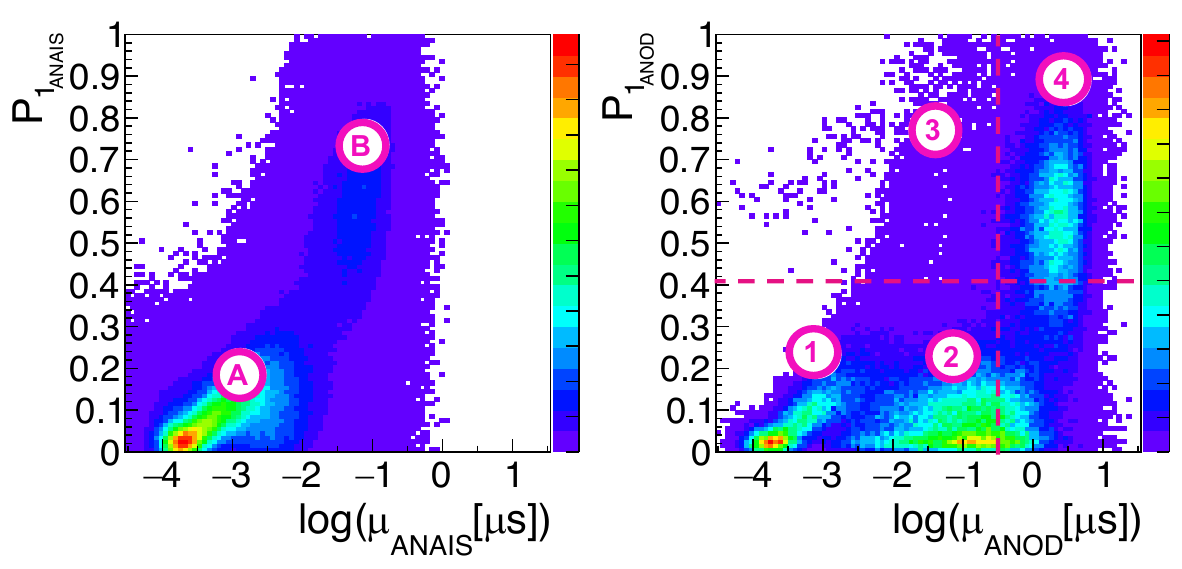}
\caption{\label{ANODfondo12} ($P_1$, log($\mu_p$)) plane for background events in the (1--2)\,keV$_{\textnormal{ee}}$ range for the standard DAQ (left panel) and ANOD (right panel). ANOD is capable of further separating Regions A and B from the left panel into two distinct populations: Region A (fast events incompatible with bulk scintillation) is split into Regions~1 and 2, and Region B (events compatible with bulk scintillation) into Regions 3 and 4. The selection cuts applied in this work to reject anomalous scintillation events in ANOD are indicated by dashed magenta lines, with bulk scintillation events located in Region 3. 
}
\end{center}
\end{figure}

As shown in Figure\,\,\ref{ANODfondo12}, for background events in the (1--2)\,keV\textsubscript{ee} energy region, while genuine bulk scintillation and anomalous events overlap in the standard ANAIS analysis (``Region~B'' in the left panel), ANOD is able to resolve them (right panel). 
Since both DAQ systems share a common trigger and clock, events can be tagged in ANOD and the corresponding spectral distribution in the standard DAQ is determined, estimating the contribution that passed the ANAIS filtering procedure. 
The distinct anomalous population, referred to as ``Region~4'' in the figure, is characterized by: (i) strongly asymmetric light sharing between the two PMTs; (ii) long mean times of the peak positions, $\log(\mu_{\rm ANOD}) > -0.5$; and (iii) an energy spectrum with an exponential behaviour that dominates below 2~keV$_{\textnormal{ee}}$.
In this work, a conservative cut is applied to select this population of events, as shown in the right panel of Figure\,\ref{ANODfondo12} as magenta dashed lines. 

Including the anomalous population identified with ANOD as an additional component in the background model reduces the mean discrepancy with the data in the (1--2)\,keV$_{\textnormal{ee}}$ region from 31\% to 22\%. Therefore, although part of the excess can be attributed to this population, a significant fraction remains unexplained in the ANAIS-112 data.

\section{ANAIS-112 neutron calibration}
\label{sec:neutronCALprogram}

Since 2018, the ANAIS-112 experiment has developed a complete neutron calibration program, combining measurements with a quasi-monoenergetic neutron beam at TUNL and using fission sources on-site at LSC. The results of these measurements are compatible and are reviewed in this section.

\subsection{Neutron calibrations at TUNL} \label{sec:TUNL}

The QF of five NaI(Tl) crystals were measured in the same experimental set-up at TUNL through a collaborative effort initiated in 2018 by members of the COSINE-100, COHERENT and ANAIS-112 experiments. 
All five crystals had been produced by Alpha Spectra Inc. using the same growth procedure but different starting-powder quality, with one of them (crystal n\textsuperscript{o}\,5) originating from the same ingot as some of the ANAIS-112 crystals. The experimental set-up, measurement procedure, and event analysis are explained in detail in Ref.~\citealp{Cintas:2024pdu,phddavid}. 
A comprehensive identification of potential systematic effects during the measurement and analysis protocols was conducted, highlighting the choice of the electron equivalent energy calibration method as the most critical. For that purpose, three calibration strategies were considered to present the results. Custom names are assigned and will be used throughout this paper to facilitate the identification of each corresponding QF\textsubscript{Na} model tested against the neutron measurements reported later in this work:

\begin{itemize}
    \item  \textbf{ANAIS(1):} A proportional calibration using the inelastic peak from the $^{127}$I(n,n'$\gamma$) process as a reference. This approach is the most commonly used in other QF\textsubscript{Na} measurements. However, it takes into account neither the non-proportionality of the light yield observed in NaI(Tl) at these energies, nor that 
    the ROI for the DAMA/LIBRA testing finds at energies far below the 57\,keV corresponding to the $^{127}$I inelastic peak. 
    \item \textbf{ANAIS(2):} A linear calibration using gamma and X-ray emissions from an external $^{133}$Ba source (producing peaks at 6.6, 30.9 and 35.1\,keV). 
    This calibration provides a good approximation of the detector response over the (6--35)\,keV\textsubscript{ee} range. However, it does not fully cover the ROI for the QF determination, which  extends below 6\,keV$_{\textnormal{ee}}$.  
    \item \textbf{ANAIS(3):} A linear calibration above 6\,keV$_{\textnormal{ee}}$ using the lines from $^{133}$Ba is combined with a proportional response below this energy using the 6.6\,keV line as reference. This calibration procedure profits from incorporating the non-proportionality in the light yield, while avoiding the artifacts of extrapolating the linearization at very low energies. 
\end{itemize}

\begin{figure}[t!]
\begin{center}
\includegraphics[width=0.7\textwidth]{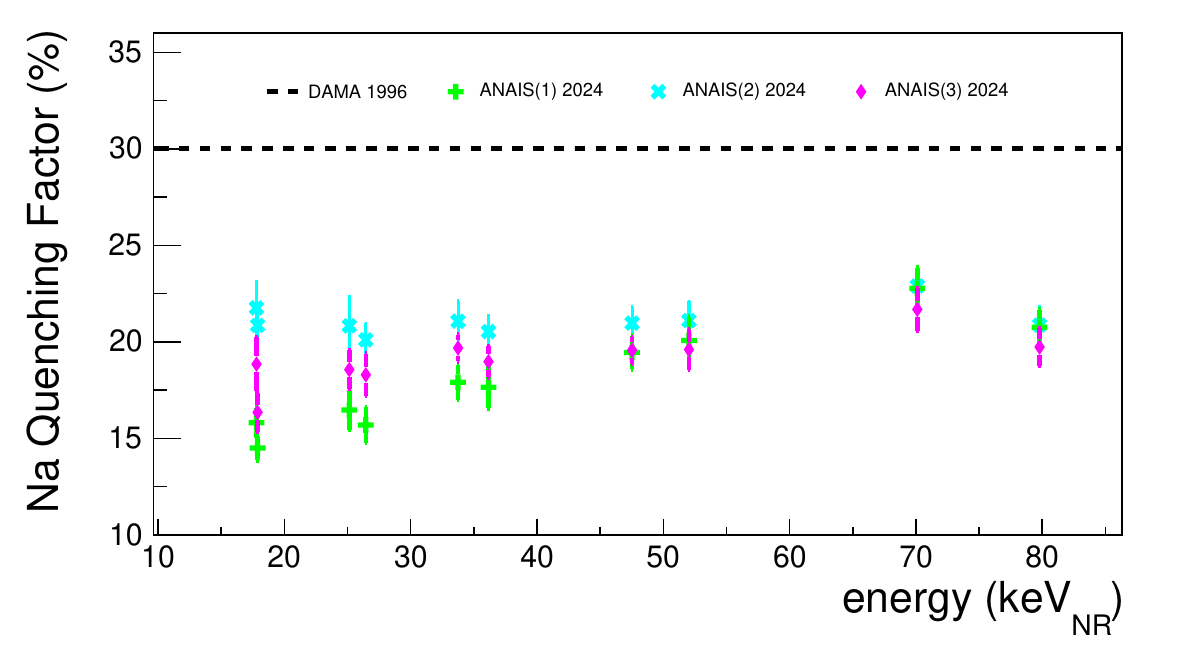}
\caption{\label{fig:QFmodels} QF\textsubscript{Na} results for crystal n\textsuperscript{o}\,5 using the three calibration methods described in the text\,\cite{Cintas:2024pdu,phddavid}: ANAIS(1) (green); ANAIS(2) (cyan), and ANAIS(3) (magenta). The DAMA/LIBRA result\,\cite{Bernabei:1996vj} is also shown for comparison (black dashed line).}
\end{center}
\end{figure}

The results obtained for QF$_{\textnormal{Na}}$ for all five crystals are consistent with each other, but very
important differences can be found when applying the different energy calibrations to the data. Figure\,\ref{fig:QFmodels} shows the comparison between the QF$_{\textnormal{Na}}$ values for Crystal~n\textsuperscript{o}\,5 using the three calibration methods, and the corresponding result from DAMA/LIBRA. 
It should be noted that a lower QF\(_{\text{Na}}\) value than the one claimed by DAMA/LIBRA (0.30) is measured within all the calibration approaches considered in this analysis. A decrease in QF$_{\textnormal{Na}}$ is observed at lower energies with ANAIS(1) 
calibration method, consistent with previous studies \cite{Collar,Xu,Lee:2024unz,Cintas:2024pdu}. In contrast, using ANAIS(2) 
does not yield a clear energy dependence for QF$_{\textnormal{Na}}$, which aligns with previous studies \cite{Bernabei:1996vj,Spooner,Chagani:2008in}, with a weighted mean for all crystals of 0.210 $\pm$ 0.003. ANAIS(3) shows a less steep decrease in QF\textsubscript{Na} at lower energies. 

Reference\,\citealp{Cintas:2024pdu} suggests that differences in the electron-recoil energy calibration method used, rather than actual variations in the QF\textsubscript{Na} among NaI(Tl) detectors, could explain the discrepancies between most of the recent QF\textsubscript{Na} measurements carried out at room temperature, which cluster around 0.20. 

On-site neutron calibrations of ANAIS-112
can serve as an important cross-check for the QF results obtained at TUNL, which, conveniently implemented in the simulation, can be compared with the measurements at LSC. 

Regarding the QF$_{\textnormal{I}}$ measurement, iodine recoils could not be separated from the background in any channel. Instead, QF$_{\textnormal{I}}$ was estimated by studying the position of the inelastic scattering peak from \(^{127}\text{I}\) (sum of the light produced by the gamma deposition and the iodine recoil) at different scattering angles, resulting in a combined weighted mean of 0.060~$\pm$~0.022 for crystals n\textsuperscript{o}~2 and n\textsuperscript{o}~3, again lower than the value reported by DAMA/LIBRA (0.09).

However, it has to be stressed that the differences in QF affect the interpretation of the signal in terms of nuclear recoil energy, but they cannot explain the fact ANAIS-112 and COSINE-100 find no modulation in the  (1--6)\,keV\textsubscript{ee} region while DAMA obserbed modulation in their corresponding electron-equivalent energy range

\subsection{On-site neutron calibration}
\label{sec:neutronData}

The ANAIS-112 experiment initiated a dedicated on-site neutron calibration program in 2021 to obtain a NR-rich data sample to characterize the detector response to WIMP-induced interactions. Low-activity \textsuperscript{252}Cf sources placed outside the lead shielding were used to irradiate the ANAIS-112 detectors along the second-half of the ANAIS-112 data taking period.  

One of the main goals of this calibration program, and the primary focus of this paper, is to improve the understanding of the QF of the ANAIS-112 crystals. In parallel, the program enables the achievement of two additional objectives. On the one hand, neutrons produce WIMP-like signal events, which will serve as the training sample for the machine learning–based filtering protocol developed in ANAIS to improve the identification and rejection of anomalous events below 2\,keV$_{\textnormal{ee}}$\,\cite{Coarasa:2022zak}. Once training is complete, the third goal is to evaluate the event selection efficiency using a NR-dominated bulk scintillation sample. 
The efficiency remains consistent across the different neutron calibration runs, with mean values above 95\% for all modules in the (1--6)\,keV\textsubscript{ee} energy region. Furthermore, the efficiencies obtained from the calibrations of \textsuperscript{252}Cf and \textsuperscript{109}Cd agree well, confirming that the selection efficiency is the same for nuclear recoils distributed throughout the crystal volume and for electron recoils produced close to the crystal surface by the low-energy radiation of the external $^{109}$Cd sources~\cite{amare2025towards}.

\subsubsection{Description of the neutron sources}
\label{sec:nsource}

\textsuperscript{252}Cf has a half-life of 2.645 years and decays mainly by $\alpha$ emission (96.91\%) and spontaneous fission (SF, 3.09\%). While $\alpha$ decay produces $^{248}$Cm and a long decay chain, SF generates fission fragments and fast neutrons, with an isotropic emission rate of $2.3 \times 10^6$ neutrons/s/$\mu$g \cite{zeynalov2009neutron}. These properties, together with its ease of handling, make ${}^{252}$Cf the most widely used fission neutron source in laboratories. 

However, the fission process also produces a significant amount of prompt gamma radiation. The prompt gamma multiplicity ranges from 0 to 20 per fission, with an average of 8.32 gammas per fission~\cite{zeynalov2009neutron}. 
In the ANAIS-112 configuration, the $^{252}$Cf source is placed outside the anti-radon box and the 30~cm lead shielding, although it remains within the muon veto and neutron moderator. Consequently,  
neither these prompt gammas nor those from the alpha-decay chain can reach the NaI(Tl) detectors, and therefore do not contribute to the events recorded during the neutron calibrations. The neutrons emitted by the source, on the other hand, are only partially moderated by the lead, but a sufficient flux reaches the detectors to produce a clear signal over the background.

Nine neutron calibration runs were performed over a period of four years (from 2021 to 2025), as explained in the next section, using two different $^{252}$Cf sources with nominal activities of 10\,kBq in August 2016 and in December 2021, respectively. The $^{252}$Cf sources used in this work were produced by Eckert \& Ziegler Isotope Products and consist of a vial containing Cf(NO$_3$)$_3$ in 0.1 M HNO$_3$ immersed in an aqueous solution.
The sources have no additional shielding beyond the glass vial acting as a container.

\subsubsection{Measurement schedule and procedure}

Typical neutron calibration runs lasted for 2--4\,hours, but one of them was left running for two full days to maximize the accumulated statistics. 
Most of the runs correspond to periods of standard DAQ operation, while the last (and longest) was acquired with the ANOD system for all nine detectors in full operation. For the latter run, the synchronized ANAIS-ANOD event tree is used to compare the standard DAQ response against the extended information provided by ANOD.

\begin{figure}[b!]
\begin{center}
\includegraphics[width=0.5\textwidth]{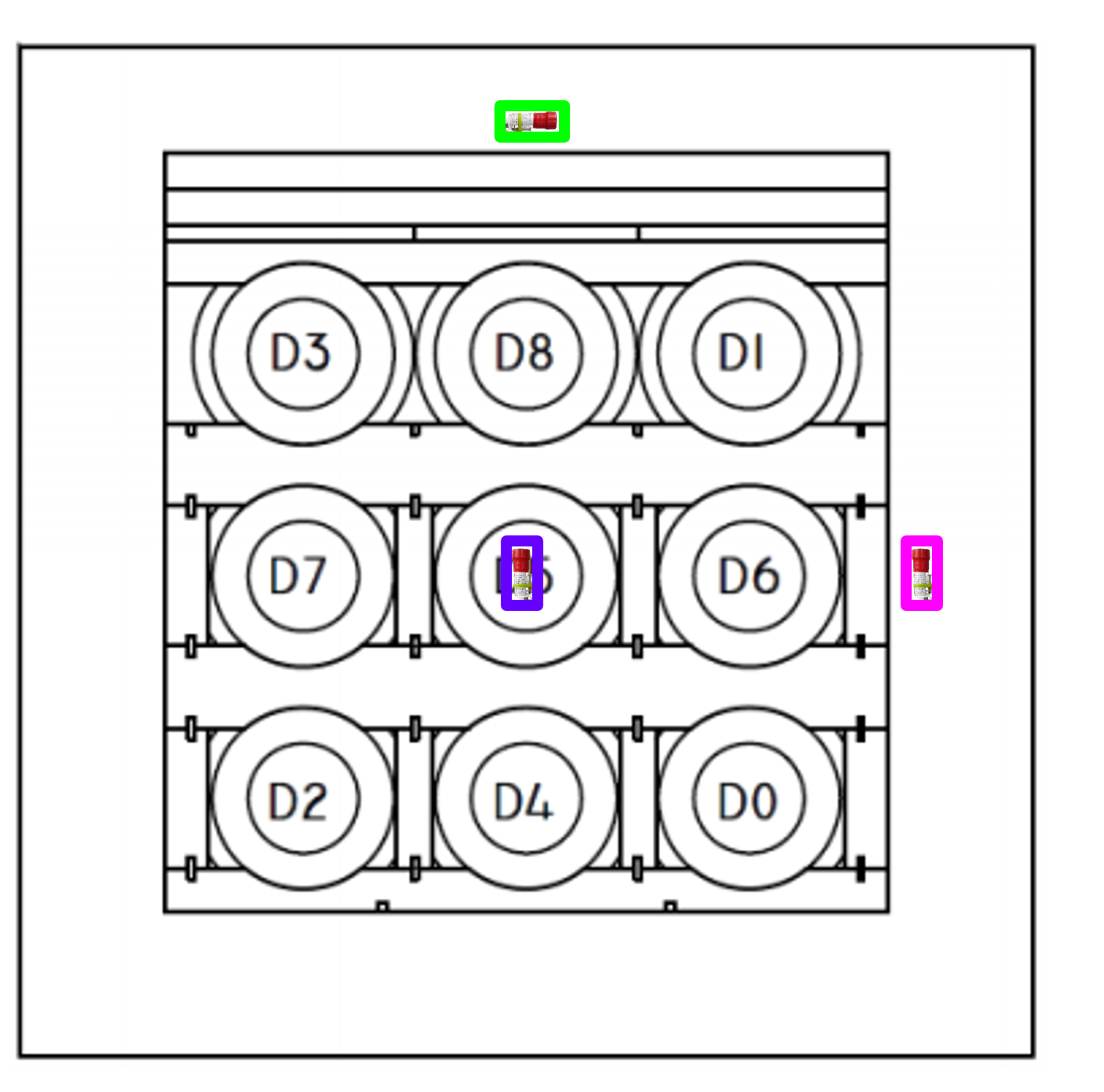}
\caption{\label{fig:sourceposition} 
West-side view of the detector positions in the 3×3 module matrix, showing the locations where the \(^{252}\text{Cf}\) neutron source was placed during calibration runs performed on different sides of the setup: west (blue), south (pink), and top calibration (green). The source was placed in a centered position along the west-east axis of the detectors in the south and top calibration positions. 
}
\end{center}
\end{figure}

The sources were placed at various positions in the ANAIS-112 setup: on the west, south, and top faces (represented in Figure\,\ref{fig:sourceposition} by the colors blue, pink, and green, respectively). The west-side position accumulated the most statistics, with six out of the nine runs, including the longest one. Two runs corresponded to the south-side source position, and one to the top. 

The timing of the neutron calibrations was aligned with the experimental schedule, being performed immediately before or after the periodic $^{109}$Cd calibrations to minimize the downtime of the experiment. 
The calibration runs were scheduled at different times of the year to assess the stability of the ANAIS detector efficiency over time, taking into account the timing features of the expected DM modulation signal, which is essential to ensure that time-dependent efficiency variations do not mimic or distort the expected annual modulation signal from DM interactions. 

For the west-side calibration, the source was positioned at the center of the anti-radon box along the west-east axis, adjacent to the preamplifiers and signal extraction point, and supported by a polyethylene piece. 
This position had the best accessibility conditions and was then chosen as a reference position.

In addition, the west-side calibration provides a more uniform exposure to the neutrons across the nine modules, which is desirable for the QF study in order to obtain sufficient statistics in all detectors, reduce possible bias, and thus derive consistent results. In this article, we will focus on the measurements corresponding to the west-side position. 
Neutron calibration runs in general are expected to provide a well-defined population of NR events quite uniformly distributed throughout the crystal volume. Although such a spatial distribution within each crystal should be more uniform in the south and top-side calibration runs, no significant differences were observed in the data from the different calibrations, neither in the pulse shape of the signals nor in the light sharing between the two PMTs.

\subsubsection{Calibration and selection of scintillation events within $^{252}$Cf datasets} \label{sec::analyneutrondata}

\begin{figure}[b!]
\begin{center}
\includegraphics[width=.8\textwidth]{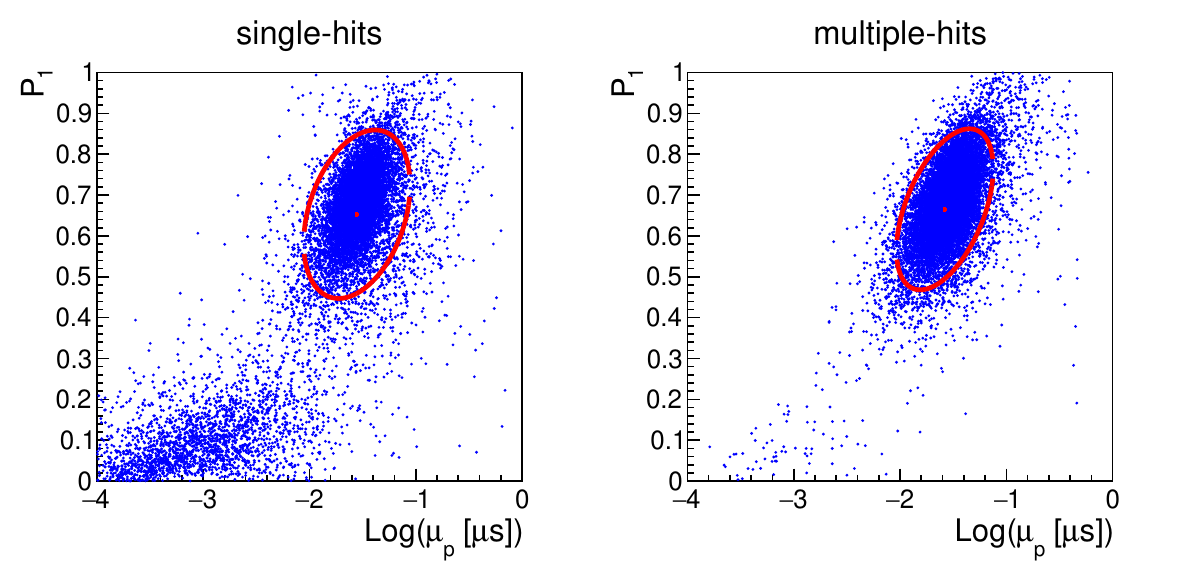}
\includegraphics[width=.8\textwidth]{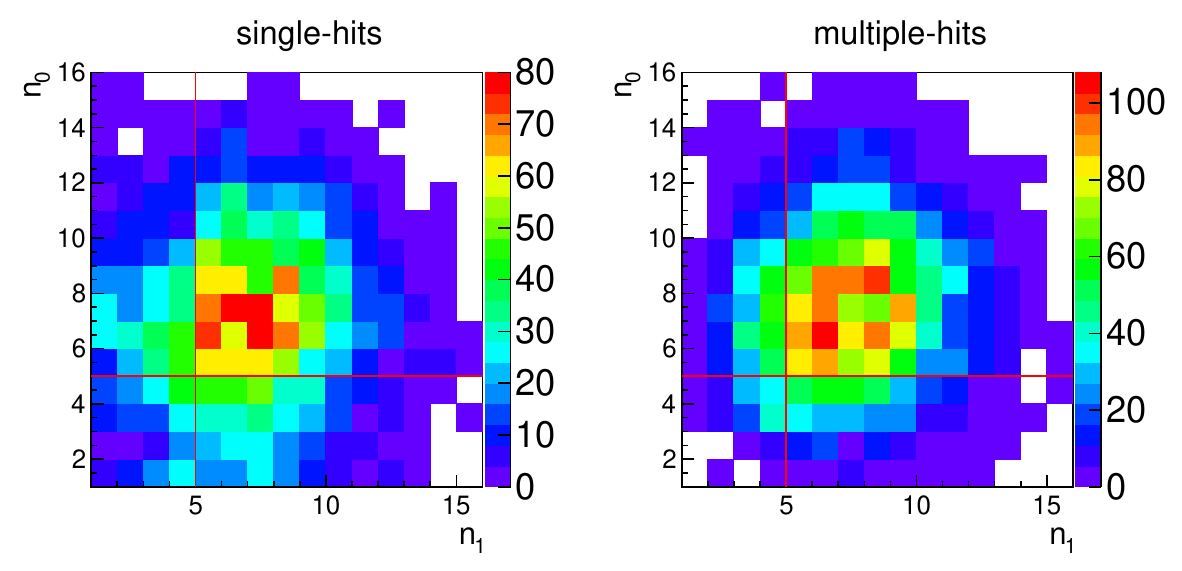}
\caption{\label{fig:nparam} Distribution of different pulse parameters
for events in the (1--10)\,keV$_{\textnormal{ee}}$ energy range 
for single-hit (left) and multiple-hit (right) neutron populations, after applying selection cuts explained in the text. Upper panels: ($P_1$-$\log(\mu_p[\mu s]$)) plane. The red ellipsoid contours correspond to 
PSV = 3 for each population and
are shown for reference only.  
Lower panels: (\(\textnormal{n}_0, \textnormal{n}_1\)) parameters, representing the number of peaks  
of the two PMT signals from the same module. 
}
\end{center}
\end{figure}

With the events recorded in $^{252}$Cf calibration runs, two different populations are built: single-hit events, in which only one ANAIS-112 module triggers, and multiple-hit events, in which more than one module triggers within the 1\,$\mu$s coincidence window. 
While in Figures\,\ref{fig: $P_1$ muPSVar} and \ref{fig:n0n1todos} we have compared the total neutron population with those from Cd calibrations and background, 
Figure~\ref{fig:nparam} shows the distributions in the planes ($P_1$-$\log(\mu_p[\mu s]$)) and ($\textnormal{n}_0, \textnormal{n}_1$) for single- and multiple-hit populations in the (1--10)\,keV$_{\textnormal{ee}}$ energy region. Both exhibit a highly symmetric pattern for the light sharing, confirming that bulk scintillation events dominate the event rate. 
The red ellipsoids shown in Figure~\ref{fig:nparam} correspond to the cut defined by 
PSV\,$< 3$, 
and are found to be nearly identical, confirming that the temporal behaviour of neutron-induced events is highly consistent between both populations.
In addition, a population of very fast events with  $P_1$\,<\,0.2 is observed in Figure~\ref{fig:nparam} for single-hit events 
but is strongly reduced when selecting multiple-hit events, indicating that the latter sample is much less contaminated by anomalous scintillation events and therefore provides a cleaner dataset, particularly suitable for applications such as training machine learning-based filtering protocols in ANAIS-112.

For the subsequent analysis presented in this paper, we will use the following selection criteria to identify bulk scintillation events in neutron calibration runs: 

\begin{itemize}
    \item $P_1$\,>\,0.4. This selection criterion allows us to effectively remove fast pulses,  
   being very conservative while not requiring efficiency corrections. 
    The BDT algorithm used for selecting bulk scintillation events in the annual-modulation analysis would provide additional
background rejection, but applying it here would require characterizing
its energy-dependent acceptance for the neutron-calibration sample.

    \item Pulse software trigger times occurring no more than 400\,ns after the beginning 1260\,ns digitization time window, i.e. no more than 150\,ns after the main acquisition trigger\,\cite{Coarasa:2022zak}. 
    In the case of multiple-hit 
    events, some of the coincident pulses that follow the main trigger may be recorded close to the end of the acquisition window, leading to inaccurate reconstruction of the pulse parameters and energy, which is obtained from the pulse integral in a window of 1\,$\mu$s.
This selection criterion is particularly relevant in neutron calibrations because of the propagation times of the neutrons within the set-up. 
It removes approximately 17\% of the events in the (1--100)\,keV$_{\textnormal{ee}}$ energy range for the multiple-hit population in the ANAIS neutron calibration. When the same selection cut is applied to
the simulation described in Section\,\ref{sec:neutronsim}, 19\% of the events are rejected, demonstrating that the DAQ system
has been very well reproduced in the simulation. However, it is worth noting that this limitation does not apply to the ANOD DAQ, which features an 8~$\mu$s acquisition window, besides being free from dead time. When applying the equivalent selection criterion\,\footnote{The equivalent selection criterion in ANOD implies 
rejecting those events with pulse software trigger times occurring in the last 860\,ns of the acquisition window.}
to the neutron calibration data acquired with ANOD, the fraction of excluded events under the same conditions is only 0.06\%.
       \end{itemize}

       \begin{figure}[t!]
\begin{center}
 \centering
    \begin{minipage}{0.49\textwidth}
        \centering
        \includegraphics[width=\textwidth]{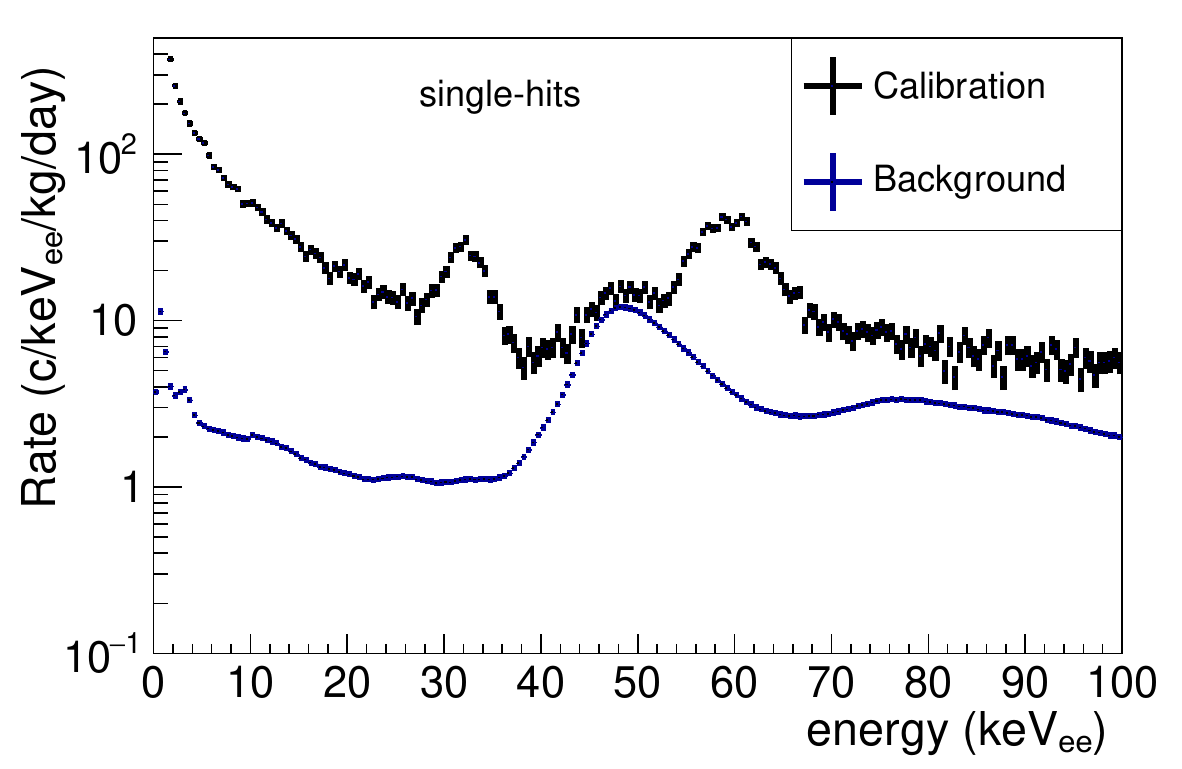}
    \end{minipage}
    \begin{minipage}{0.49\textwidth}
        \centering
        \includegraphics[width=\textwidth]{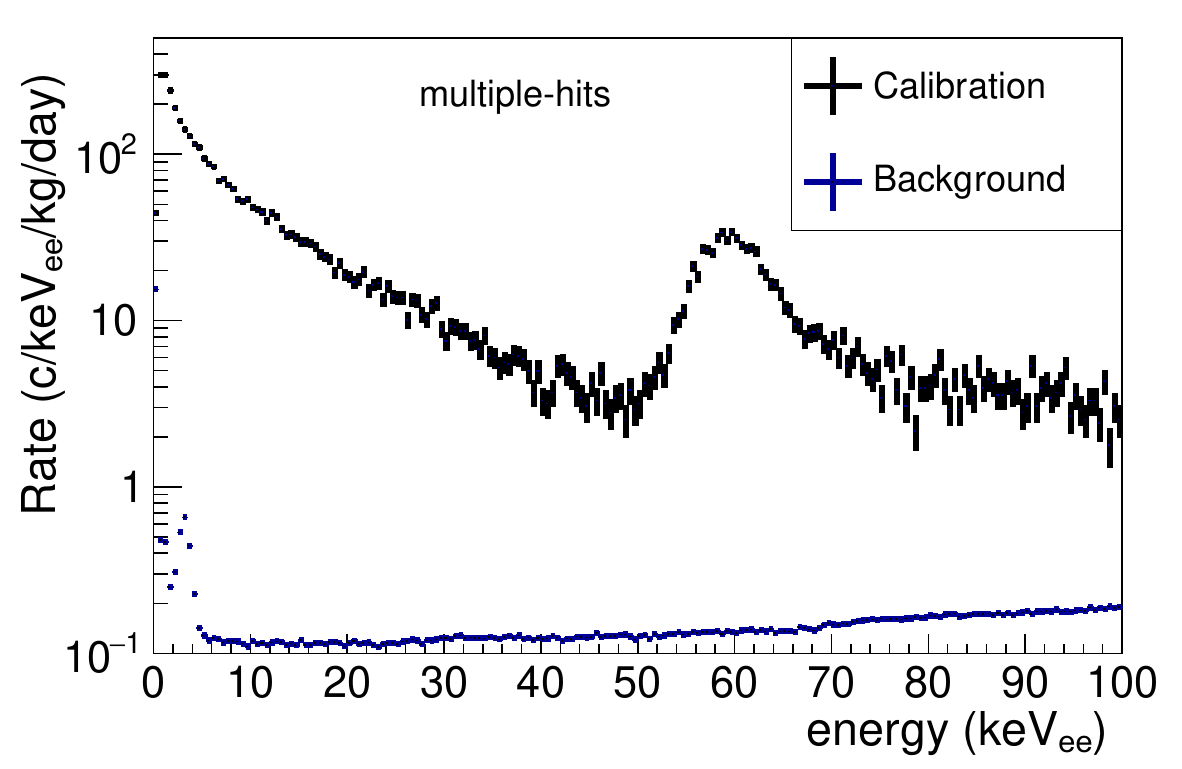}
    \end{minipage}
\caption{\label{fig:comparesinglemulti} Energy spectrum (averaged rate for the nine modules) corresponding to one of the \(^{252}\text{Cf}\) calibration runs on the west-side of the ANAIS–112 experiment (black), with the background contribution shown as reference (blue) for single-hit (left) and multiple-hit (right) neutron populations, after the selection cuts explained in the text. The background spectrum correspond to the two-weeks run acquired just before the neutron calibration, conveniently normalized. 
}
\end{center}
\end{figure}

Figure\,\ref{fig:comparesinglemulti} illustrates the low-energy spectrum for a \(^{252}\text{Cf}\) calibration run conducted on the west-side of the ANAIS–112 experiment, together with the background spectrum normalized to the corresponding live time for comparison, after applying the corresponding selection cuts. The background contribution is negligible throughout most of the energy range, except in the region around (40--50)\,keV$_{\textnormal{ee}}$ in the single-hit spectrum dominated by internal $^{210}\text{Pb}$ events. Significant contributions from electron/gamma events are observed at specific energies. A peak at $\sim$32\,keV$_{\textnormal{ee}}$ is visible in the single-hit spectrum. It corresponds to the electron-capture (EC) decay of \(^{128}\text{I}\) produced by neutron capture on \(^{127}\text{I}\). $^{128}$I decays via EC or $\beta^+$ (6.9\%) to $^{128}$Te. In the case of EC decay, a distinct peak at 31.8~keV, corresponding to the K-shell binding energy of Te, is expected (80\%), as well as at $\sim$(4.3--4.9)\,keV, corresponding to the L-shell (15.6\%) \cite{nndcnudat}. The latter structure is hidden within the large elastic scattering contribution dominating the energy range below 20\,keV$_{\textnormal{ee}}$. 
The peak near 60\,keV$_{\textnormal{ee}}$ in both single-hit and multiple-hit spectra originates from inelastic neutron scattering on \(^{127}\text{I}\) and corresponds to the sum of the fully absorbed 57.6\,keV de-excitation $\gamma$ ray and the quenched energy of the iodine NR.

The non-proportional response of NaI(Tl) requires that the energy calibration be anchored as close as possible to the ROI, to minimize extrapolation.
For this reason, the same calibration procedure 
used in the ANAIS-112 DM analysis is also applied here to reconstruct the energy of neutron-induced events below 20\,keV$_{\textnormal{ee}}$. This calibration follows a two-step procedure\,\cite{amare2025towards}: first, the biweekly exposure to external $^{109}$Cd sources provides 
a reference 22.6\,keV line used to track temporal gain drifts of the PMTs; second, a fine recalibration is performed for the whole accumulated exposure using two intrinsic bulk background lines identified via module coincidences, $^{22}$Na (0.9\,keV) and $^{40}$K (3.2\,keV).

For the medium-energy range (20--150)\,keV$_{\textnormal{ee}}$, different calibration methods were compared, combining different lines, from  $^{109}$Cd external irradiation, neutron irradiation and $^{22}$Na/$^{40}$K background events at very low energies. 
For this region, a proportional calibration using 22.6\,keV line as reference provided good reproduction of the inelastic peak position, and this was the calibration scheme chosen in all the results shown in this article. The calibration of events above 150\,keV\textsubscript{ee} is conducted independently using several easily identifiable peaks present in the crystal bulk background\,\cite{Coarasa:2024xec}.

\section{Neutron calibration simulation}\label{sec:neutronsim}

\begin{figure}[t!]
\begin{center} 
\includegraphics[width=0.95\textwidth]{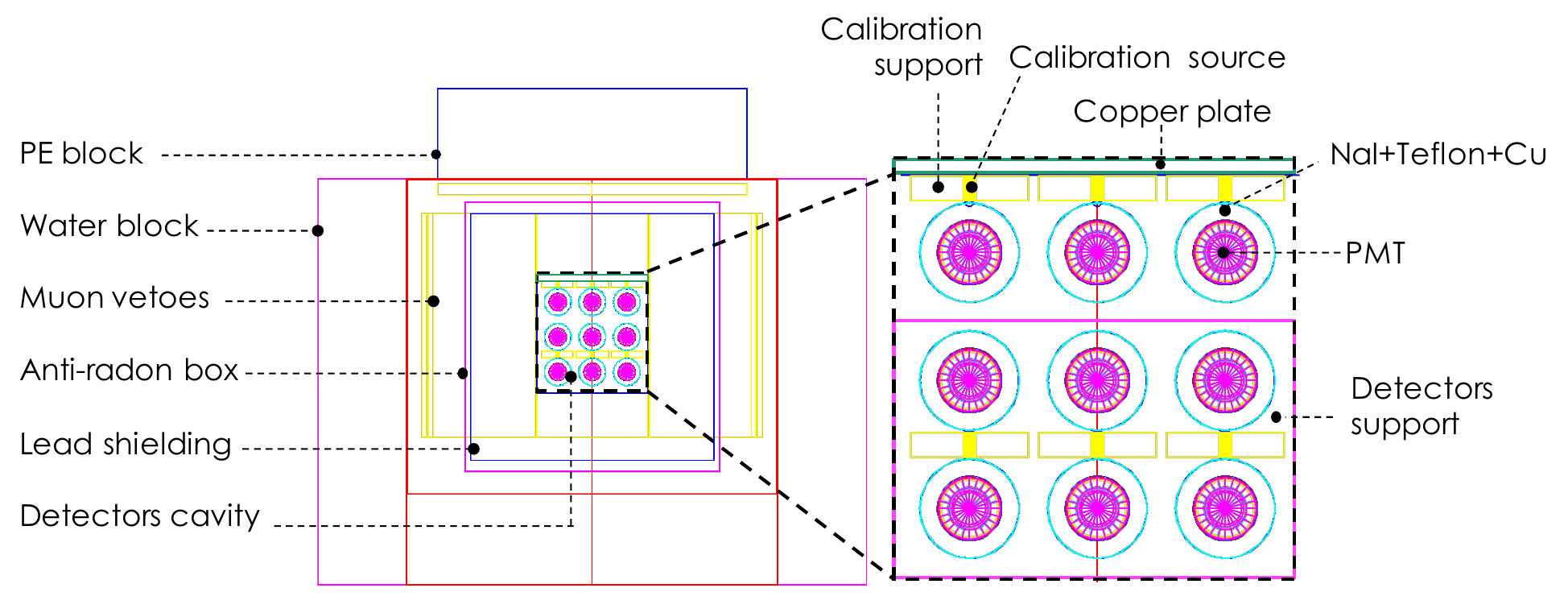}
\caption{\label{fig:simANAIS} Frontal view of the complete ANAIS-112 experimental configuration used in the simulation, 
with key structural components highlighted. From the outside in, the water and polyethylene blocks are followed by the muon veto system, anti-radon box, and lead shielding. An inset shows a view of the \(3 \times 3\) NaI(Tl) detector array within the detectors cavity, together with the detector support structure and calibration system\,\cite{phdtamara}.}
\end{center}
\end{figure}

The complete ANAIS-112 set-up (detectors and shielding) has been modeled in detail within the Geant4 simulation framework (see Figure\,\ref{fig:simANAIS}). Different simulations have been carried out using this model aiming at background understanding \cite{phdtamara}. In this work, we 
performed the simulation under irradiation from neutron sources with the nominal activity and characteristics presented in Section\,\ref{sec:nsource}. 

To build the simulated electron equivalent energy spectra, 
it is required to store the energy deposited by each particle type in separate variables: for electrons and gamma rays, alpha particles, recoiling Na, recoiling I, and other ions. 
This allowed us to construct different energy observables, either on the NR or electron-equivalent energy scale, by appropriately quenching each contribution before adding them for the global event energy, requiring the choice of a QF model. 
The right implementation of this procedure is particularly relevant in those events combining ER and NR energy releases, and where the QF depends on the energy. 

To accurately simulate the experimental response, a sequential post-processing pipeline is applied to the raw Geant4 energy depositions. First, the temporal distribution of scintillation light is modeled using the characteristic NaI(Tl) decay time to take into account properly the integration within the acquisition window (1260\,ns for ANAIS, 8\,$\mu$s for ANOD) and the corresponding potential late-light loss, while also incorporating the DAQ dead time for ANAIS (4.5\,ms). Then, a QF model is applied separately for Na and for I nuclear recoils using the recoil energy of each individual interaction to convert the deposited NR energy to the electron-equivalent visible scale.
At this stage, all the different electron-equivalent energy depositions in the same module within the acquisition window are added together. 
Subsequently, detector-specific trigger efficiency information is applied probabilistically: each simulated event is accepted or rejected according to the efficiency at the total reconstructed event energy for each detector module.
Once the trigger requirements are satisfied, event multiplicity is defined: the simulation checks for coincident triggers in other modules within a specific coincidence window (1\,$\mu$s for ANAIS, 8\,$\mu$s for ANOD), classifying events as single-hit (multiplicity\,=\,1) or multiple-hit (multiplicity\,$\ge$\,2). Finally, statistical fluctuations are introduced by smearing the total visible energy of each module according to the calibrated, detector-specific resolution curves. 

\begin{figure}[t!]
\begin{center}
\includegraphics[width=0.69\textwidth]{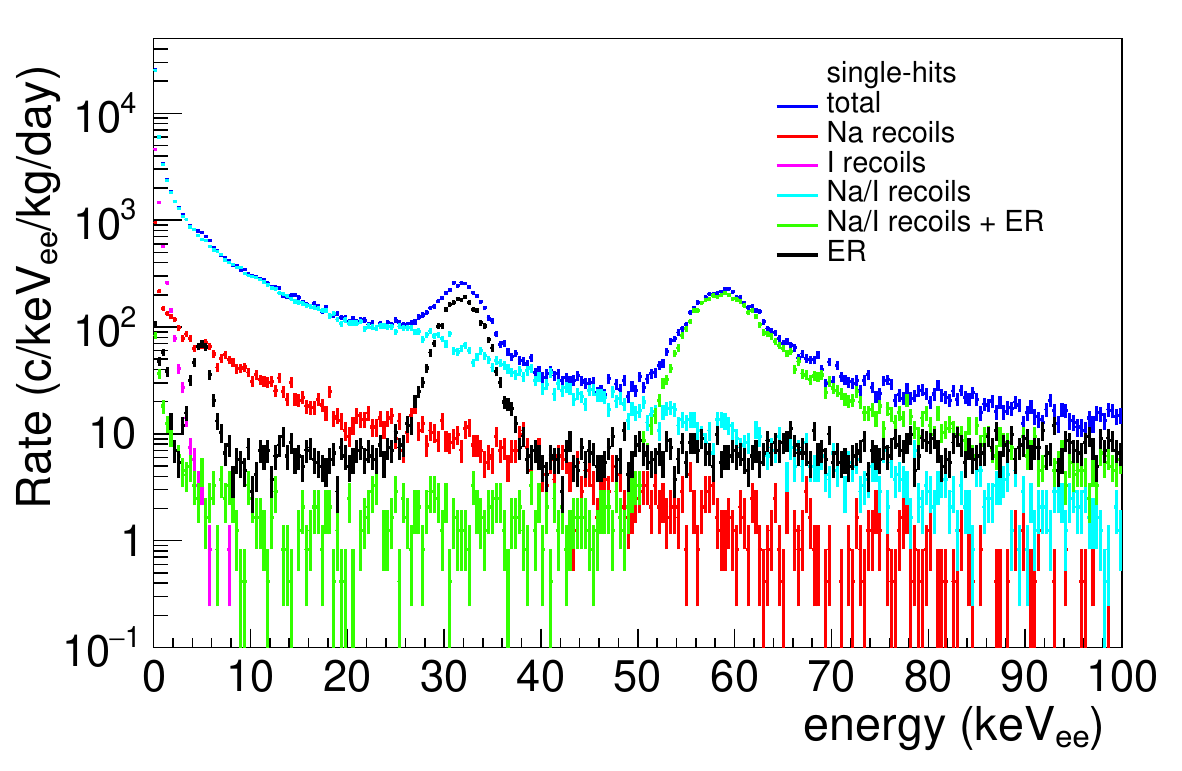}
\includegraphics[width=0.69\textwidth]{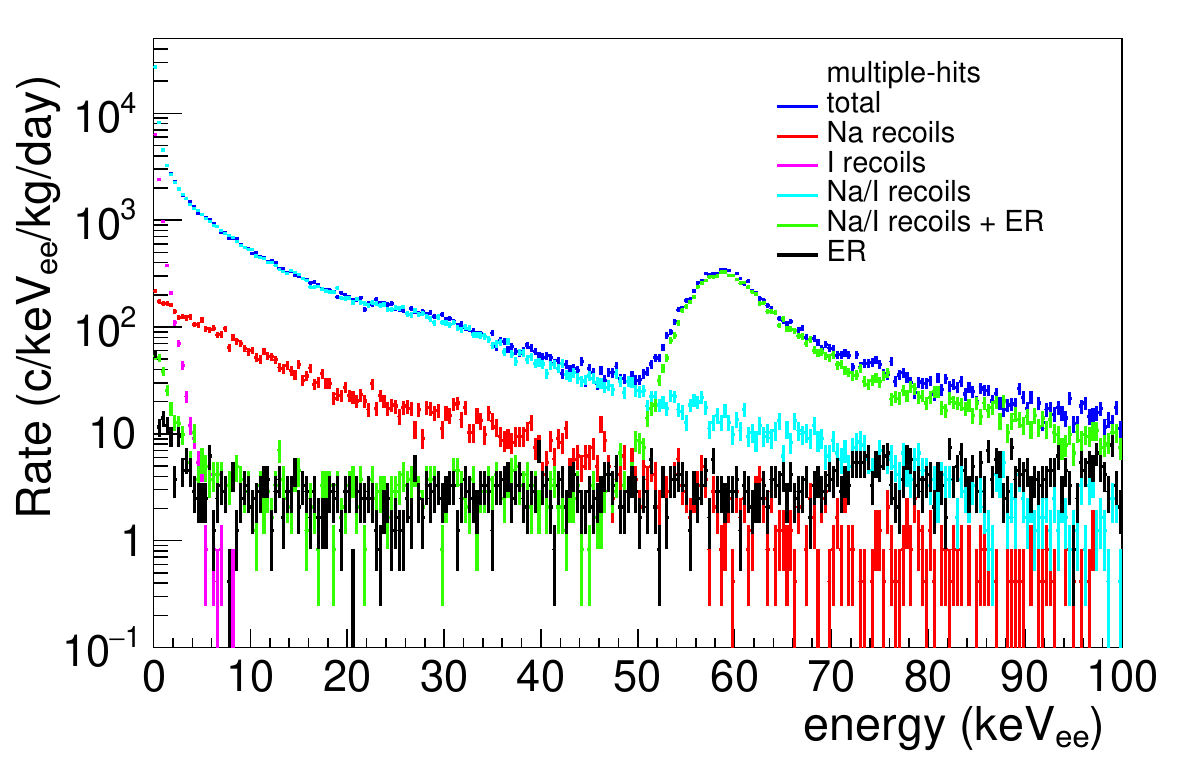}
\caption{\label{fig:simdistribucion} Simulated \(^{252}\text{Cf}\) spectra for the ANAIS-112 modules, showing the total rate (blue) and individual contributions: Na recoils (red), I recoils (magenta), combined Na and I recoils (cyan), combined Na/I recoils with ER (green), and pure ER (black) 
for single-hits (upper panel) and multiple-hits (lower panel). ANAIS(1) QF${_\textnormal{Na}}$ model and a constant QF$_{\textnormal{I}}$=0.06 have been applied. Lines labelled as Na (I) recoils correspond to events where the neutron has interacted only with Na (I) nuclei, but in most cases more than once, while the line Na/I recoils corresponds to events where there has been scattering with both nuclear species. The line Na/I recoils + ER corresponds to events with nuclear recoils on Na and/or I in which, in addition, there is an electron-recoil energy deposition (from gamma rays or electrons) in the same module.}
\end{center}
\end{figure}

Figure\,\ref{fig:simdistribucion} presents the \(^{252}\text{Cf}\) simulated energy spectra in ANAIS-112 modules for single-hits (upper panel) and multiple-hits (lower panel) using Geant4 v9.4p01 version. 
It is shown in electron equivalent energy, using ANAIS(1) QF${_\textnormal{Na}}$(E) model and constant QF$_{\textnormal{I}}$=0.06. 
Large ANAIS-112 crystals exposed to fast neutrons exhibit low-energy rates dominated by multiple scattering on both Na and I nuclei: on average, $\sim$4.4\,interactions of a neutron within a single module occur. 
Below 20\,keV$_{\textnormal{ee}}$, multiple elastic scattering dominates the rate, at a level of the order of 98\% for both single-hit and multiple-hit events, while in the high energy range, the rate is dominated by ER.
Specific features observed in the ER contribution have been described in Section\,\ref{sec::analyneutrondata}.

We have observed significant differences in the simulation results depending on the Geant4 version used (see discussion in Appendix\,\ref{app:Geant4libcomparison}). For most of the results shown in the next sections, Geant4 v9.4.p01 has been used, relying on the G4NDL3.14 neutron data library, which has been shown to be best suited for neutron interactions in NaI than more recent versions. 

\begin{figure}[b!]
    \centering
    {\includegraphics[width=0.49\textwidth]{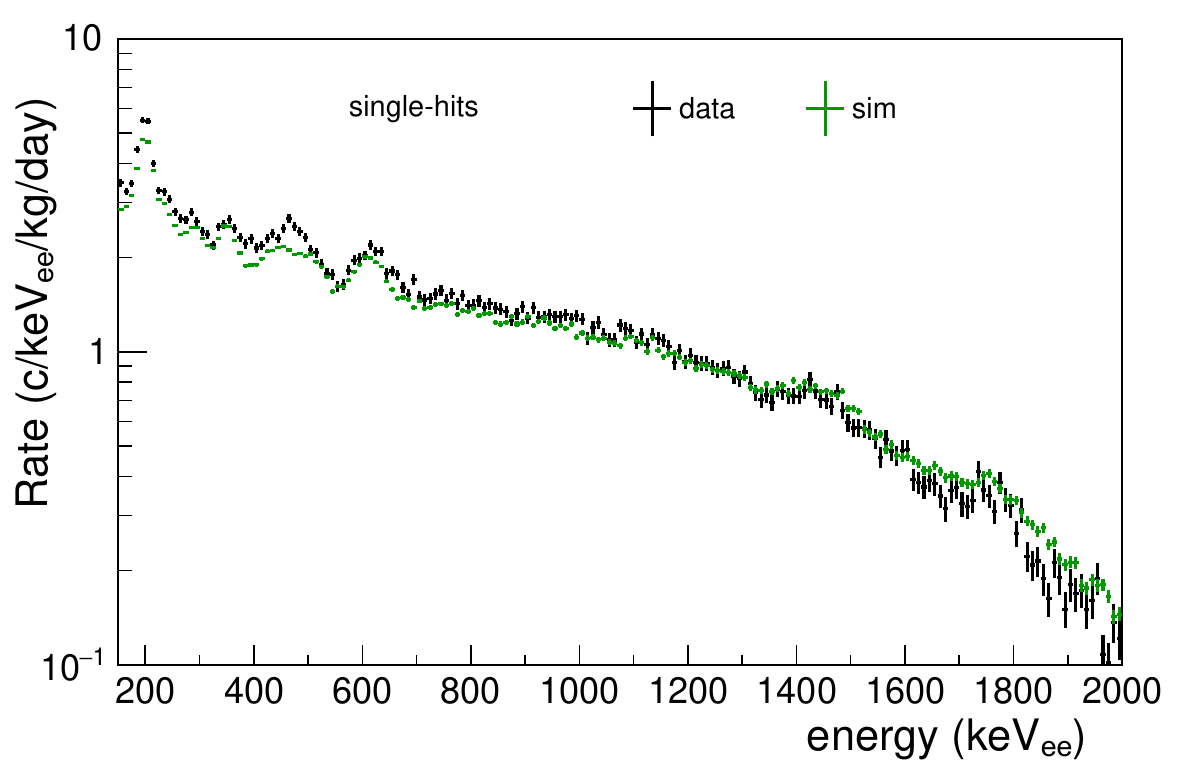}}
    {\includegraphics[width=0.49\textwidth]{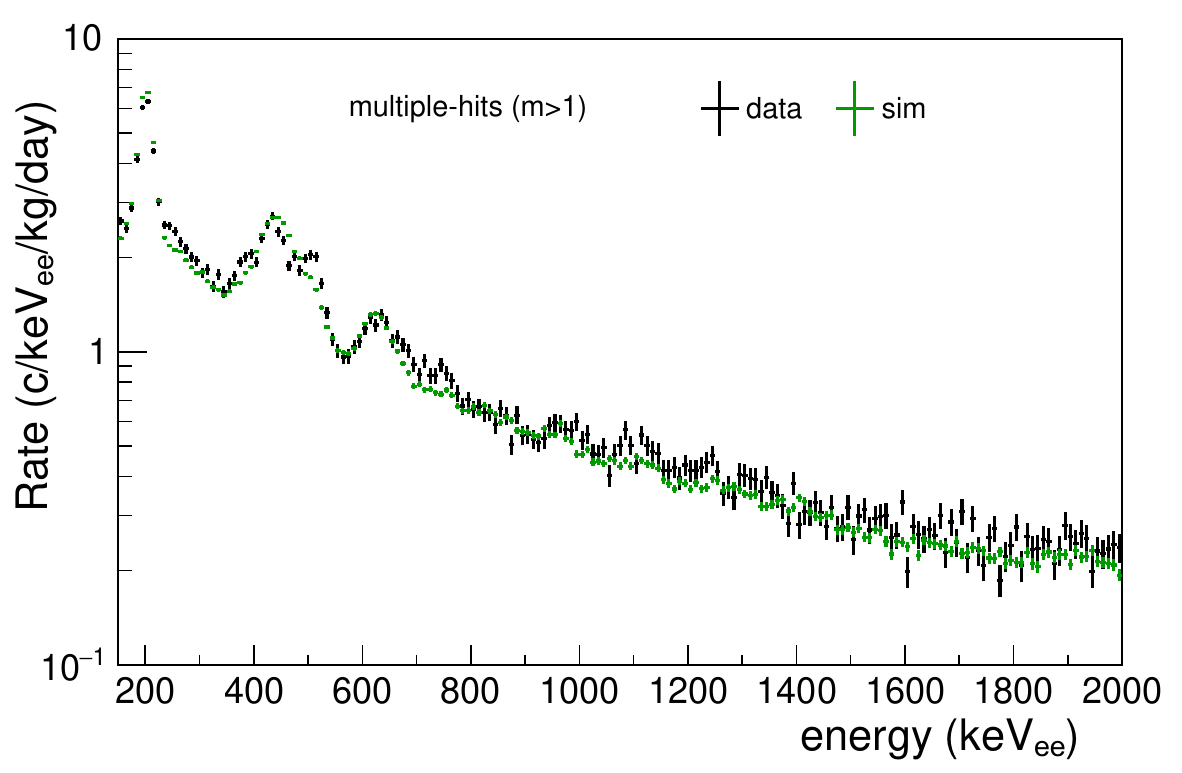}}
    \caption{\label{fig:HEsinglemulti} 
 Comparison between neutron calibration averaged rate for the nine ANAIS-112 modules (black) and the corresponding simulation using v9.4.p01 (green), assuming the ANAIS(1) QF$_\textnormal{Na}$ and a constant QF$_\textnormal{I}$=0.06, although the impact of the QF modelling in this energy range is not relevant. Left: single-hits. Right: multiple-hits.
}
\end{figure}

The high-energy region provides an important cross-check of the $^{252}$Cf calibration simulation, allowing to verify that the entire electromagnetic component is being properly modeled, without assumptions on the QF modelling.
Comparison with data revealed a significant excess in the simulated rate above 1\,MeV\textsubscript{ee} compatible with the features of \textsuperscript{128}I decay. A data-driven adjustment of the production of this isotope has been carried out, quantifying the overestimation of the capture cross-section for producing this isotope in the different Geant4 versions, as explained in Appendix\,\ref{app:I128prod}.
Figure~\ref{fig:HEsinglemulti} shows the comparison between experimental measurement and simulation using Geant4 v9.4.p01 for single-hit and multiple-hit events, summed over all detectors, after correcting the \textsuperscript{128}I capture cross-section. 
The agreement 
is highly satisfactory, although certain features, such as the structure around (400--500)\,keV$_{\textnormal{ee}}$ in the single-hit population, are not fully captured. Additionally, in the multiple-hit spectrum, two small peaks are observed around 500\,keV$_{\textnormal{ee}}$ and 750\,keV$_{\textnormal{ee}}$ that are not reproduced by the simulation. Their origin has not yet been identified, although the simulation indicates that they are induced by neutrons either in the detectors or in the nearby materials. 
Overall, the simulation is found to reproduce the high-energy spectra of all event populations with high accuracy.
Since the comparison between data and simulation at lower energies depends strongly on the QF model adopted, the different QF models are discussed in the following section before addressing this comparison in Section\,\ref{sec:comparison}.

\subsection{Quenching Factor models under analysis}
\label{sec:QFmodels}
 
QFs are introduced in the simulations to quench the energy deposited by sodium and iodine nuclear recoils before building the total electron-equivalent energy deposited in each ANAIS-112 module within the acquisition windows of the standard ANAIS and ANOD DAQ systems, which are the experimentally accessible observables. In the following subsections, the different models introduced in the simulations for the QF\textsubscript{Na} and  QF\textsubscript{I} will be justified and described.

\subsubsection{Sodium Quenching Factor, QF\textsubscript{Na}}\label{subsec::qfna}

\begin{figure}[t!]
\begin{center}
\includegraphics[width=0.79\textwidth]{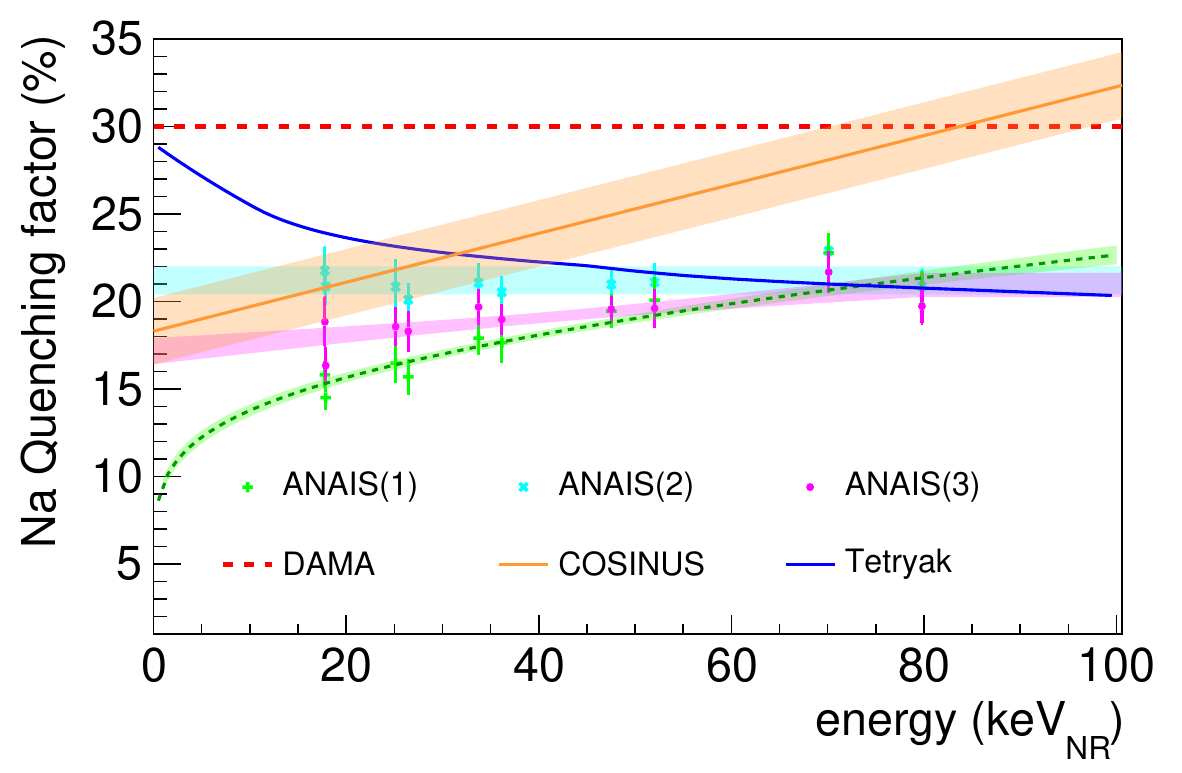}
\caption{\label{fig:NaQFmodels} Sodium quenching factor, QF$_{\rm Na}$, as a function of the nuclear recoil energy corresponding to DAMA constant quenching factor assumption (red dashed line)\,\cite{Bernabei:1996vj}, ANAIS(1) (green), ANAIS(2) (cyan), and ANAIS(3) (magenta) data points\,\cite{Cintas:2024pdu,phddavid}, the COSINUS QF model (orange)~\cite{PhysRevD.110.043010}, and the semi-empirical model of Tretyak (blue)\,\cite{Tretyak:2009sr}. The modified Lindhard fit to ANAIS(1) data (green short-dashed line and shaded region), the constant value for ANAIS(2) data (cyan shaded region) and the linear fit to ANAIS(3) data (magenta shaded region) are shown. 
Shaded bands indicate the $1\sigma$ uncertainties of the corresponding fits and models, where available.
}
\end{center}
\end{figure}

Different QF\textsubscript{Na} models will be introduced in the simulation and set against the experimental measurements under irradiation with $^{252}$Cf source:

\begin{itemize}
  \item {\bf DAMA/LIBRA QF}. 
  QF$_\textnormal{Na, DAMA}$ = 0.30 \cite{Bernabei:1996vj} (see Section\,\ref{sec:intro}).

   \item {\bf ANAIS-TUNL QF}. 
   Different approaches have been considered to describe the energy dependence of the QF$_{\rm Na}$ derived with the different calibration methods: 
   \begin{itemize}
       \item ANAIS(1)-QF$_{\rm Na}$. First, a {\it linear model} was used for parameterizing the QF$_{\rm Na}$(E) dependence.
       Experimental data  derived using ANAIS(1) calibration were linearly fitted, extrapolating the linear behaviour up to an energy of 
       80\,keV\textsubscript{NR}.
       This linear extrapolation is not extended to higher energies because it would yield 
       QF\textsubscript{Na} values greater than 0.4, not supported by measurements.
       Beyond that energy, 
       a constant QF value is assumed. Several different boundary energy values were tested, and the effect on the results was found to be minimal. 
   However, the compatibility between the ANAIS(1) and COSINE-100 data\,\cite{Lee:2024unz} (see Figure\,\ref{fig:NaQFmodels_ANAIS1}) and the fact that the crystal manufacturer was the same for both, allow us to combine the measurements into a single dataset to perform the fit using the {\it modified Lindhard model}.
    Although the original Lindhard theory fails to reproduce the measured QF\textsubscript{Na} 
      values in NaI(Tl) scintillators, resulting in higher QF\textsubscript{Na}, a modified version of the Lindhard model is used here to try to accommodate the discrepancy. Following \cite{Chagani:2008in}, the modified model maintains the original functional form of the Lindhard theory, but introduces two free parameters $p_0$ and $p_1$,
        \begin{equation}
    \textnormal{QF}(E_{\textnormal{NR}}) = \frac{p_0 g(\epsilon)}{1 + p_0 g(\epsilon)}.
    \label{eqlind}
    \end{equation}

    The function $g(\epsilon)$ depends on the dimensionless energy variable \(\epsilon = p_1 E_{\text{NR}}\), defined as $g(\epsilon) = 3\epsilon^{0.15} + 0.7\epsilon^{0.6} + \epsilon$ \cite{Lewin:1995rx}.

    Figure\,\ref{fig:NaQFmodels_ANAIS1} shows the ANAIS(1)+COSINE-100 data and corresponding fit, which performs well, and the resulting parameters are consistent with those reported in Ref.\,\citealp{COSINE-100:2019brm}. 
    The impact of the steeper decline at low recoil energies of the modified Lindhard model with respect to the linear fit will be analyzed in Section\,\ref{sec:comparison}.

    \item ANAIS(2)-QF$_{\rm Na}$. The QF derived from the ANAIS(2) calibration method can be considered independent on the energy as commented in Section\,\ref{sec:TUNL}: 0.210$\pm$0.003.
    \item ANAIS(3)-QF$_{\rm Na}$. The QF derived from the ANAIS(3) calibration method is not compatible with the COSINE-100 dataset, and the fit to the modified Lindhard model is not meaningful. Only the linear fit will be considered in the following for this calibration method. 
    \end{itemize}

\begin{figure}[t!]
\begin{center}
\includegraphics[width=0.79\textwidth]{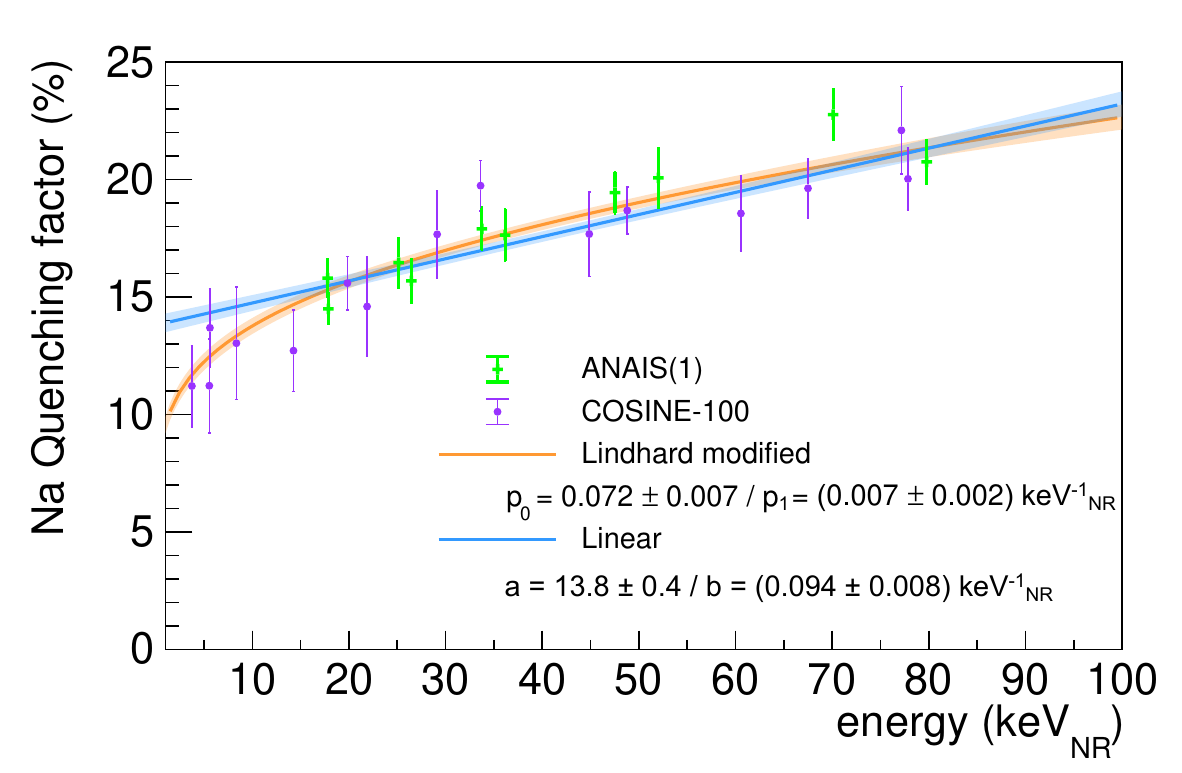}
\caption{\label{fig:NaQFmodels_ANAIS1} Sodium quenching factor, QF$_{\rm Na}$, as a function of the nuclear recoil energy corresponding to ANAIS(1) calibration method (green) and COSINE-100\,\cite{Lee:2024unz} (violet) measurements together with the linear (blue) and modified Lindhard (orange) fits describing the energy dependence of QF$_{\rm Na}$. The corresponding fit parameters are also shown.}
\end{center}
\end{figure}

 \item {\bf COSINUS QF}. The QF measurement carried out by the COSINUS experiment\,\cite{PhysRevD.110.043010} has some interesting features which singled it out with respect to the others. The experiment operates at temperatures of the order of mK, which introduces a new dependence in the comparison, because temperature is expected to affect the light production mechanisms\,\cite{McGregor:2018} and eventually its quenching\,\cite{Lee:2021aoi}. The experiment features NR discrimination which allows to disentangle signal from background events. Finally, the QF for scintillation is more directly drawn from data because light and heat signals for any energy deposition are simultaneously measured, enabling a better reconstruction of the total energy released. It can be observed in Figure\,\ref{fig:NaQFmodels} that the values are slightly higher than those of other measurements, but showing a similar energy dependence.  
 \item {\bf Tretyak QF}. Semi-empirical models such as the one proposed by Tretyak\,\cite{Tretyak:2009sr}, based on the Birks' theory on scintillation, were proposed to phenomenologically model QF dependences. However, this model is not supported by recent measurements, as it predicts a decreasing QF\textsubscript{Na} with energy. 
The model could not provide a satisfactory fit to the ANAIS data. The Tretyak model shown in 
Figure\,\ref{fig:NaQFmodels} uses a value of $k_B = 6.5 \times 10^{-3}$~g/(MeV\,cm$^2$), as suggested in\,\cite{Tretyak:2009sr}, which reproduces the experimental results reported in\,\cite{Chagani:2008in}.
\end{itemize}

Figure\,\ref{fig:NaQFmodels} summarizes the different QF\textsubscript{Na} models that will be compared in Section\,\ref{sec:comparison}.

\subsubsection{Iodine Quenching Factor, QF\textsubscript{I}}\label{subsec::qfi}

\begin{figure}[t!]
\begin{center}
\includegraphics[width=0.7\textwidth]{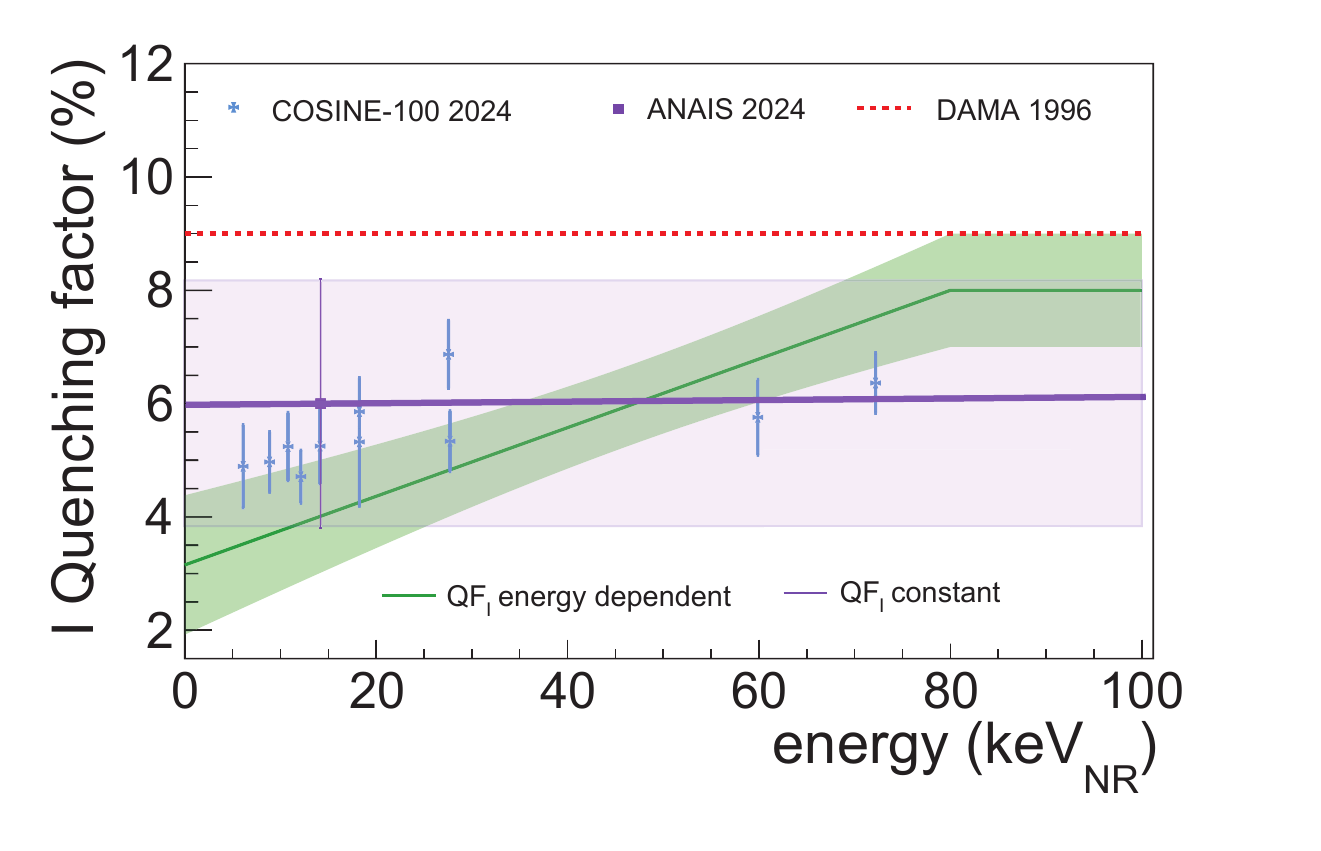}
\caption{\label{fig:IQFmodels}Iodine quenching factor, QF$_{\rm I}$, as a function of the nuclear recoil energy. Comparison of the DAMA constant quenching factor assumption (red dashed line)\,\cite{Bernabei:1996vj}, the measurement for an ANAIS-like crystal performed at TUNL (violet)\,\cite{Cintas:2024pdu,phddavid} and the corresponding energy-independent QF\textsubscript{I} model (violet solid line), the COSINE-100 measurements (blue)\,\cite{Lee:2024unz}, and the energy-dependent QF$_{\rm I}$ model tested in this work (green). 
}
\end{center}
\end{figure}

In the case of the QF\textsubscript{I}, the number of measurements and recoil energies available are scarce for precisely modelling (see Figure\,\ref{fig:NaQFcomparison}). Figure\,\ref{fig:IQFmodels} shows the QF\textsubscript{I} models considered in this work and described below.

\begin{itemize}
\item {\bf DAMA/LIBRA QF}. 
QF$_\textnormal{I, DAMA}$=0.09\,\cite{Bernabei:1996vj} (see Section\,\ref{sec:intro}).
\item {\bf ANAIS-TUNL QF}. 
In this work, different modelling of the QF\textsubscript{I} dependence on energy will be considered: 
\begin{itemize}
\item {\em Constant QF}. An energy-independent QF$_\textnormal{I}$=0.06$\pm$0.02, as explained in Section\,\ref{sec:TUNL}. This QF model is fully consistent with the available experimental measurements from ANAIS and COSINE-100, as shown in Figure\,\ref{fig:IQFmodels}.
\item {\em Energy dependent QF}. 
Because a fit to a modified Lindhard model of the available experimental data (following the same procedure previously explained for the QF\textsubscript{Na}) yielded a value of $p_1$ compatible with zero, for the energy dependent QF\textsubscript{I} we consider a single linear benchmark.To highlight the differences with respect to the constant-QF model, we test the steepest linear energy dependence that remains  compatible with the experimental data within the uncertainties. The proposed QF\textsubscript{I} increases linearly from 0.04 to 0.08 over the energy range (14-80)\,keV\textsubscript{NR}. The same linear dependence is extrapolated below 14\,keV\textsubscript{NR} and a constant value of 0.08 is assumed above 80\,keV\textsubscript{NR}. Other dependences  closer to the experimental data were also explored, finding minor differences in the results. 
\end{itemize}
\end{itemize}

\subsection{Normalization and correction of the simulated spectra}
\label{sec:DetResponseSim}

The simulated spectrum is normalized using the measurement livetime and the activity of the $^{252}$Cf source on the calibration date, without any additional normalization factors or fitting. This enables a direct comparison with the measured spectra, highlighting the sensitivity of the results to the assumed QF models. 

\begin{figure}[t!]
\begin{center}
\includegraphics[width=0.49\textwidth]{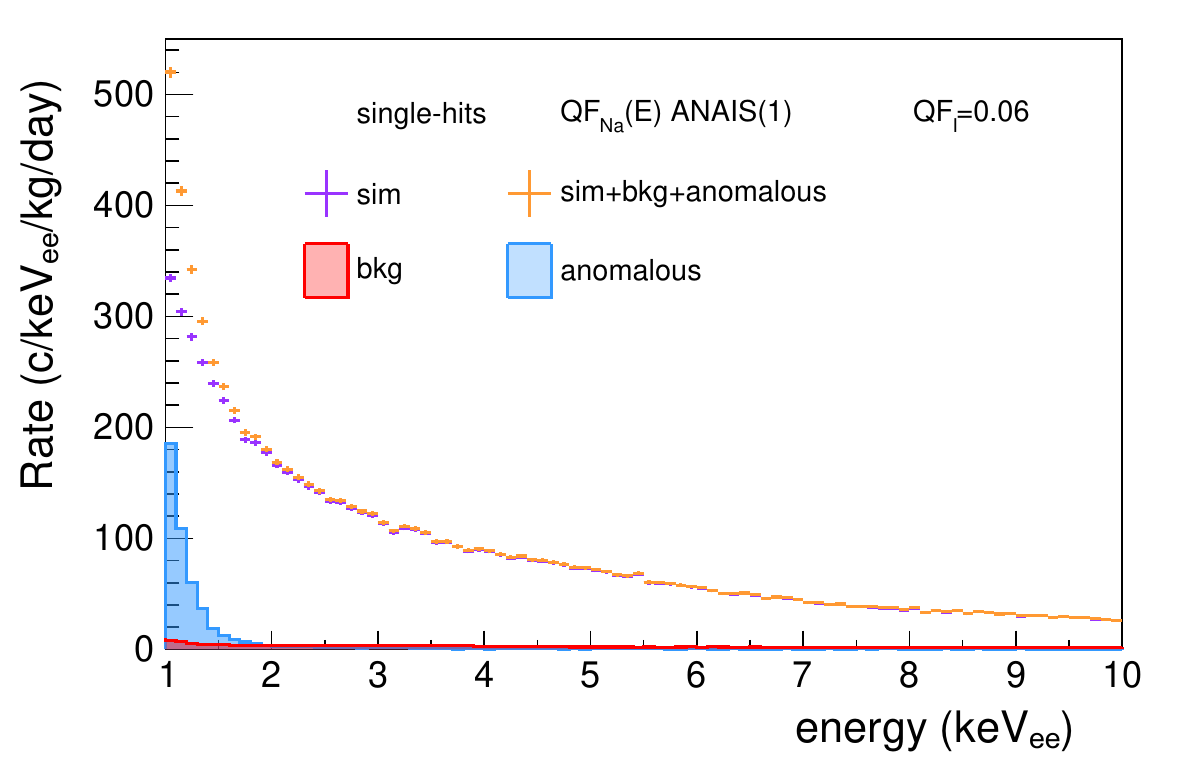}
\includegraphics[width=0.49\textwidth]{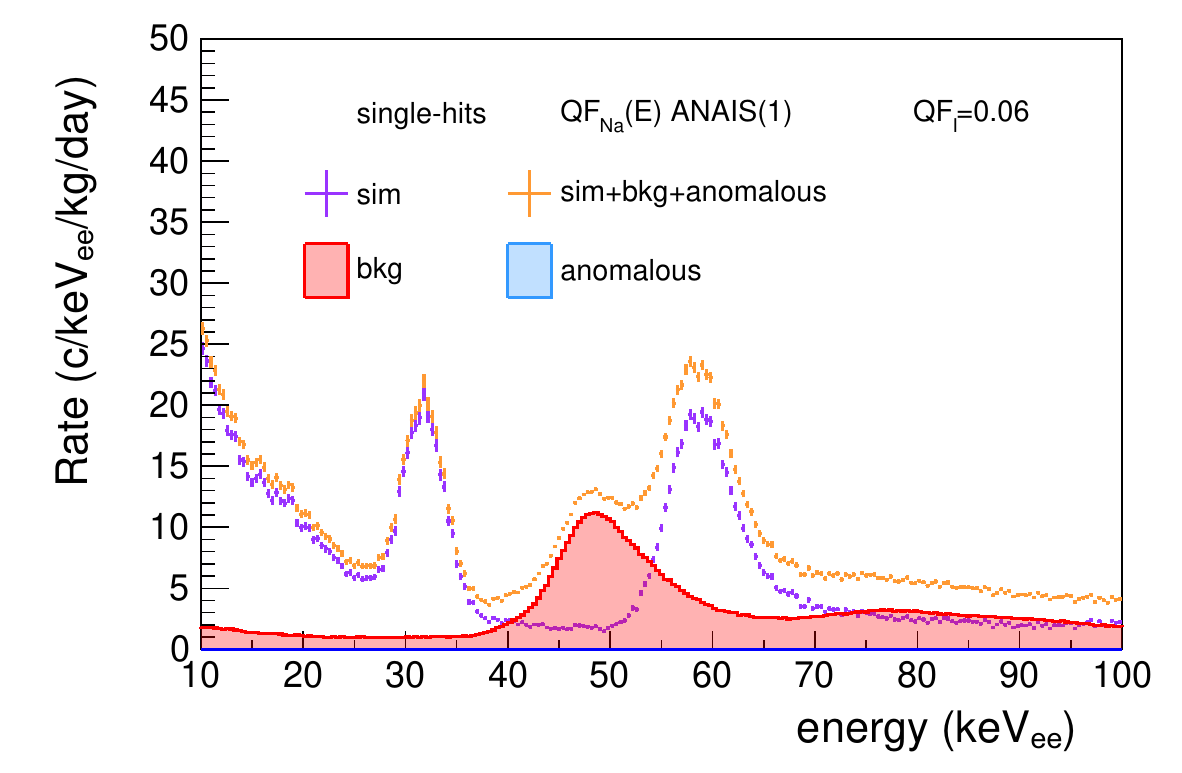}
\includegraphics[width=0.49\textwidth]{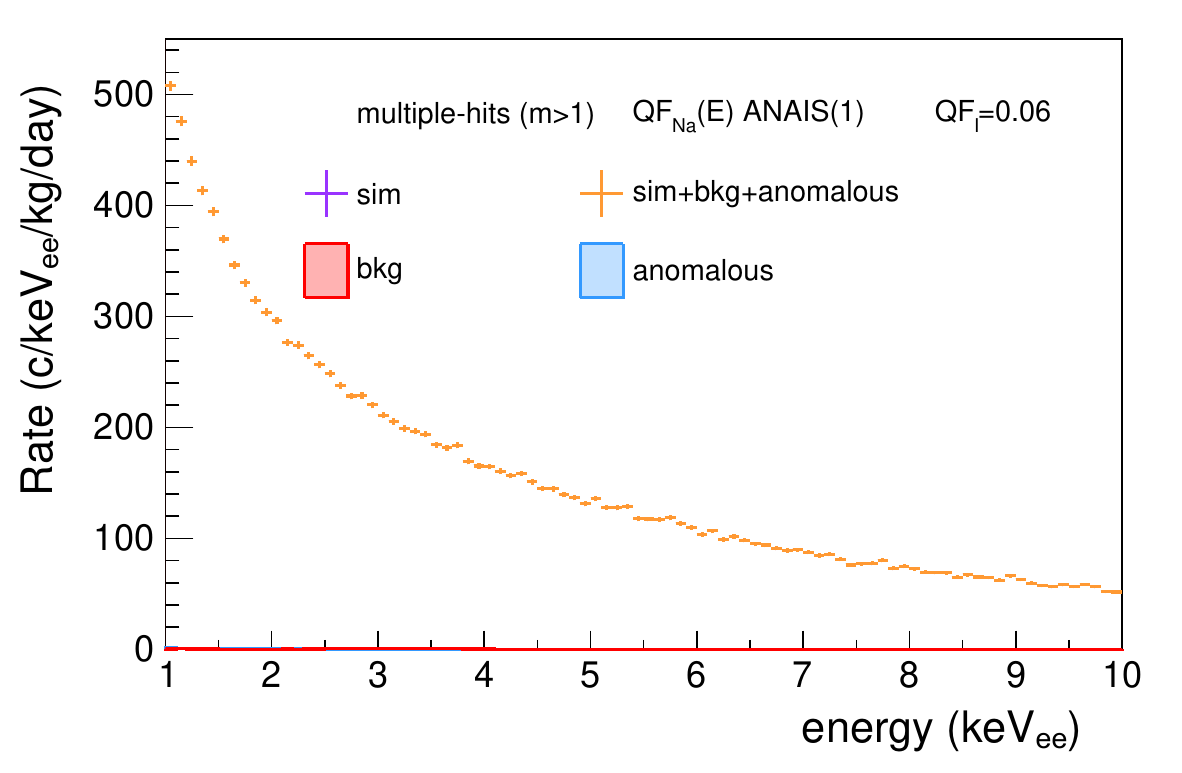}
\includegraphics[width=0.49\textwidth]{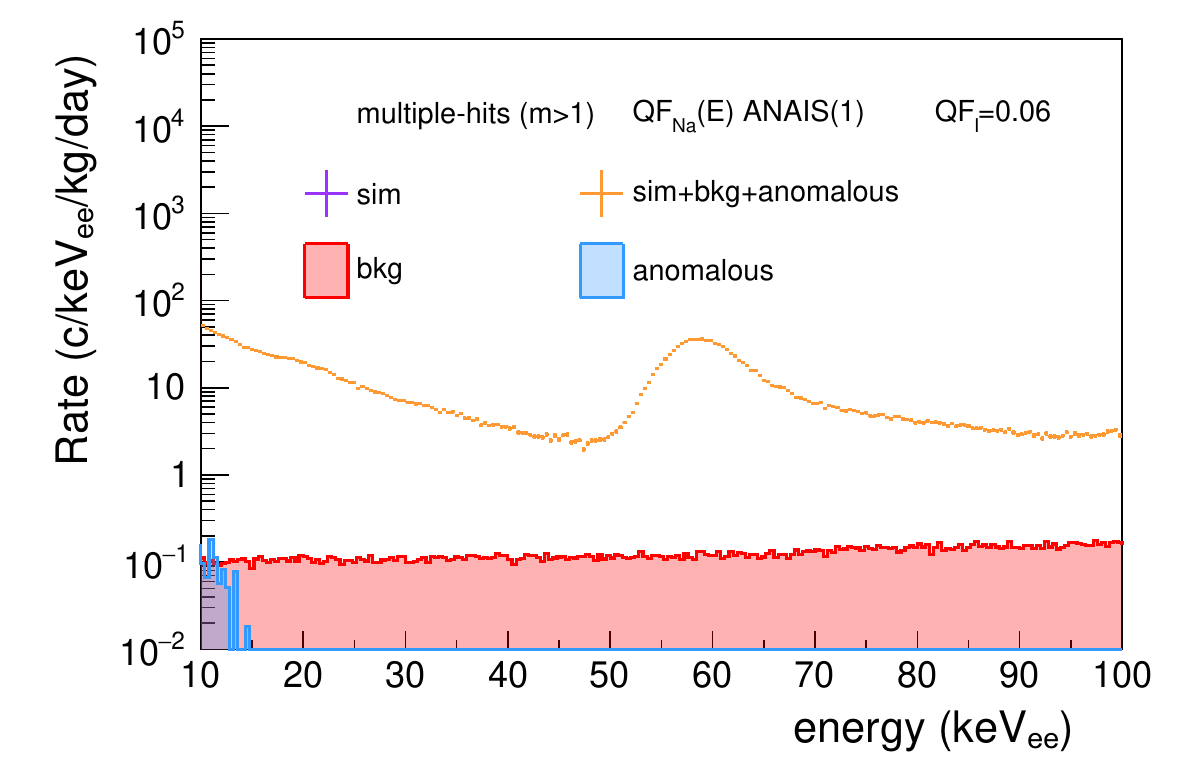}
\caption{\label{fig:añadecosas} Experimental inputs added to the neutron simulation, which include the measured background in ANAIS (red shaded histogram) and the anomalous event population identified with the ANOD DAQ (blue shaded histogram). The figure shows the simulated spectrum before (violet) and after (orange) incorporating these contributions. The ANAIS(1) QF$_\textnormal{Na}$ model and a constant QF$_\textnormal{I}$=0.06 are considered. The left panel displays the low-energy region, while the right panel covers the medium-energy range for single-hits (upper panels) and multiple-hits (lower panels). For the multiple-hits panels, the simulated spectrum (violet) is overlaid by the total spectrum (orange).}
\vspace{-0.2cm}
\end{center}
\end{figure}

Two additional corrections need to be applied before comparing the simulated spectra with the measurements. 
On the one hand, 
the background spectrum acquired prior to the neutron calibration, conveniently normalized to the effective exposure of each calibration run, is added to the simulation.
On the other hand, the contribution of anomalous events, passing the filtering protocols, and considered responsible for the excess over the background model in the (1--2)\,keV$_{\textnormal{ee}}$ energy region observed in ANAIS-112, should be accounted for. 
Its contribution is estimated with the ANAIS-ANOD synchronized event tree from the neutron calibration acquired with the complete ANOD system by applying the conservative cut explained in Section\,\ref{sec:anod_filtering}. 
Figure\,\ref{fig:añadecosas} shows the contribution to the $^{252}$Cf calibration spectrum that will be added to the simulation.  It can be observed that the effect is only significant in the single-hit spectrum below 2\,keV$_{\textnormal{ee}}$. 
However, this is particularly important when drawing conclusions about the QF$_{\textnormal{I}}$, as will be shown in Section\,\ref{sec:comparison}. 
These two corrections will be applied to all event populations and energy ranges, although they are only relevant for single-hit events.

\section{Comparison between data and simulation across the proposed QF models}
\label{sec:comparison}

The comparison between data and simulations allows us to draw qualitative conclusions on the capability of the different QF models proposed in Section\,\ref{sec:QFmodels} for reproducing the measurements. The effect of the QF is relevant in the (1--100)\,keV$_{\textnormal{ee}}$ energy range that will be systematically compared for each QF modelling in the following subsections for the single-hit, multiple-hit, and total populations. To ease this comparison, two parameters will be used: the ratio of the number of events in the simulation over those in the measurement and the agreement between data and simulation, quantified by the reduced chisquare, $\chi^2$/ndf, for each energy range. In what follows, we will first check the DAMA/LIBRA QF for sodium and iodine recoils against ANAIS-112 data; then we will start by comparing different QF$_\textnormal{Na}$ modelling with an energy-independent QF$_\textnormal{I}$=0.06; finally, we will compare different QF$_\textnormal{I}$ models to conclude which is the best description of ANAIS-112 data within the proposed modelling. Because both, measurement and simulation, are consistent across the nine modules, we will show averaged rates. Table\,\ref{tab:QF_comparison} summarizes the results for the different QF models set against the experimental data.

\subsection{DAMA/LIBRA QF}

\begin{figure}[t!]
    \centering
    {\includegraphics[width=0.45\textwidth]{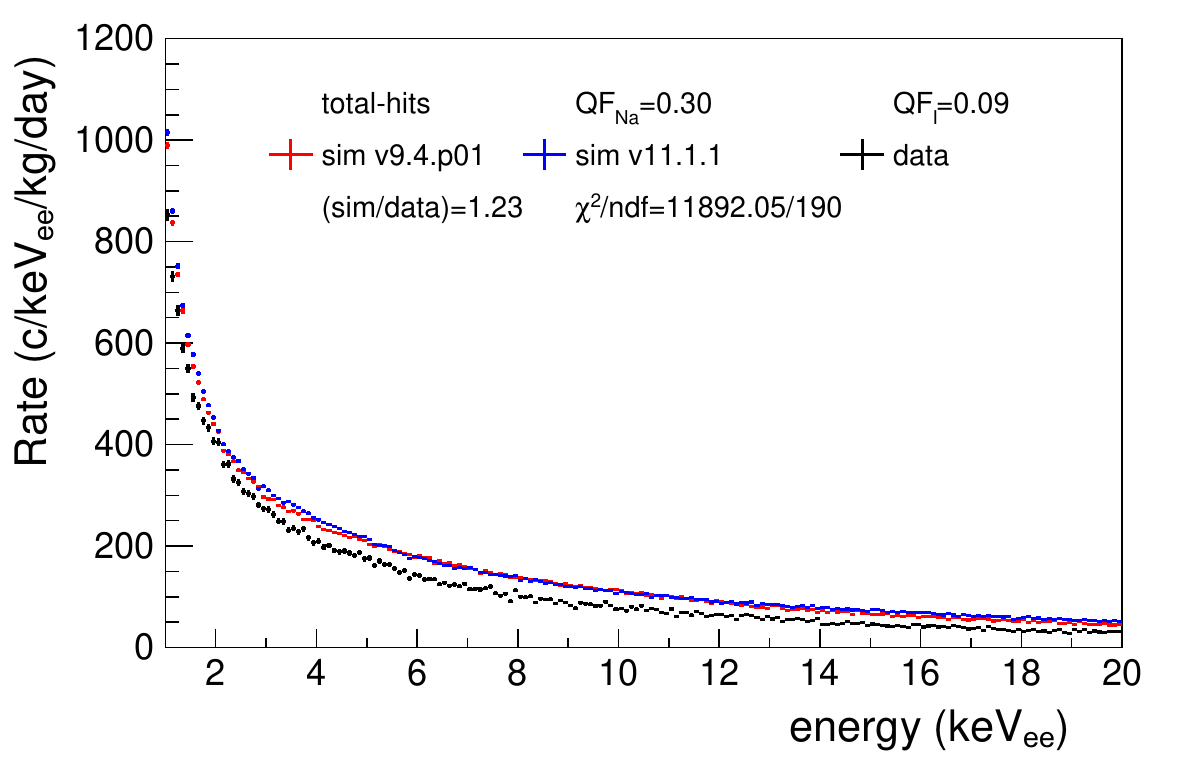}}
    {\includegraphics[width=0.45\textwidth]{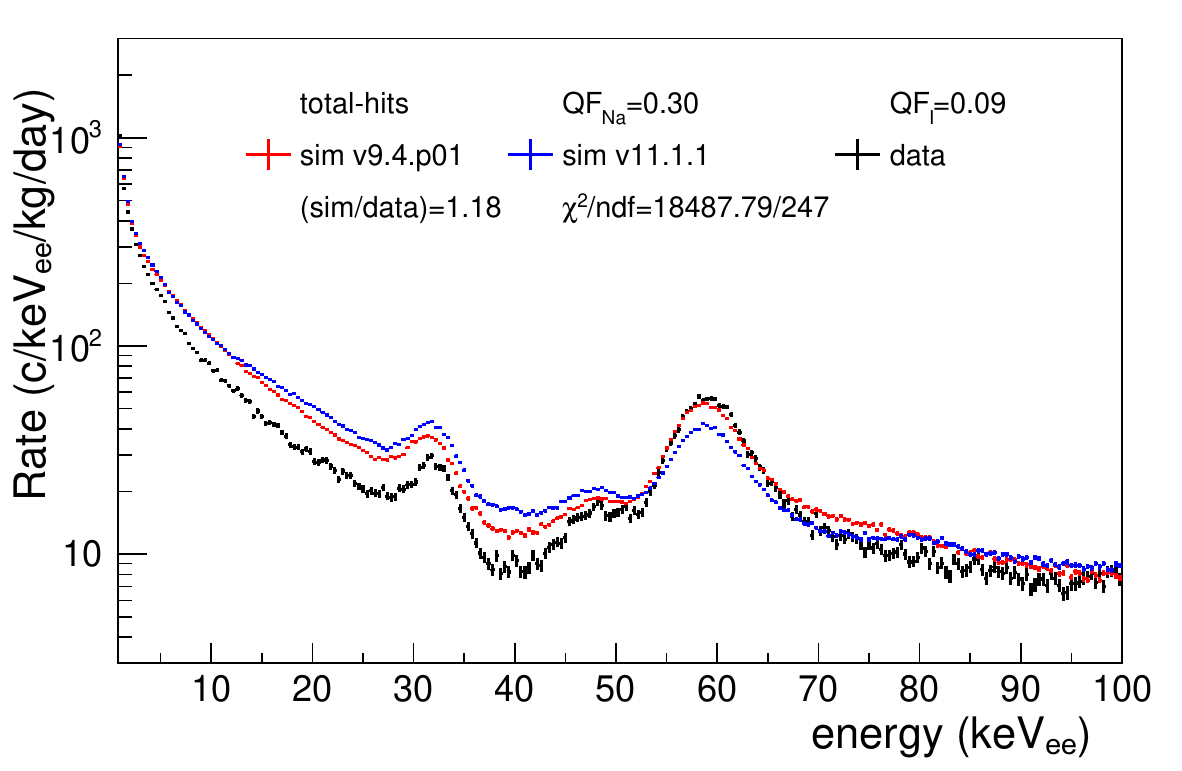}}
    {\includegraphics[width=0.45\textwidth]{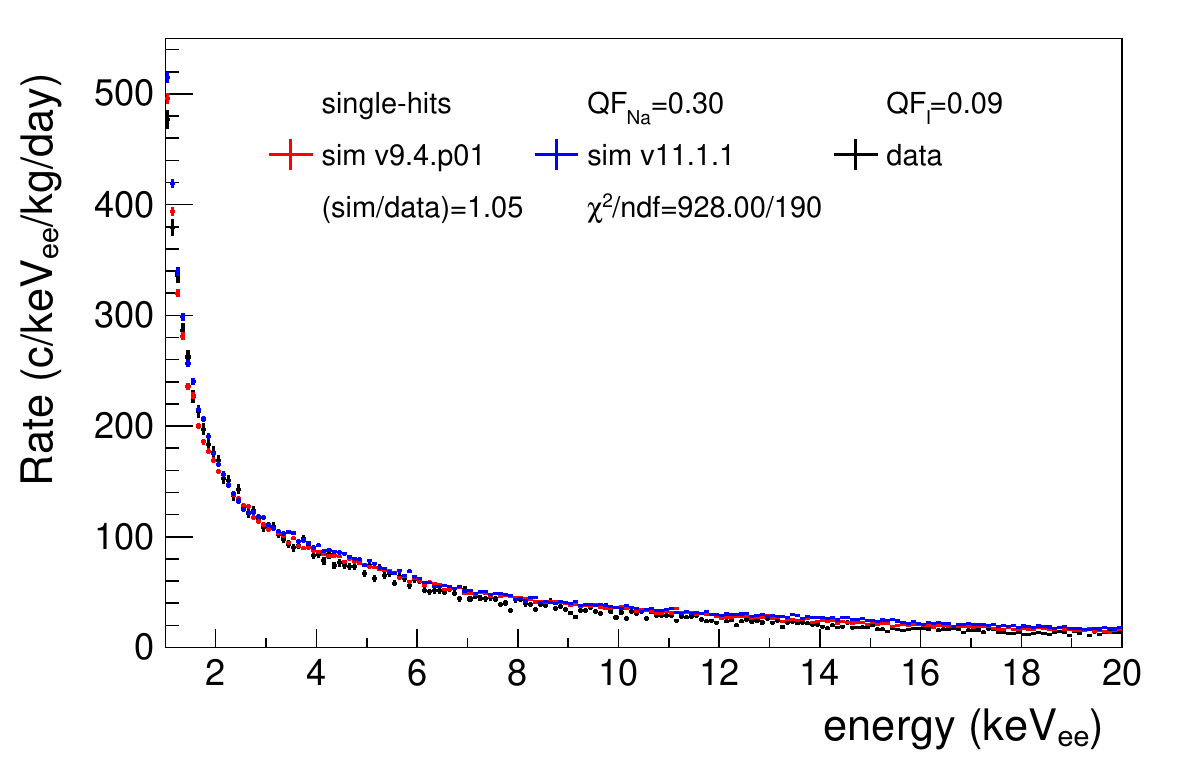}}
    {\includegraphics[width=0.45\textwidth]{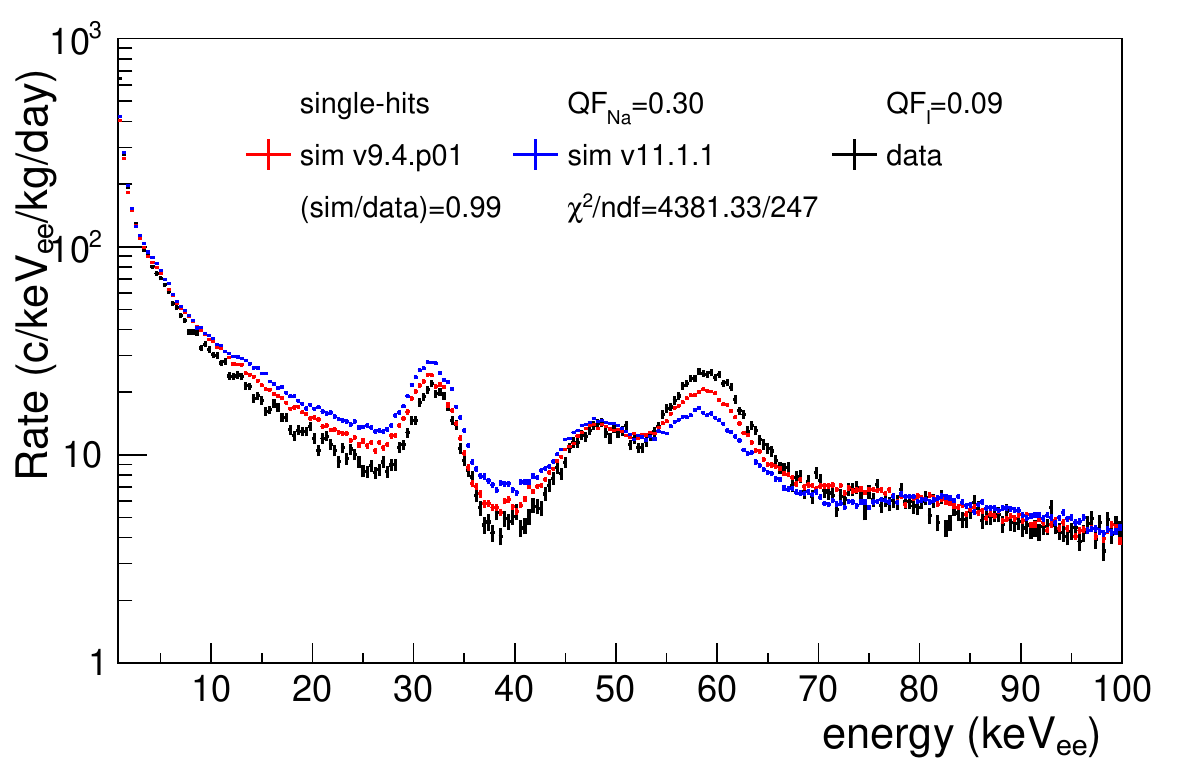}}
    {\includegraphics[width=0.45\textwidth]{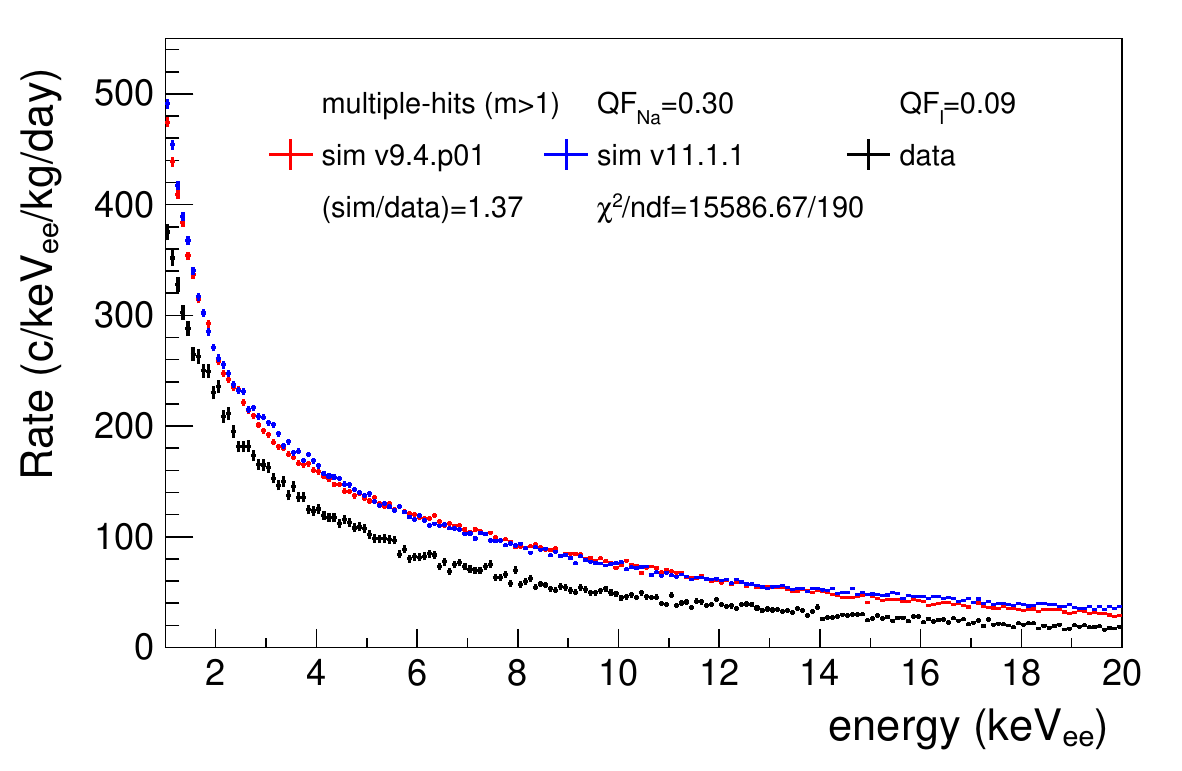}}
    {\includegraphics[width=0.45\textwidth]{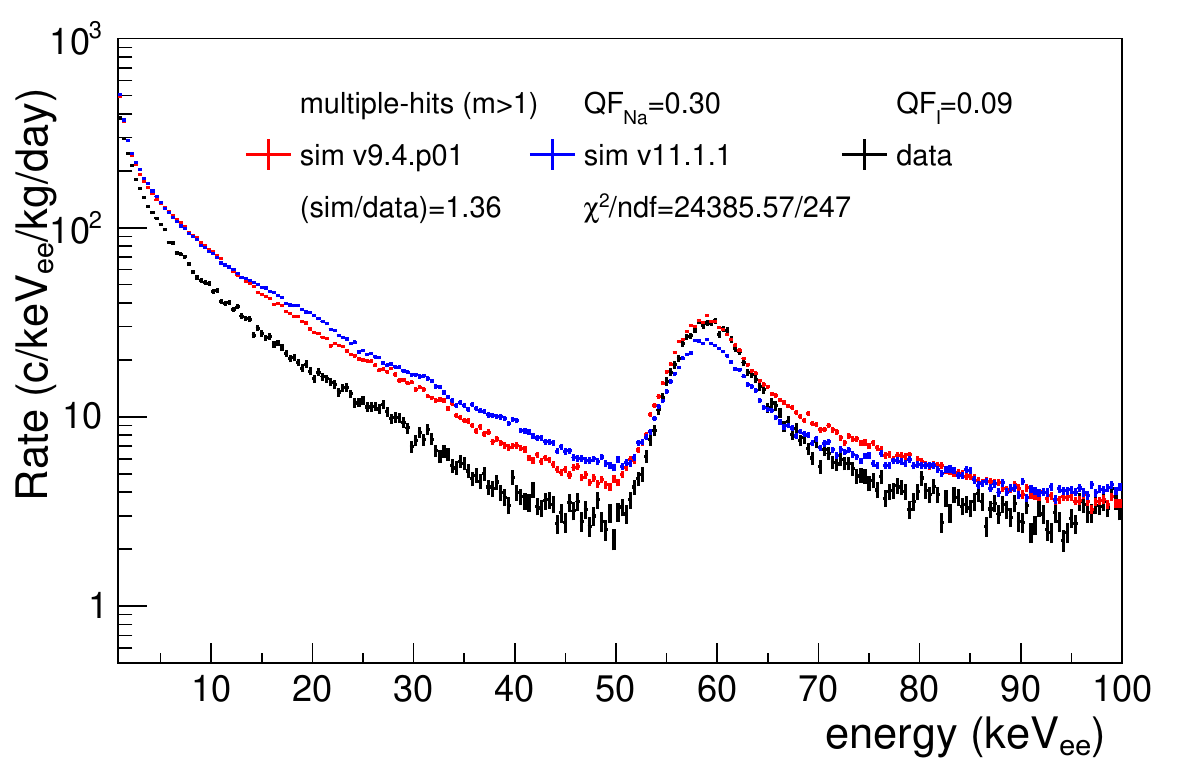}}
    \caption{\label{fig:DAMATotal} 
Comparison between the averaged energy spectra measured in the west-face neutron calibration (black) and the corresponding simulations using the DAMA/LIBRA QF for the total events (upper panels), single-hit (middle panels) and multiple-hit populations (lower panels). Simulated spectra obtained using Geant4 versions v9.4.p01 (red) and v11.1.1 (blue) are shown. The ratios between the number of events in the simulation with v9.4.p01 and experimental data, as well as $\chi^2$/ndf values for each energy range are shown in each panel. 
}
\end{figure}

Figure\,\ref{fig:DAMATotal} shows the averaged energy spectra obtained 
for the total (upper panels), single-hit (middle panels) and multiple-hit (lower panels) populations. The figure shows both the (1--20)\,keV$_{\textnormal{ee}}$ (left panels) and the (1--100)\,keV$_{\textnormal{ee}}$ (right panels) energy regions, and the measurement is compared with the simulations using Geant4 v9.4.p01 (red) and v11.1.1 (blue).

Single-hit events are nicely reproduced at low energies. However, the agreement becomes less satisfactory as the energy increases. It is within the multiple-hit population that the discrepancy between data and simulation becomes most evident. Multiple-hit events are clearly overestimated, being 1.37 the ratio between simulation and data in the (1--20)\,keV$_{\textnormal{ee}}$ region. This overestimation is not uniform; for example, the inelastic peak region is accurately reproduced, indicating that the discrepancy cannot be attributed to a global scaling factor across the spectrum. Altogether, it can be concluded that the DAMA/LIBRA QF results in clear discrepancies with the ANAIS-112 neutron calibration data, which does not depend on the Geant4 version employed.

\subsection{Sodium Quenching Factor models}

In this section, we will change the QF\textsubscript{Na} across different modelling, while keeping QF\textsubscript{I} constant at a value of 0.06.

\subsubsection{ANAIS-TUNL QF}

\begin{figure}[t!]
    \centering
     {\includegraphics[width=0.46\textwidth]{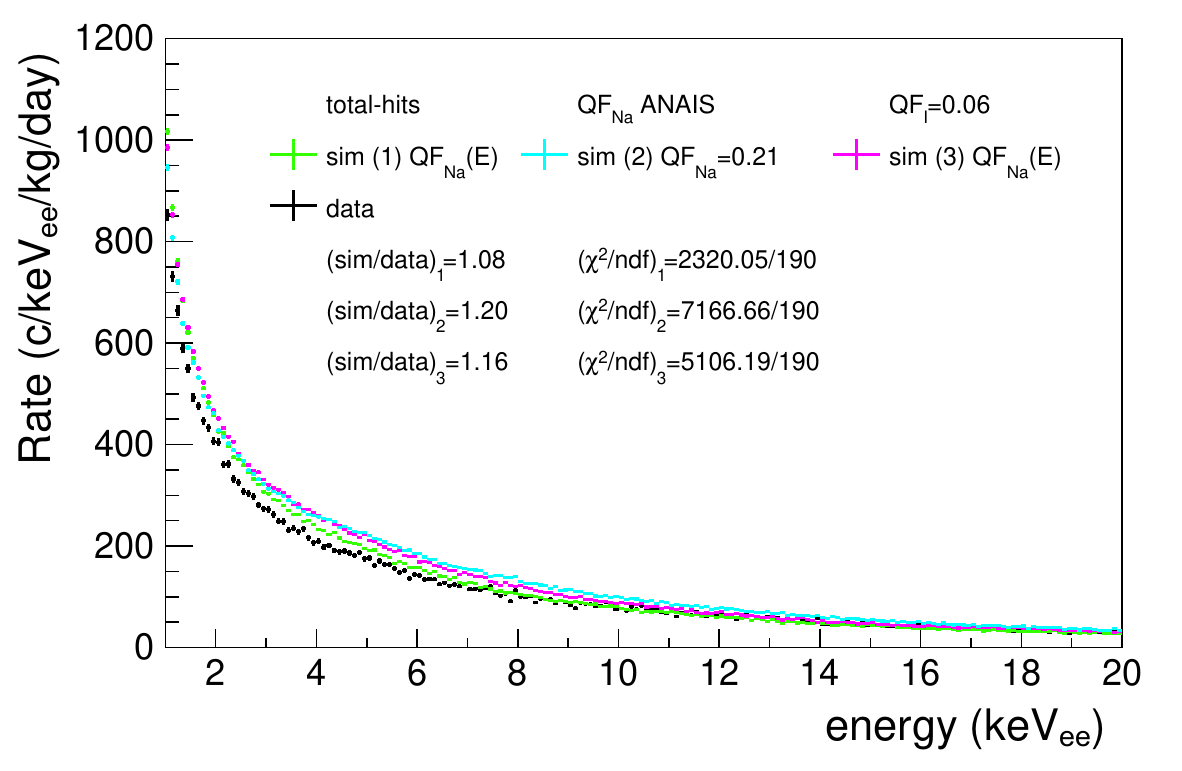}}
    {\includegraphics[width=0.46\textwidth]{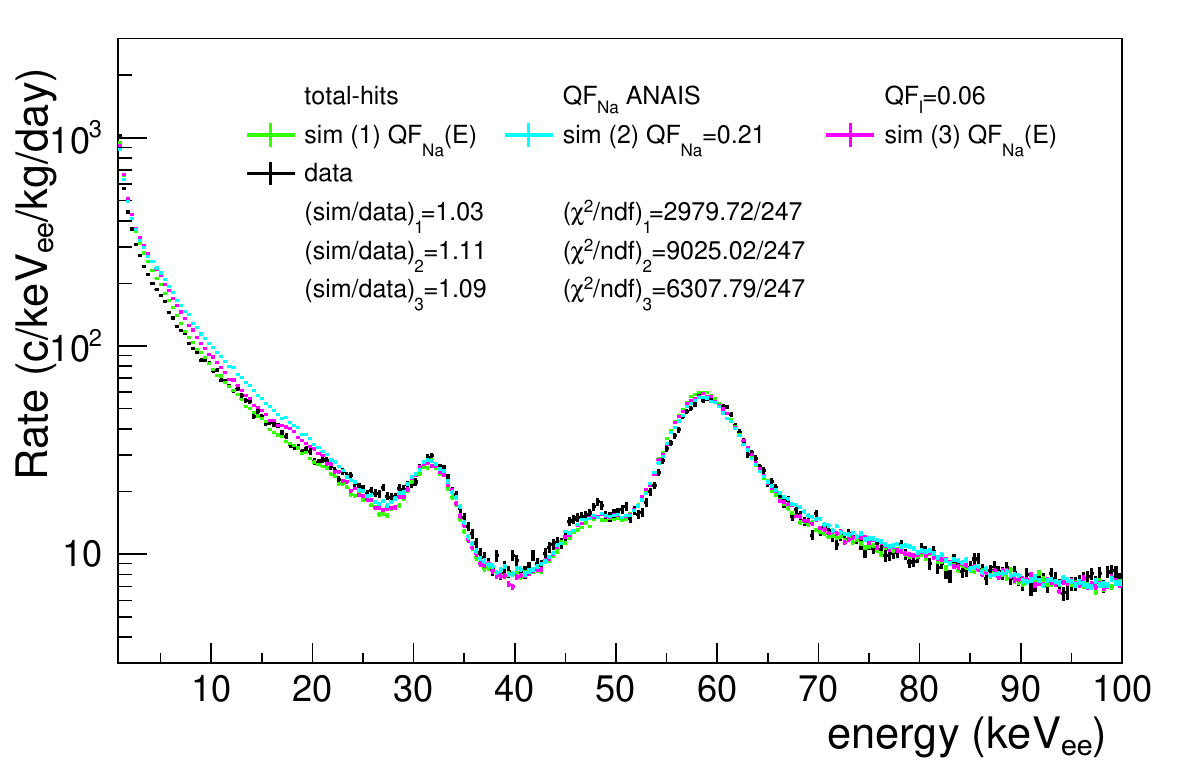}}
    {\includegraphics[width=0.46\textwidth]{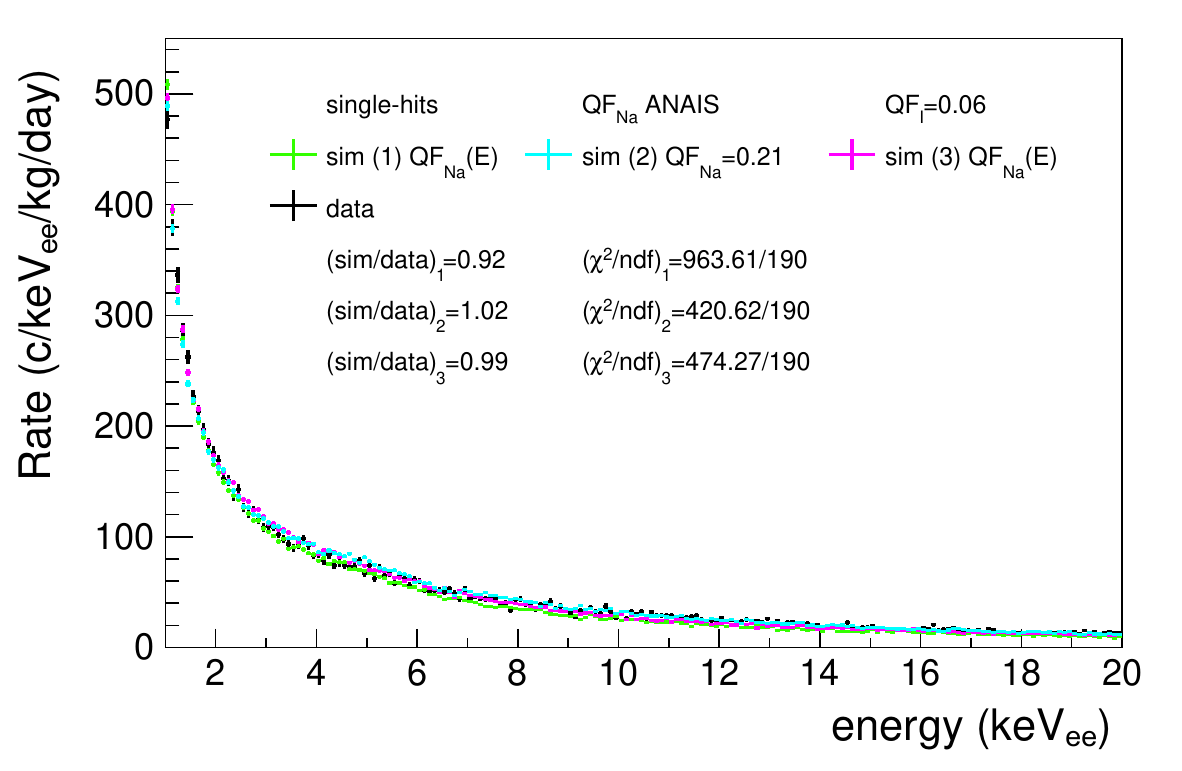}}
    {\includegraphics[width=0.46\textwidth]{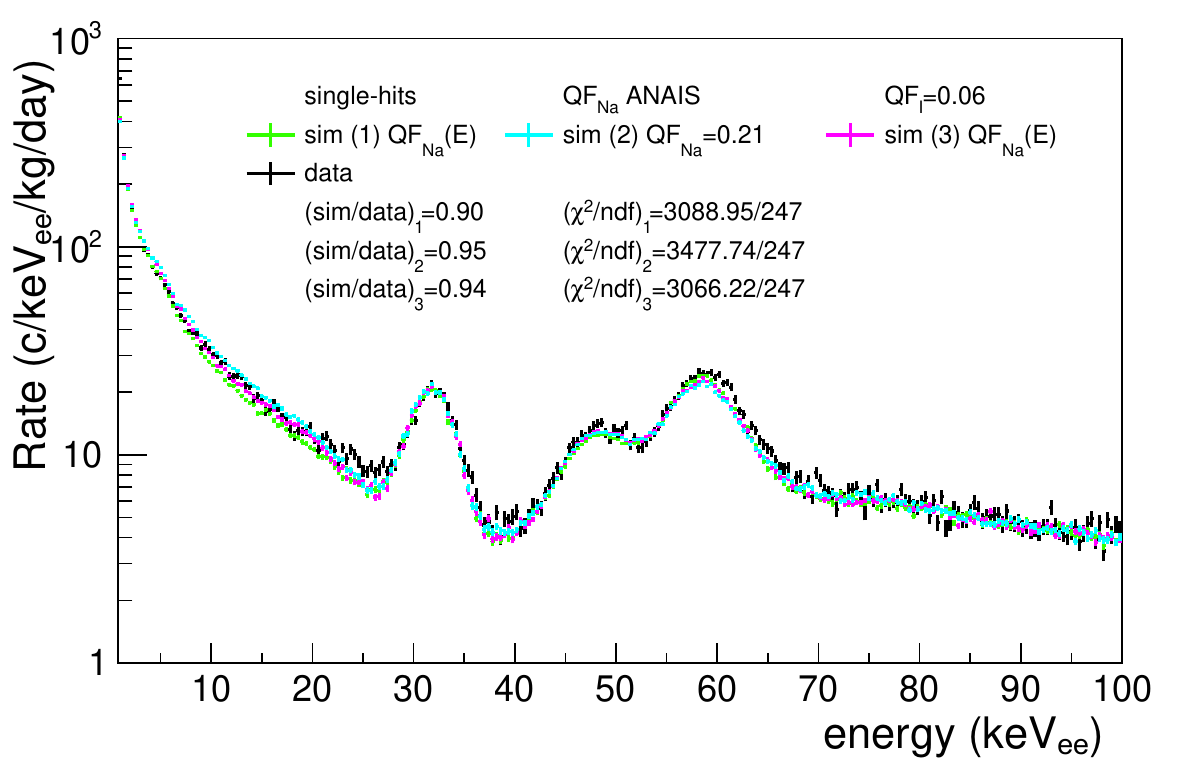}}
    {\includegraphics[width=0.46\textwidth]{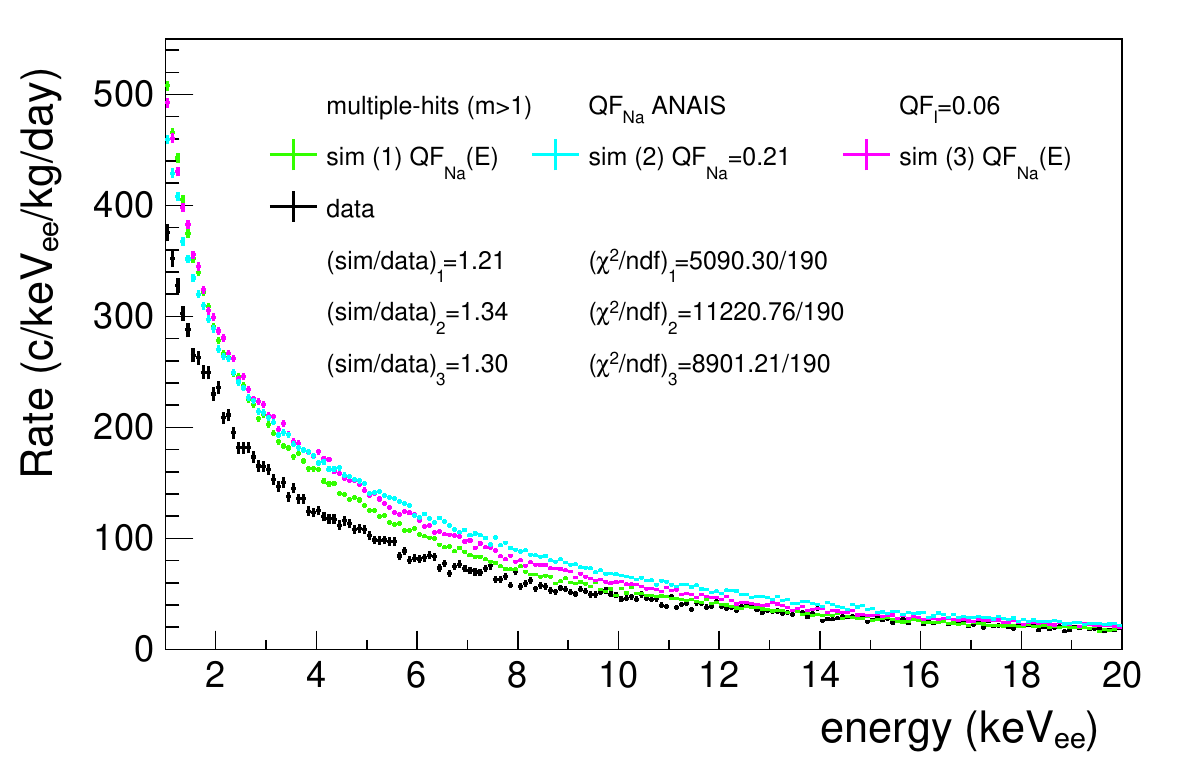}}
    {\includegraphics[width=0.46\textwidth]{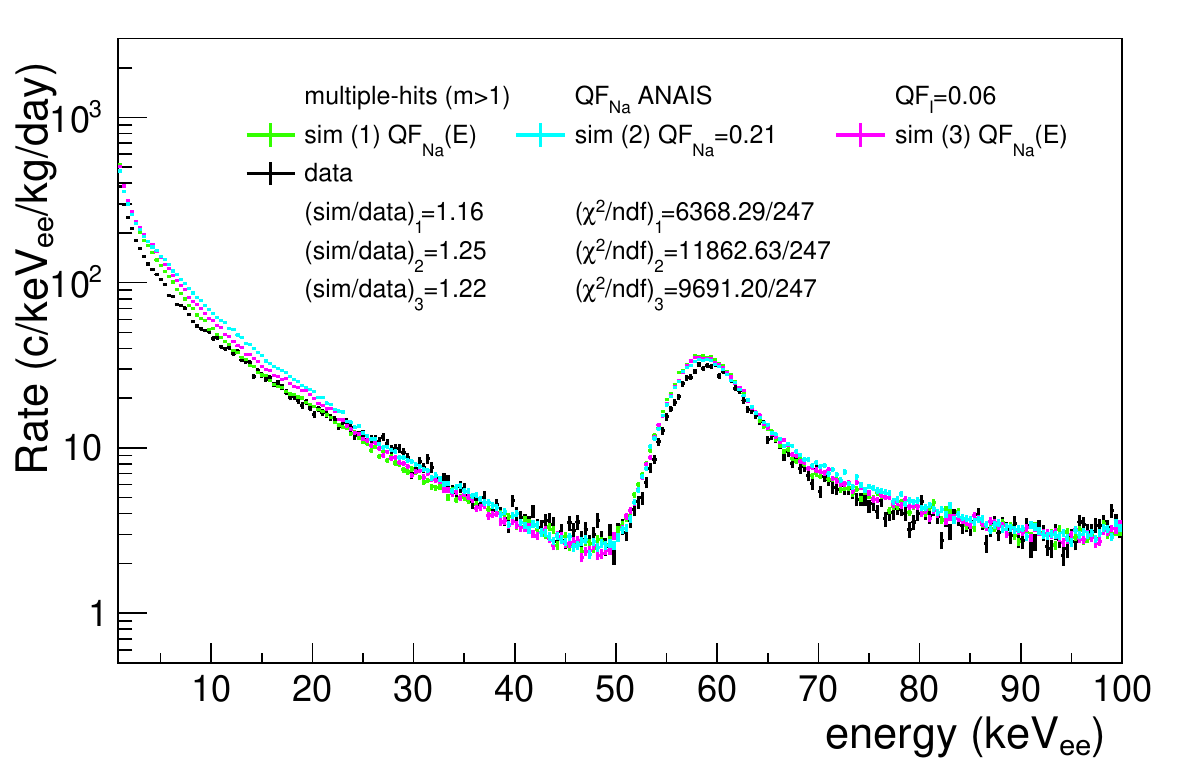}}
    \caption{\label{fig:QFanaistodos} As in Figure\,\ref{fig:DAMATotal}, but for the simulations using the different QF models proposed in Section\,\ref{subsec::qfna} for the ANAIS crystals: ANAIS(1)--Lindhard (green), ANAIS(2)--constant (cyan), and ANAIS(3)--linear (magenta). For iodine, a constant QF\textsubscript{I}=0.06 is assumed. 
    }
\end{figure}

Figure\,\ref{fig:QFanaistodos} compares measurements and simulations for the total, single- and multiple-hit populations in the averaged spectra of all nine ANAIS detectors for the three ANAIS-TUNL QF\textsubscript{Na} models (see Section\,\ref{subsec::qfna}). The differences between the simulated spectra obtained with the various QF\textsubscript{Na} models are very subtle, and become relevant only below 30\,keV$_{\textnormal{ee}}$, where the response is dominated by NR. It can be concluded that all three models reproduce the three populations well, in terms of spectral shape and absolute rate.

Despite the small differences below 30\,keV$_{\textnormal{ee}}$, the comparison is sufficiently sensitive to discriminate among the proposed QF\textsubscript{Na} models. 
Among them,  
ANAIS(1)--Lindhard model provides the best overall agreement with the measured spectra, particularly for the total and multiple-hit populations. Although ANAIS(2)--constant and ANAIS(3)--linear models better reproduce the low-energy single-hit spectrum, this comparison is also sensitive to the assumed QF\textsubscript{I} which is kept fixed here. ANAIS(2) model gives the poorest overall description among the tested models, with a modest advantage over ANAIS(3)--linear model only for low-energy single hits, so it can be concluded that the ANAIS-112 neutron calibration data are more compatible with energy-dependent QF\textsubscript{Na} models.

The agreement between data and simulation is significantly better using any of the ANAIS QF models than using the DAMA/LIBRA QF.

\subsubsection{Other QF\textsubscript{Na} models}

\begin{figure}[t!]
    \centering
    {\includegraphics[width=0.46\textwidth]{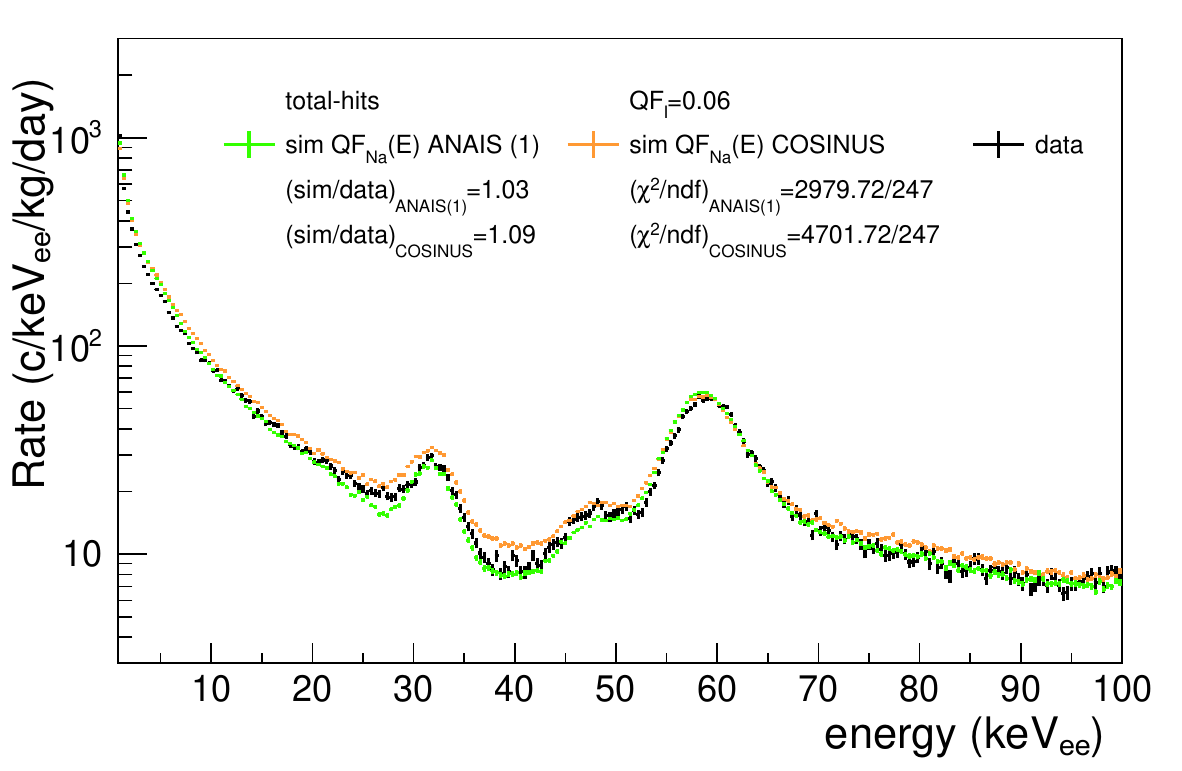}}
    {\includegraphics[width=0.46\textwidth]{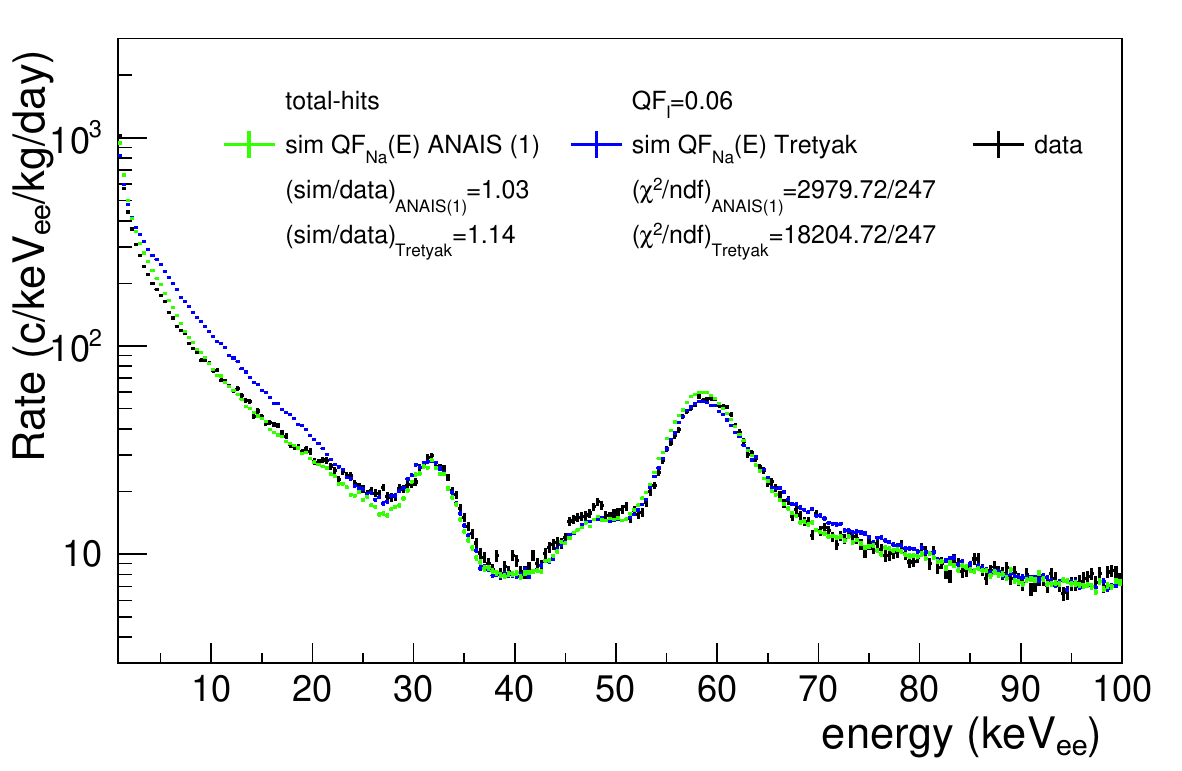}}
    {\includegraphics[width=0.46\textwidth]{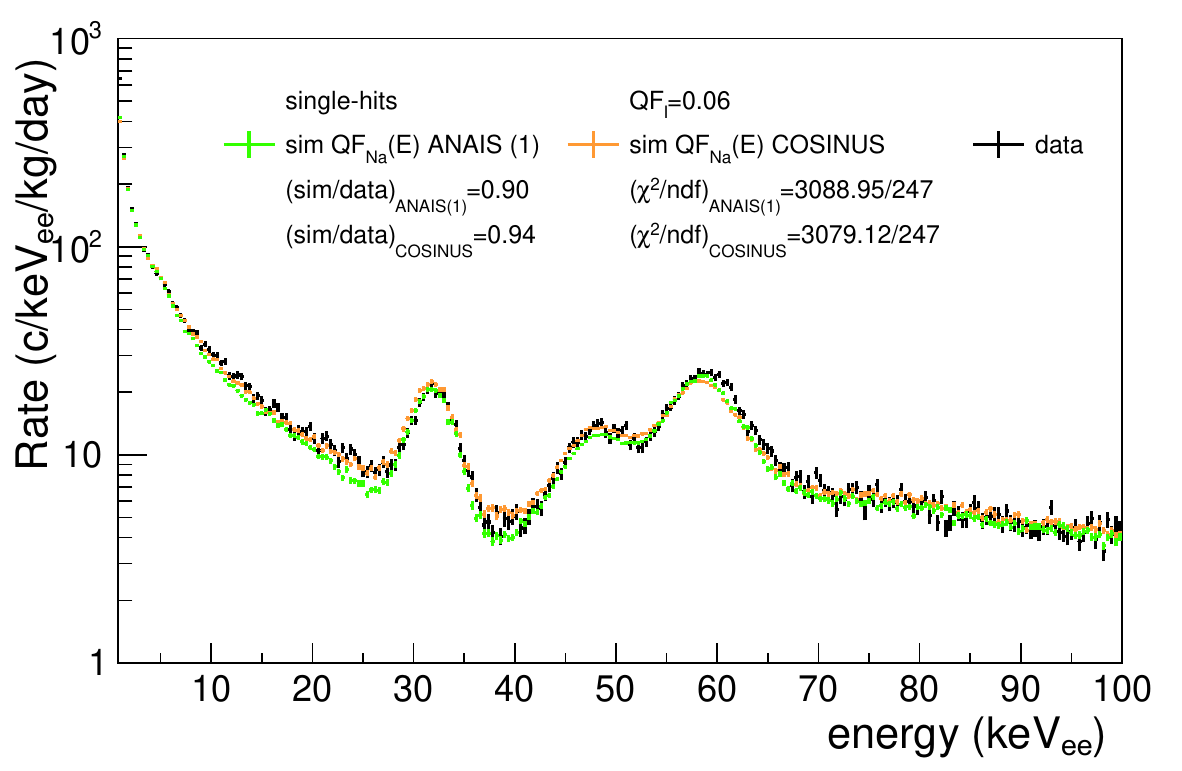}}
    {\includegraphics[width=0.46\textwidth]{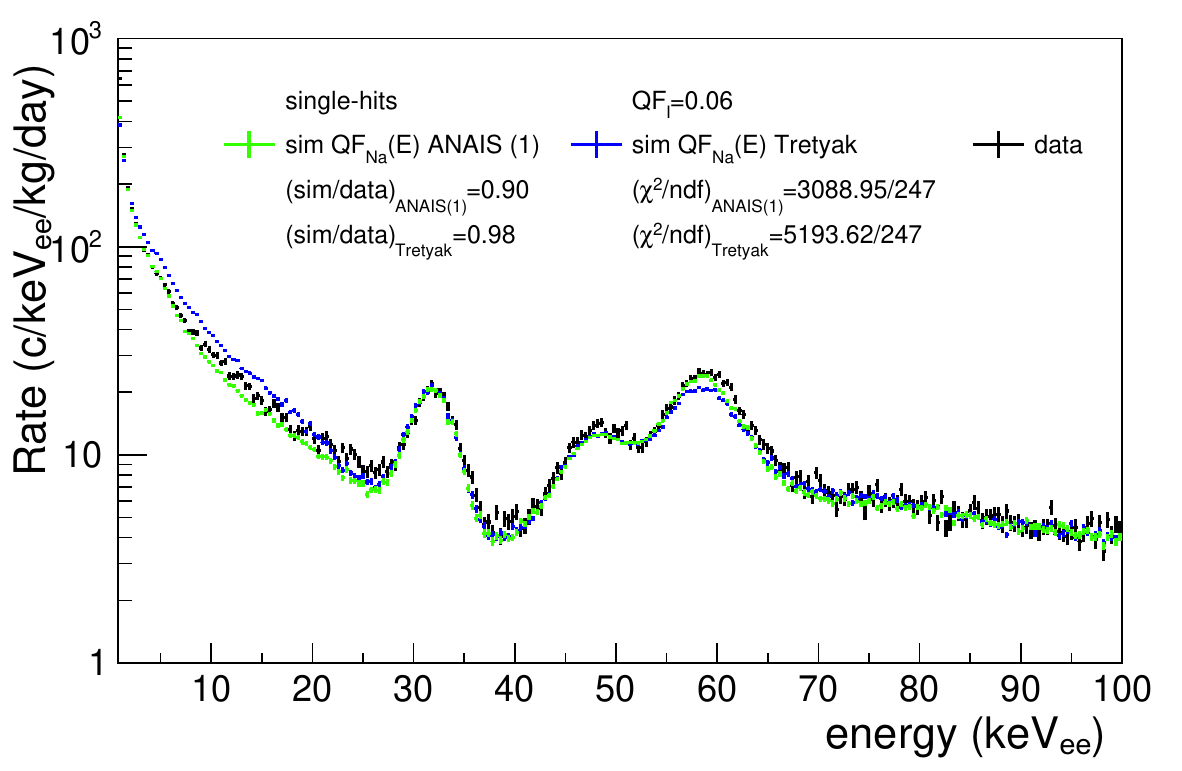}}
    {\includegraphics[width=0.46\textwidth]{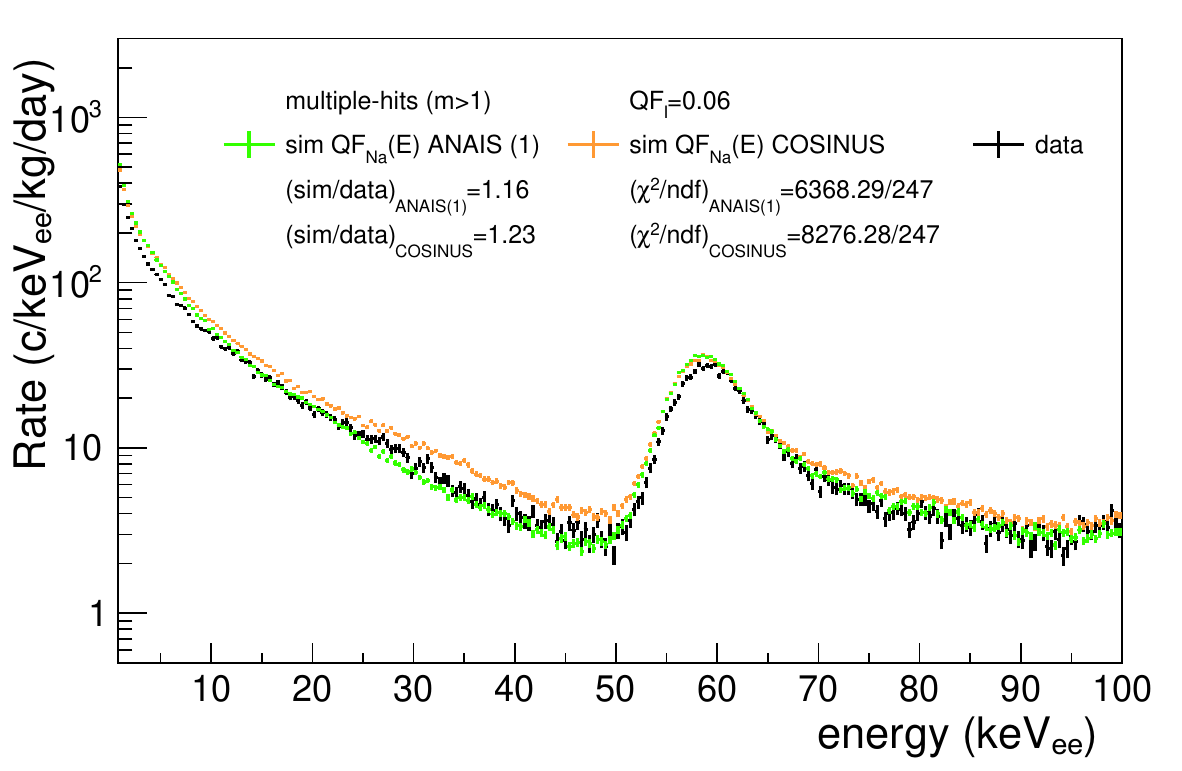}}
    {\includegraphics[width=0.46\textwidth]{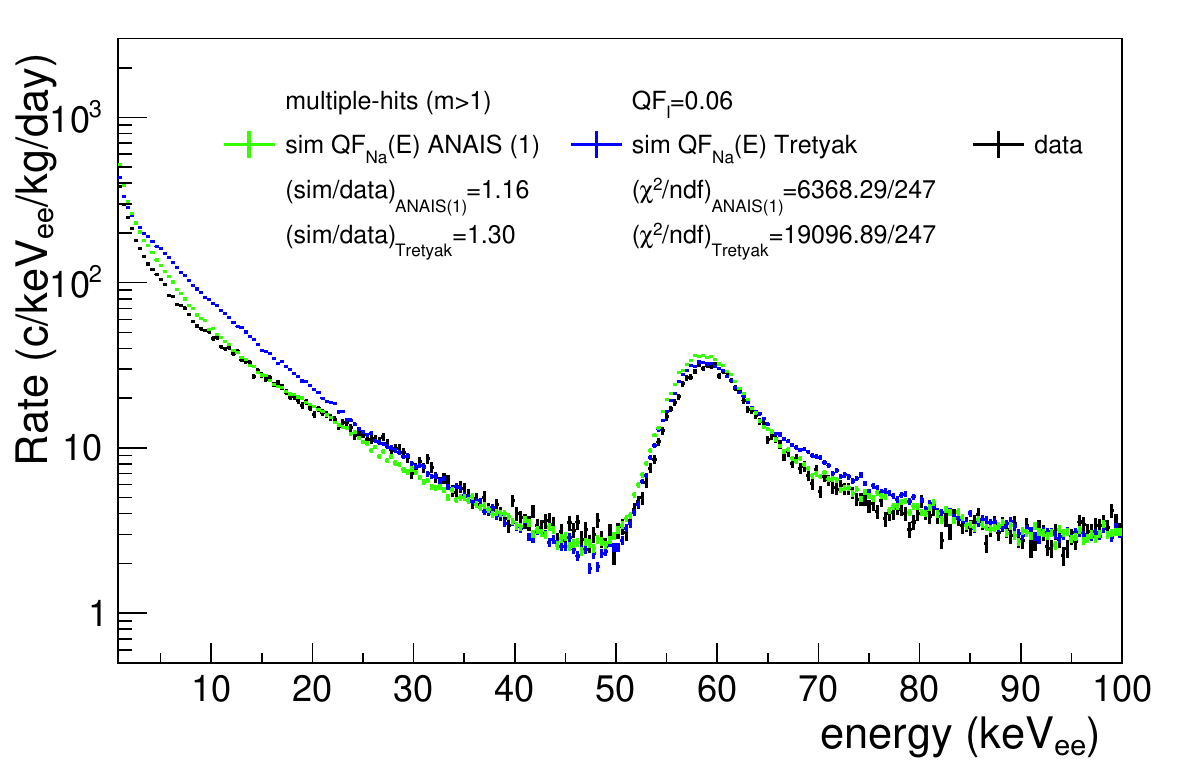}}
    \caption{\label{fig:COSINUSQF} As in Figure\,\ref{fig:DAMATotal} but comparing the simulations using ANAIS(1)--Lindhard QF\textsubscript{Na} (green), with COSINUS QF\textsubscript{Na} (orange) in the left panels and the Tretyak QF\textsubscript{Na} (blue) in the right panels. For iodine, a constant QF\textsubscript{I}=0.06 is assumed.
    }
\end{figure}

Figure\,\ref{fig:COSINUSQF} shows the comparison for the sum of all detectors obtained for the total (upper panels), the single-hit (medium panels) and multiple-hit populations (lower panels), comparing the simulations using the ANAIS(1)--Lindhard QF\textsubscript{Na} model with those using the COSINUS QF\textsubscript{Na} in the left panels and the Tretyak QF\textsubscript{Na} model in the right panels. The COSINUS QF model yields a good description of the single-hit spectrum; however, its limitations become apparent in the multiple-hit population, which overestimates the rate above $\sim$25\,keV$_{\textnormal{ee}}$  and performs worse than ANAIS QF. 
Regarding the Tretyak QF\textsubscript{Na} model, 
this study strongly disfavors a decreasing QF\textsubscript{Na} with energy, as it is incompatible with the ANAIS-112 data across all event populations, by overestimating the measured rates. 

\subsection{Iodine Quenching Factor models} \label{sec:QFImodels}

\begin{figure}[t!]
    \centering
    {\includegraphics[width=0.49\textwidth]{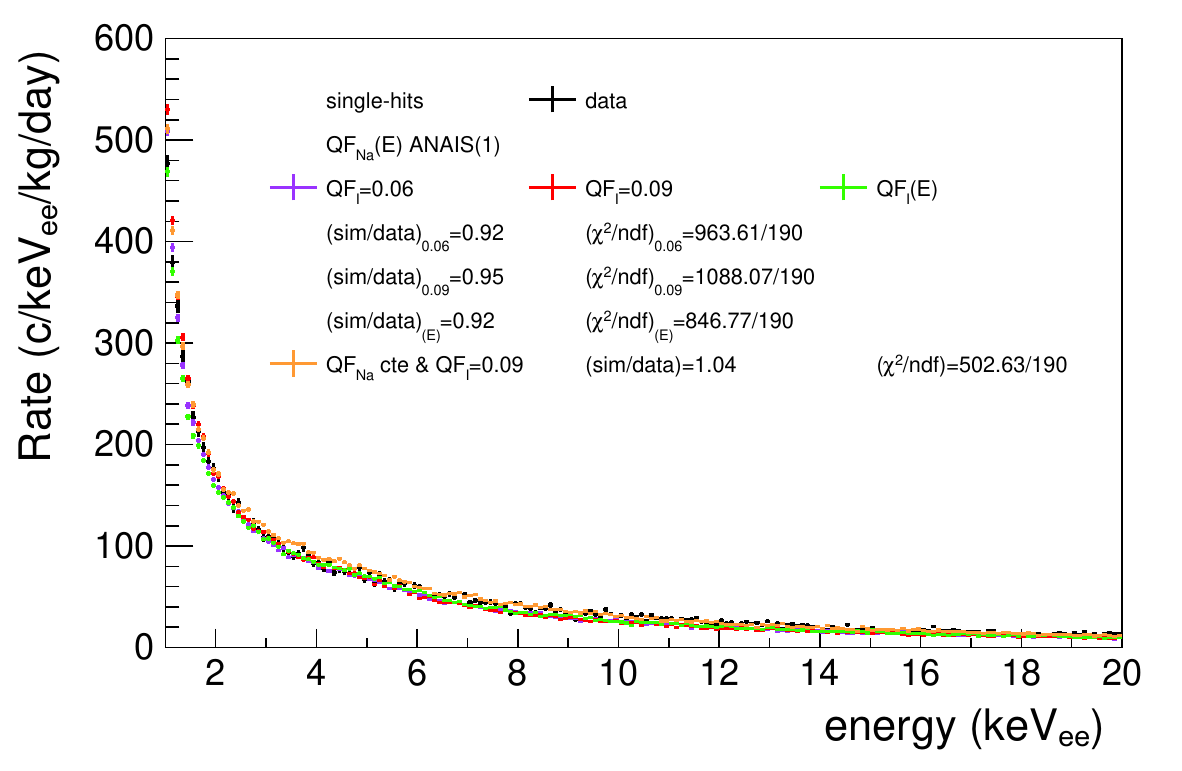}}
    {\includegraphics[width=0.49\textwidth]{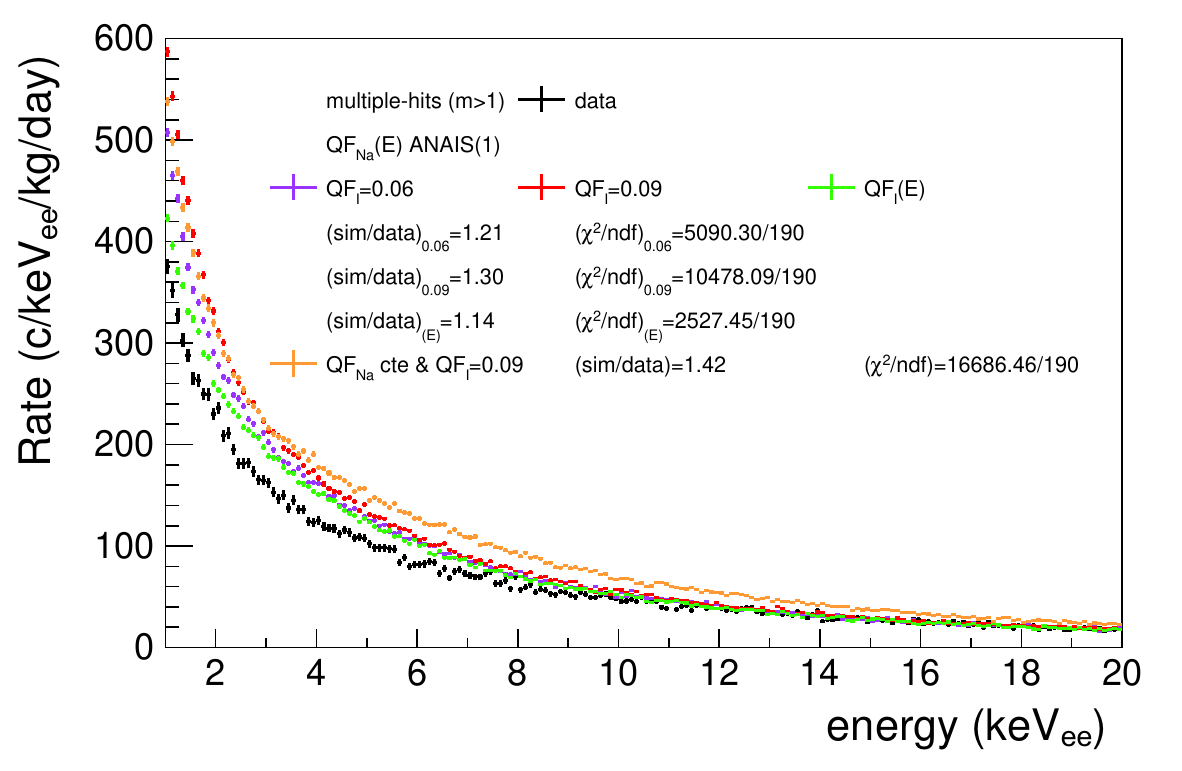}}
    \caption{\label{fig:compareIodine} Comparison between the averaged spectra at low-energy for single (left panel) and multiple-hit (right panel) populations measured in the west-face neutron calibration (black) and the  simulations using the ANAIS(1)--Lindhard QF\textsubscript{Na} model and the following QF\textsubscript{I} models: a constant QF\textsubscript{I}~=~0.09 following DAMA/LIBRA (red), a constant QF\textsubscript{I}~=~0.06 following ANAIS-TUNL (violet), and an energy-dependent QF\textsubscript{I} (green). Results are also shown for the ANAIS(2) QF\textsubscript{Na} model, with QF\textsubscript{Na}~=~0.21, and a constant QF\textsubscript{I}~=~0.09 (orange). Each panel includes the ratio between simulation and experimental data, as well as $\chi^2$/ndf value, in the (1--20)\,keV$_{\textnormal{ee}}$ energy range. }
\end{figure}

After assessing the impact of different QF\textsubscript{Na} values and energy dependences, 
we can evaluate the effect of the different QF\textsubscript{I} models, which mainly affect the very low energy range. Using the ANAIS(1)--Lindhard QF\textsubscript{Na}, three different QF\textsubscript{I} models are evaluated: two constant values, 0.09 and 0.06, labelled DAMA/LIBRA and ANAIS-112 respectively, and the energy-dependent model presented in Section\,\ref{subsec::qfi}. In addition, results are also shown for the ANAIS(2) QF\textsubscript{Na} model, assuming QF\textsubscript{I}=0.09. Figure\,\ref{fig:compareIodine}  presents the comparison of the averaged spectra. 

Modifying the QF\textsubscript{I} model significantly affects the spectra up to approximately 10~keV$_{\textnormal{ee}}$, in agreement with the behaviour shown in Figure\,\ref{fig:simdistribucion}, where iodine recoils are dominant only at very low energies. Notably, neutron simulations are clearly sensitive to variations in QF\textsubscript{I}. The DAMA/LIBRA QF\textsubscript{I}  model fails to reproduce the data in any population, resulting in a significant excess of events at very low energies. When the ANAIS(2) QF\textsubscript{Na} value of 0.21 is combined with QF\textsubscript{I} = 0.09, the disagreement persists, with multiple-hit events clearly overestimated. This confirms that a QF\textsubscript{I} value of 0.09 does not improve the agreement with data in any scenario. In contrast, the use of QF\textsubscript{I} = 0.06 yields better overall agreement, although an excess remains in the multiple-hit spectrum. Part of the discrepancy is reduced by using an energy-dependent QF\textsubscript{I}, which leads to a fairly good agreement between data and simulation.

\subsection{QF model best describing the \textsuperscript{252}Cf measurement}
\label{sec:QFbest}

\begin{figure}[t!]
    \centering
    {\includegraphics[width=0.45\textwidth]{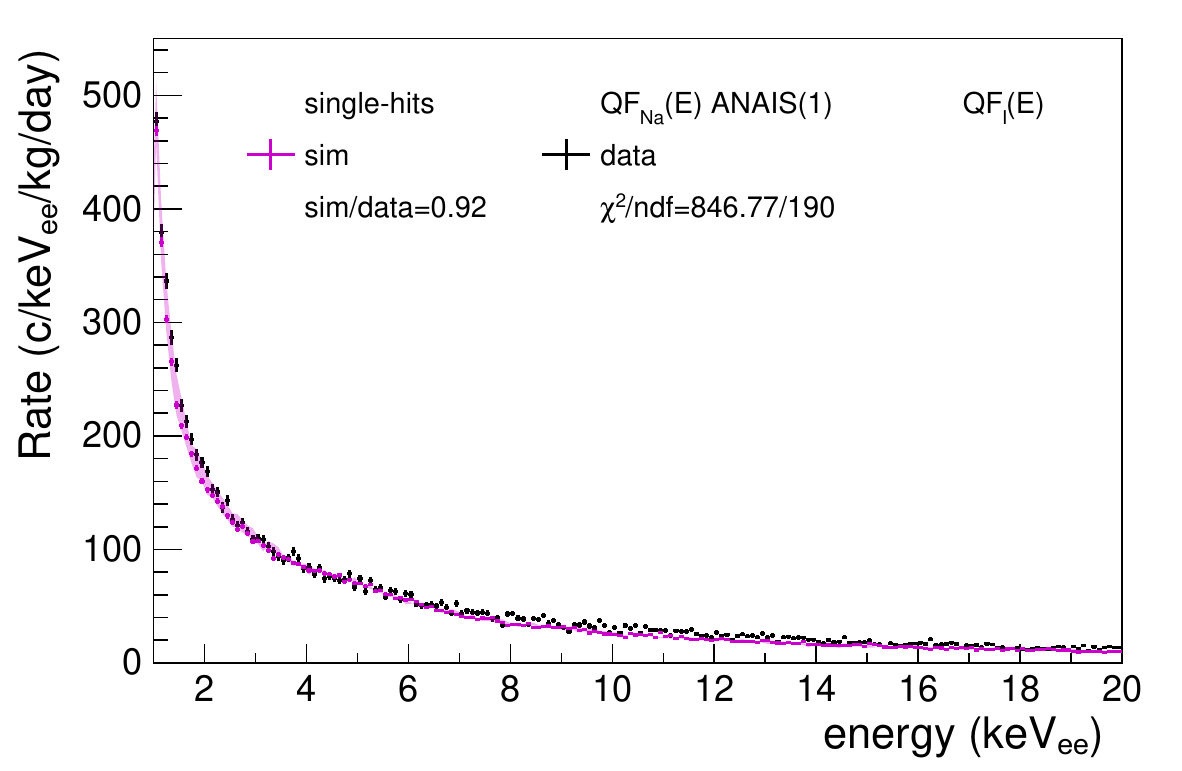}}
    {\includegraphics[width=0.45\textwidth]{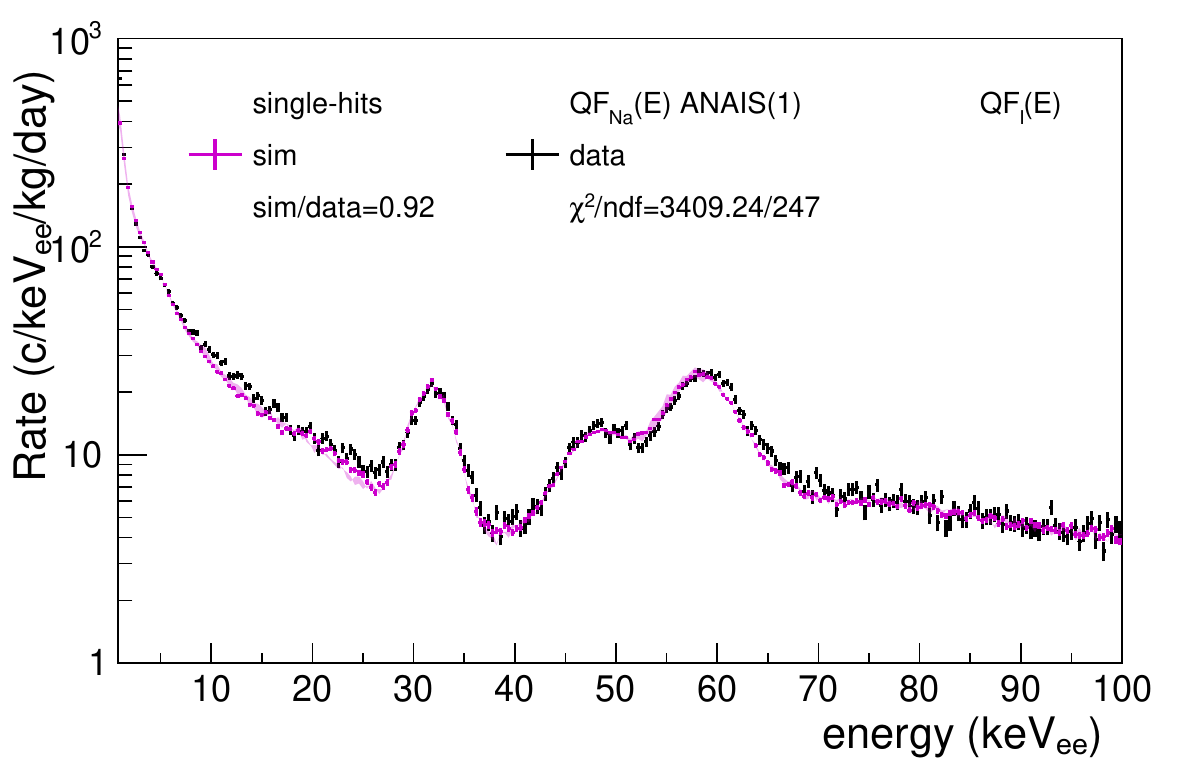}}
    {\includegraphics[width=0.45\textwidth]{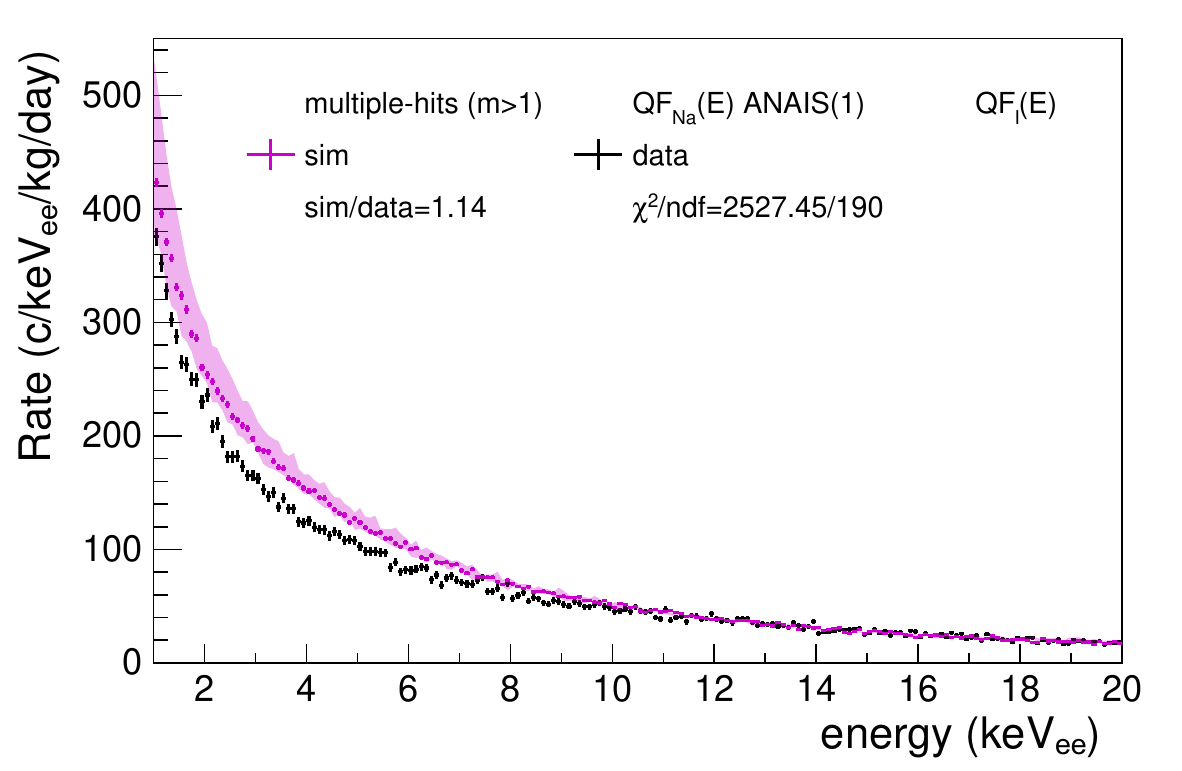}}
    {\includegraphics[width=0.45\textwidth]{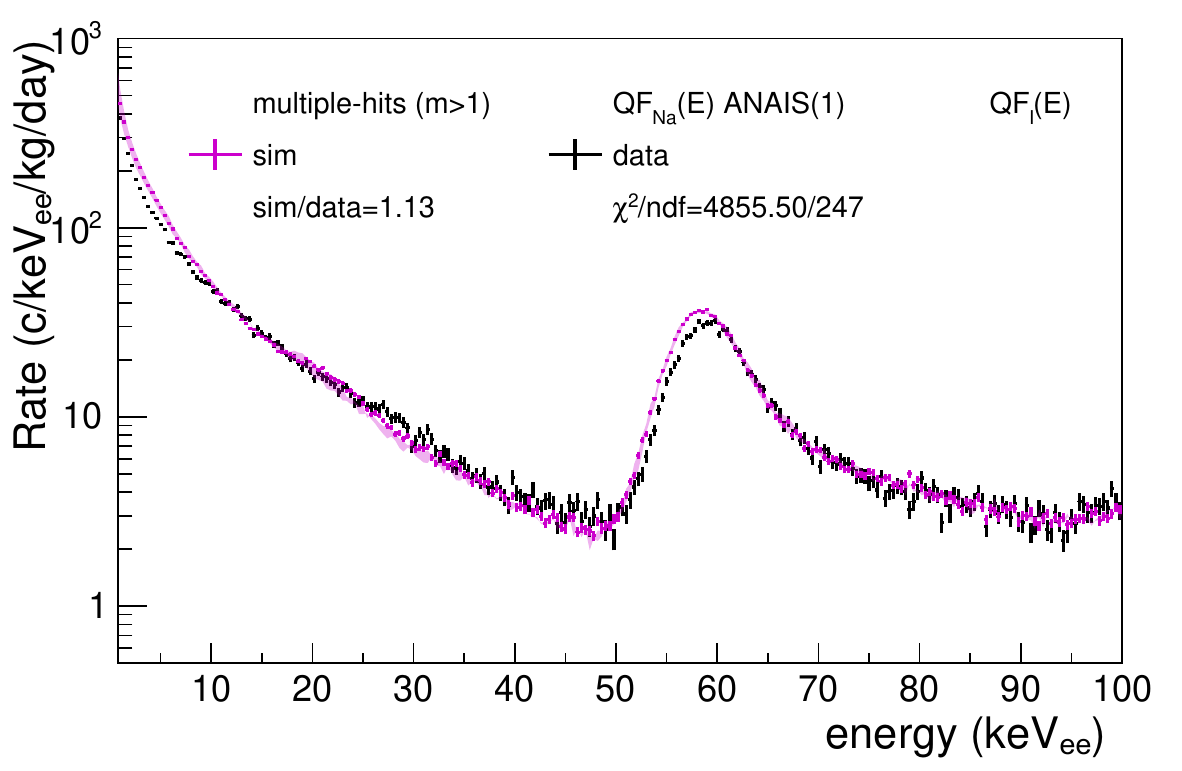}}
    {\includegraphics[width=0.45\textwidth]{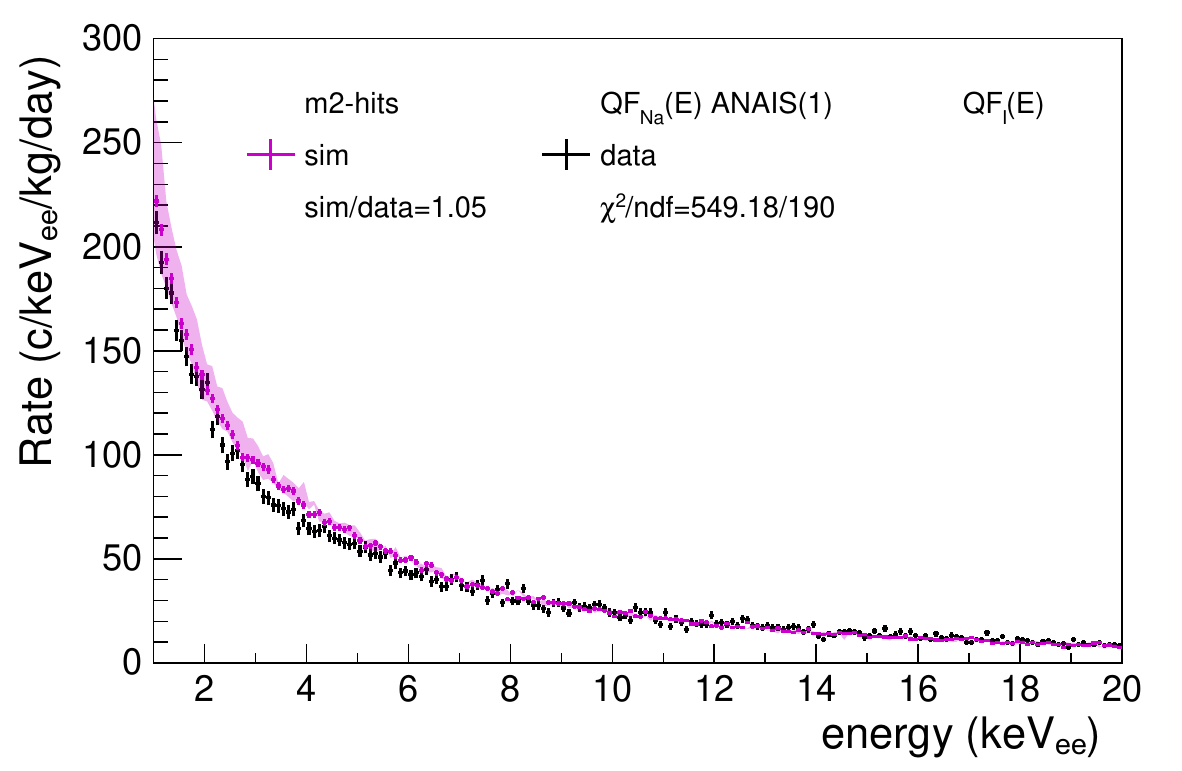}}
    {\includegraphics[width=0.45\textwidth]{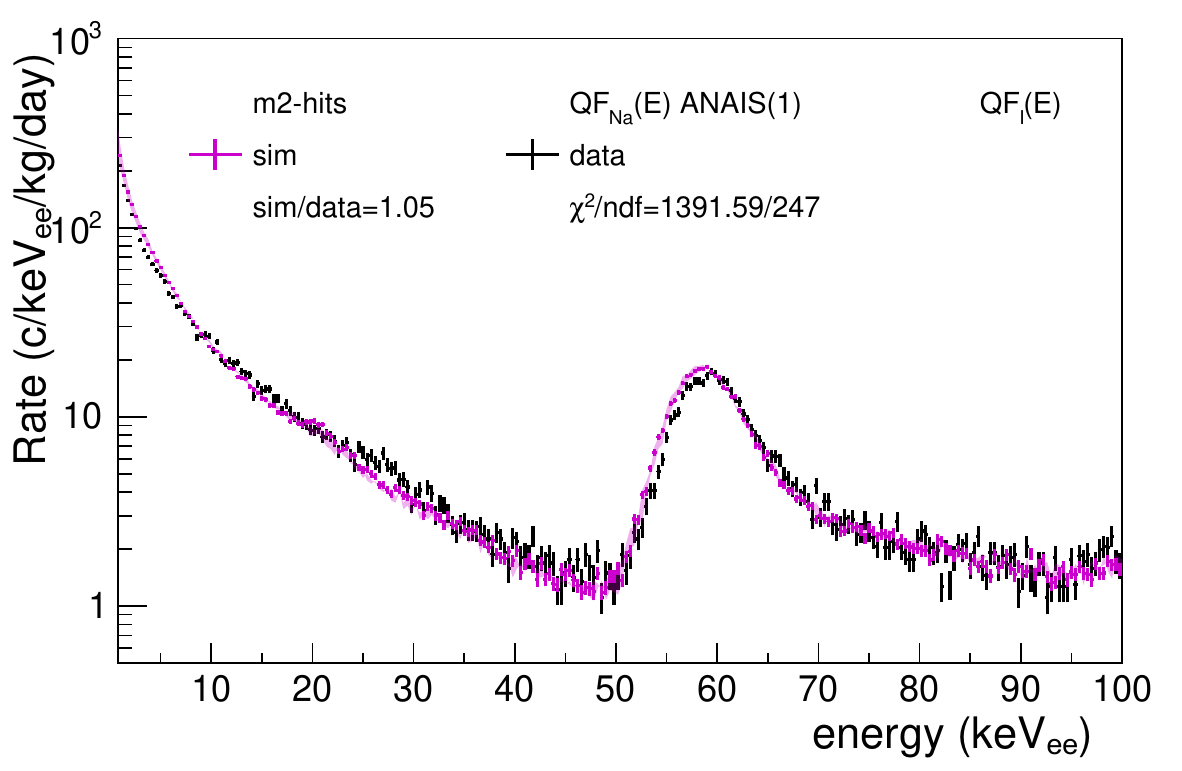}}
    \caption{Comparison between the energy spectra measured in the west-face neutron calibration for the sum of the nine ANAIS-112 detectors (black) and the corresponding simulations (Geant4 v9.4.p01), using ANAIS(1)--Lindhard  QF\textsubscript{Na} and the energy-dependent QF\textsubscript{I} models 
    for single-hit (upper panels), multiple-hit (middle panels) and double-hit events (lower panels). The 1$\sigma$ uncertainty bands are plotted.   
    } \label{fig:figurafinal} 
\end{figure}

Based on the previous results, the QF combination that best reproduces the neutron calibration carried out in ANAIS-112 detectors consists of an energy-dependent QF\textsubscript{Na}, following ANAIS(1)--Lindhard, and an energy-dependent QF\textsubscript{I} as explained in Section\,\ref{sec:QFmodels}. We stress that this QF\textsubscript{I} model 
benchmarks strong energy dependence in the QF\textsubscript{I} behaviour.

Figure~\ref{fig:figurafinal} shows the agreement between data and simulation for the selected model, including 1$\sigma$ uncertainty bands. These bands are derived from the fit uncertainties of the QF models adopted for each nucleus: for QF\textsubscript{Na}, from the uncertainties in the two free parameters ($p_0$, $p_1$) of the modified Lindhard fit to the combined ANAIS(1)+COSINE-100 dataset (Section~\ref{subsec::qfna}); and for QF\textsubscript{I}, from the arbitrary uncertainty in the energy-dependent parametrization (Section~\ref{subsec::qfi}). As shown, the resulting uncertainty is small overall and becomes relevant only at low energies, where the QF\textsubscript{I} contribution dominates. 

The simulation reproduces the main spectral features and absolute rates reasonably well, particularly for single-hits and multiplicity-two events.
Moreover, it can be concluded that there is strong compatibility between the results of the measurements performed at TUNL across several NaI(Tl) crystals built at Alpha Spectra and those performed on-site with the large ANAIS-112 modules, also manufactured by Alpha Spectra, Inc. 

The agreement between data and simulation is also evaluated employing Geant4 version v11.1.1 to determine whether the preference for some QF model depends heavily on the elastic scattering cross section implemented in each Geant4 version and whether this constitutes a limiting factor for the conclusions that can be drawn from this study. This comparison is shown in Figure\,\ref{fig:figurafina_v11} within Appendix\,\ref{app:Geant4libcomparison}, supporting a good agreement in the NR-dominated region for both versions, and therefore the QF-related conclusions presented in this paper are not affected by the choice of the Geant4 version. 

The agreement between data and simulation deteriorates for events with increasing multiplicity. 
The discrepancy in the low-energy multiple-hit spectrum may be related to artifacts affecting higher-multiplicity events in ANAIS because of its short acquisition window. Such effects, including the treatment of signals not fully contained within the window, may not be fully reproduced in the simulation. The longer acquisition window of ANOD avoids these particular limitations, providing an additional test of the selected QF model. 
Other explanations could be related with mismodelling of the number of neutrons emitted per fission and their correlations, which would produce simultaneous interactions in different modules within the coincidence window mainly affecting multiple-hit events. In this case, ANOD should observe similar deviations between data and simulation. 

\begin{figure}[b!]
    \centering
    {\includegraphics[width=0.45\textwidth]{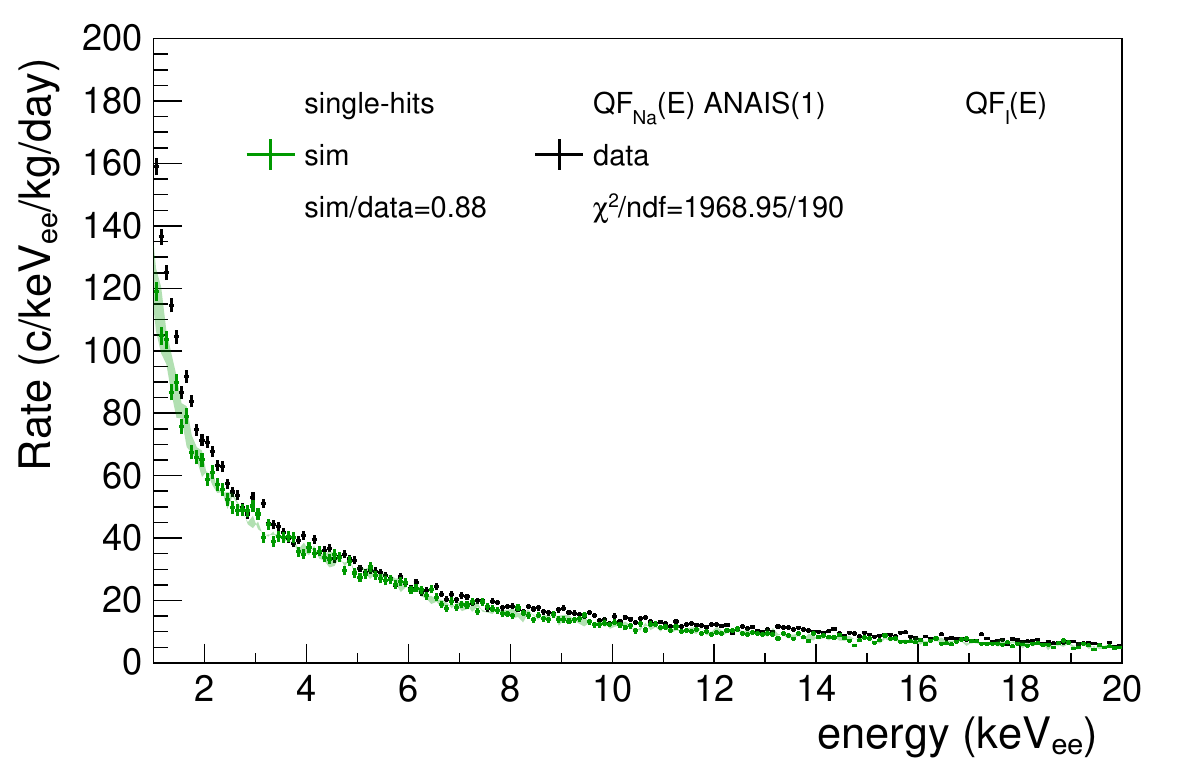}}
    {\includegraphics[width=0.45\textwidth]{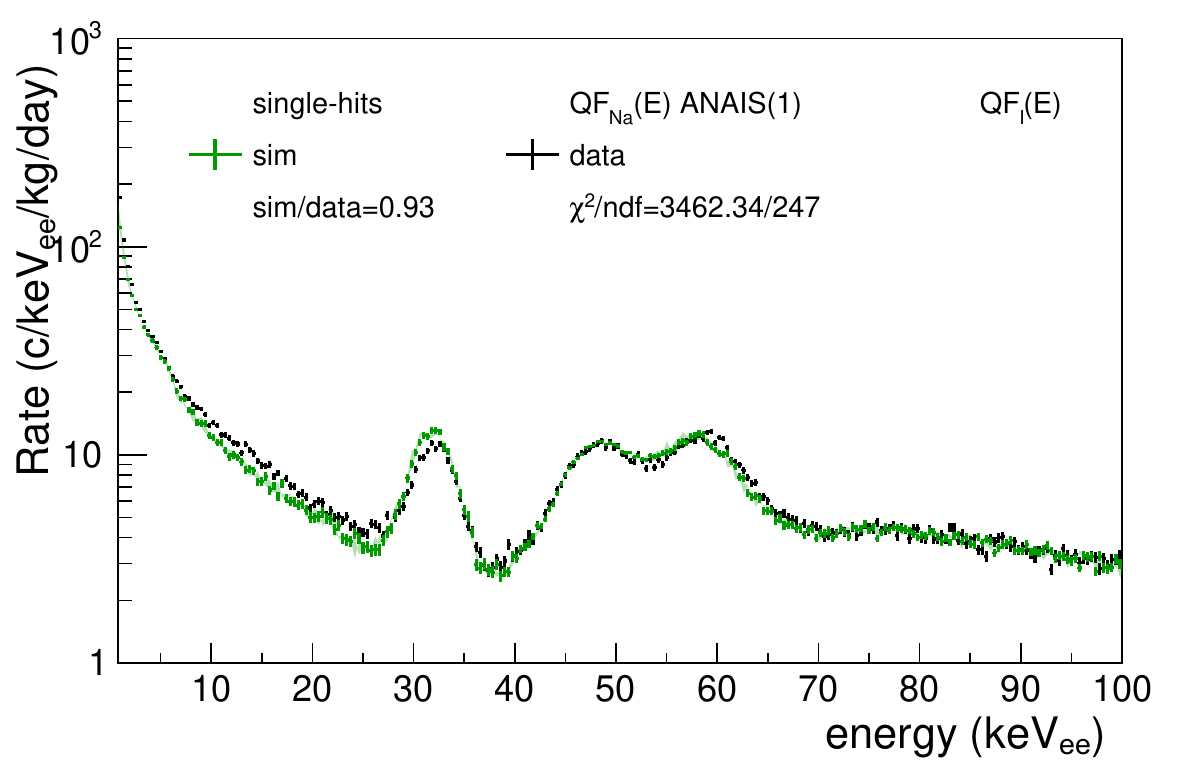}}
    {\includegraphics[width=0.45\textwidth]{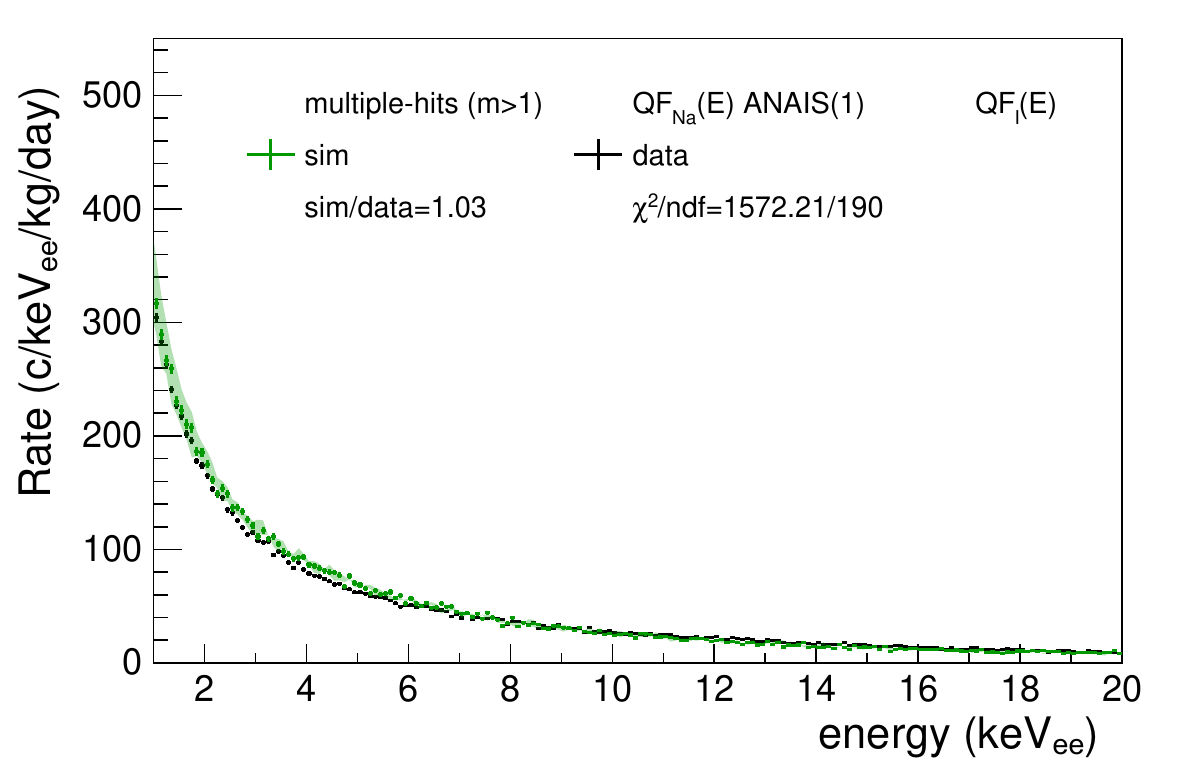}}
    {\includegraphics[width=0.45\textwidth]{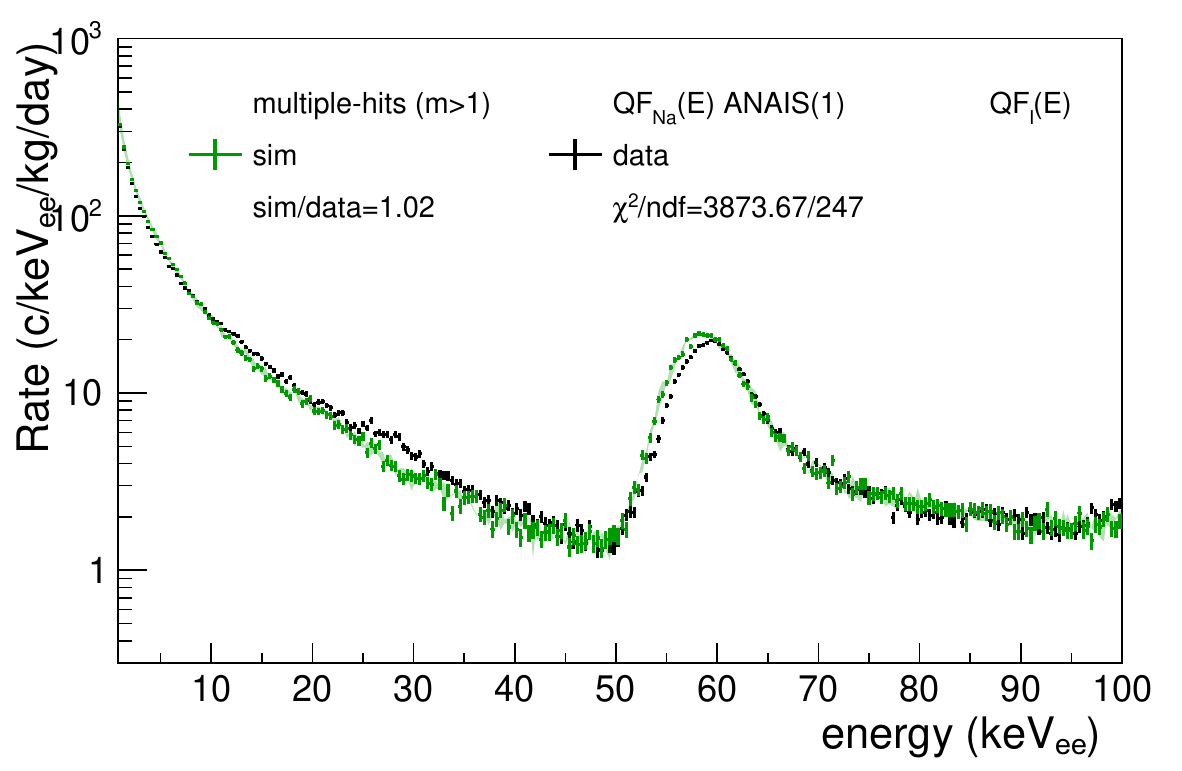}}
    {\includegraphics[width=0.45\textwidth]{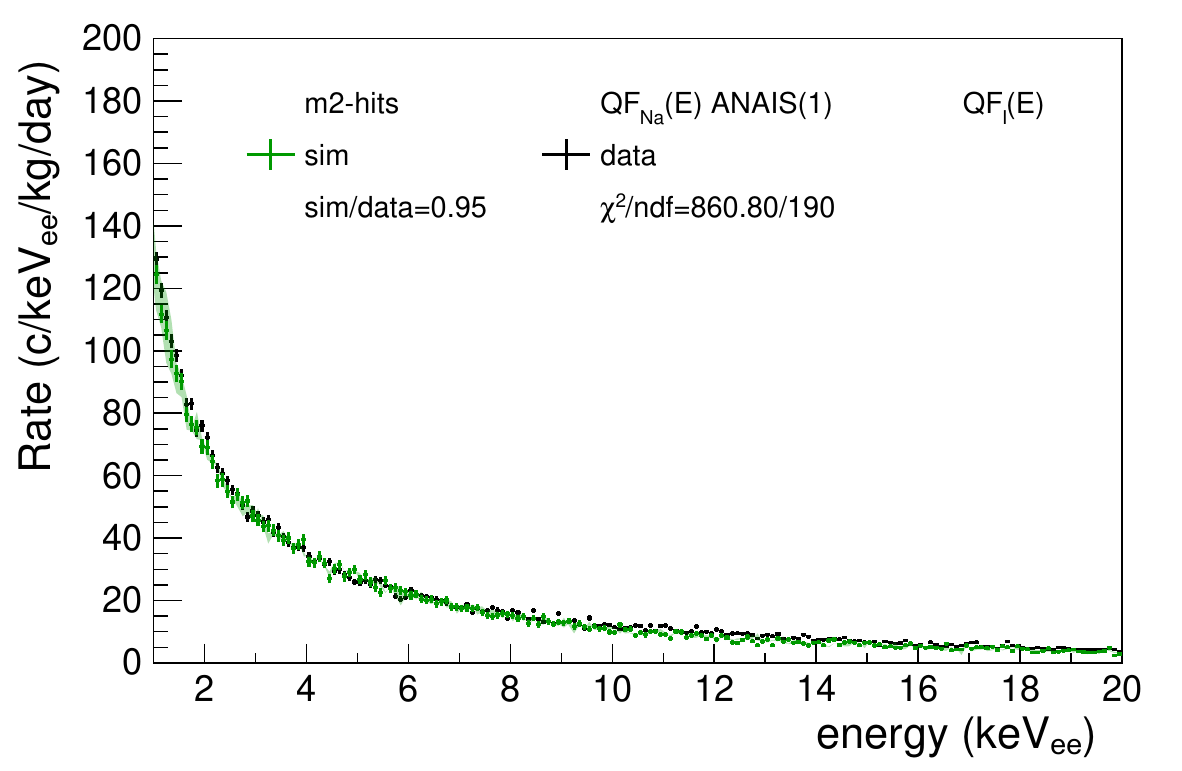}}
    {\includegraphics[width=0.45\textwidth]{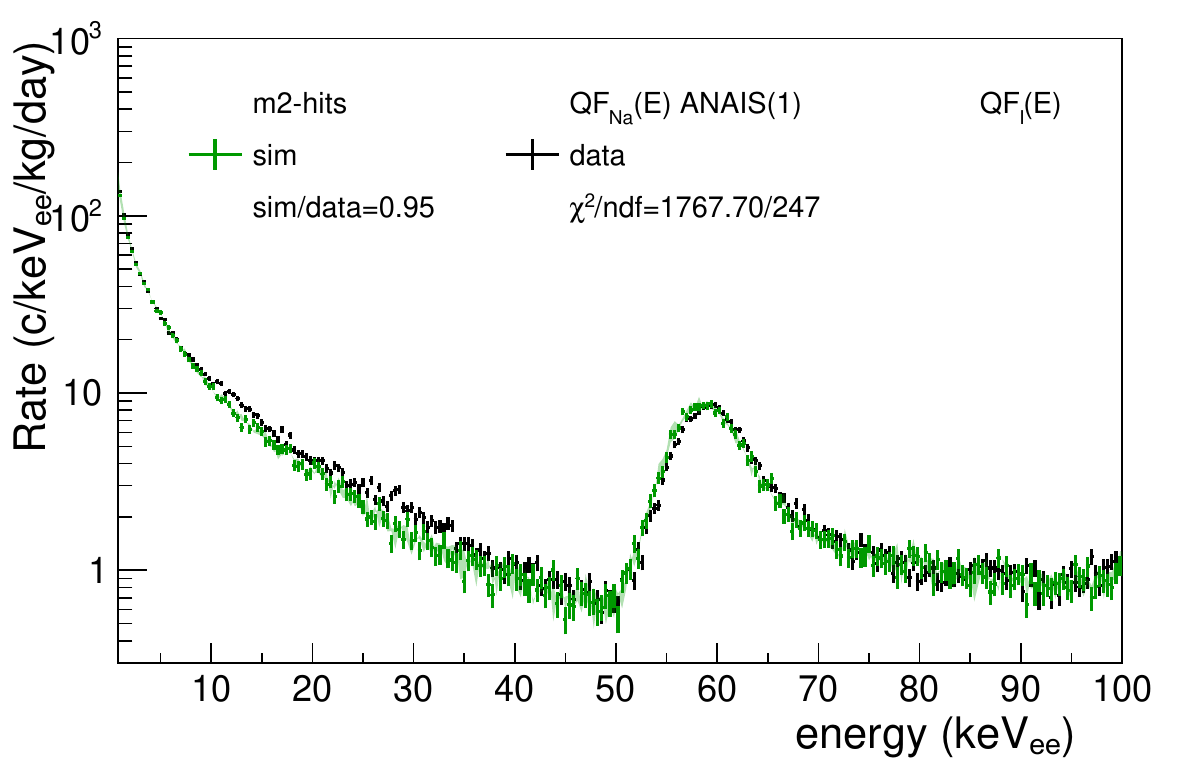}}
    \caption{\label{fig:figurafinalANOD} As in Figure\,\ref{fig:figurafinal}, but for energy spectra measured with the ANOD DAQ. 
    }
\end{figure}

Figure~\ref{fig:figurafinalANOD} shows the comparison between ANOD data and the simulation using the QF model that best describes the ANAIS neutron calibration, as indicated above. The agreement is remarkably good, strengthening the validity of the selected QF. Of particular relevance is the agreement in the multiple-hit population. When comparing these populations for ANOD data (Figure~\ref{fig:figurafinalANOD}) with those obtained for ANAIS (Figure~\ref{fig:figurafinal}), the improvement at low energy is evident. Specifically, the simulation to data ratio for multiple-hit events improves from 1.14 and 1.13 in ANAIS to 1.03 and 1.02, respectively, in ANOD, leading also to excellent agreement in the total ANOD spectra. 

For the single-hit population, in the energy region below 3\,keV$_{\textnormal{ee}}$, the ANOD simulation underestimates the data. It should be noted that, for the ANOD data, the anomalous events identified using the ANOD pulse-shape variables ($P_1^{\textnormal{ANOD}}>0.4$ and $\log(\mu_{\textnormal{ANOD}})>-0.5$, see Section~\ref{sec:anod_filtering}), which could not be identified and removed using the previous selection criteria, are removed from the dataset rather than added to the simulation, as done for the standard DAQ data. Since this cut is conservative and not optimized as a function of energy, a residual fraction of this population can survive the cut, mainly at the lowest energies, and remain in the data without a counterpart in the simulation, contributing to the observed excess. This contamination is expected to affect mostly single-hit events because multiple-hit events constitute a cleaner NR population, as previously remarked. In addition, the efficiency of this selection has not been quantified yet. Further work in this direction is in progress. Overall, the results demonstrate that the selected QF model is compatible with the ANOD data, providing strong support for the validity of our results.

\section{Discussion and conclusions} \label{sec:conclusions}

Neutron calibrations performed in ANAIS-112 have enabled a comprehensive evaluation of the detector response to nuclear recoils and a critical assessment of QF models. Comparisons between on-site \textsuperscript{252}Cf calibration data and Geant4-based simulations validate the description of both the experimental setup and DAQ modelling, while highlighting the impact of different Geant4 versions. Geant4 v9.4.p01 provides the most accurate description of the measured spectra and has been adopted in this work for reporting most of the QF-related results.

Analysis of the agreement between data and simulation disfavors the DAMA/LIBRA QF model and QF\textsubscript{Na} decreasing with energy, while favors QF\textsubscript{Na} models that increase with energy, with significantly smaller values than those reported by DAMA/LIBRA. For iodine, energy-dependent QF\textsubscript{I} values provide better agreement, although a constant 0.06 value remains a reasonable approximation. In particular, the QF combination that best reproduces the measurements presented in this article consists of an energy-dependent QF\textsubscript{Na}, following ANAIS(1)--Lindhard model, and an energy-dependent QF\textsubscript{I} as explained in Section\,\ref{sec:QFmodels}. It should be emphasized that only benchmark models have been analysed in this work. Therefore, the QF combination that best reproduces the measurements should not be interpreted as the result of a fitting procedure.
The estimated QF-model uncertainties are generally small, becoming more relevant at low energies, where the contribution of iodine recoils is more significant.

These findings offer independent constraints on the QF, complementing dedicated quasi-monochromatic source studies, and directly impact the region in which the DAMA/LIBRA signal is explored by ANAIS-112. For example, in the annual modulation analysis corresponding to 6-year exposure of ANAIS-112\,\cite{amare2025towards} this effect was taken into account: the DAMA/LIBRA region (2--6)\,keV$_{\textnormal{ee}}$ would correspond to the ANAIS-112 region (1.3--4)\,keV$_{\textnormal{ee}}$, when assuming for QF\textsubscript{Na} and QF\textsubscript{I} constant values of 0.3 and 0.09 for DAMA/LIBRA \cite{Bernabei:1996vj} and 0.2 and 0.06 for ANAIS \cite{Cintas:2024pdu}. The analysis of the full-dataset of ANAIS-112 experiment (in preparation) will include the results on the QF\textsubscript{Na}(E) and QF\textsubscript{I} presented in this work.

\begin{landscape}
 
\begin{table}[htbp]
\centering
\caption{Comparison of simulation-to-data rate ratios (Sim-to-data) and
$\chi^2$ values for different quenching-factor models, Geant4 versions,
and datasets. Values in each cell are listed in the order single-hit,
multiple-hit, and total. The number of degrees of freedom is 190 for
the $(1-20)\,\mathrm{keV}_{\mathrm{ee}}$ interval and 247 for the
$(1-100)\,\mathrm{keV}_{\mathrm{ee}}$ interval. Dashes indicate
unreported values. Unless otherwise stated, the datasets correspond
to the ANAIS DAQ.}
\label{tab:QF_comparison}
\begin{tabular}{@{}ccccccc@{}}
\toprule
& & & \multicolumn{2}{c}{$(1-20)\,\mathrm{keV}_{\mathrm{ee}}$}
    & \multicolumn{2}{c}{$(1-100)\,\mathrm{keV}_{\mathrm{ee}}$} \\
& & & \multicolumn{2}{c}{Single / multiple / total}
    & \multicolumn{2}{c}{Single / multiple / total} \\
\cmidrule(lr){4-5}\cmidrule(l){6-7}
Geant4 version & $\mathrm{QF}_{\mathrm{Na}}$ & $\mathrm{QF}_{\mathrm{I}}$
& Sim-to-data & $\chi^2$ & Sim-to-data & $\chi^2$ \\
\midrule
v9.4.p01 & 0.3 & 0.09 & 1.05/1.37/1.23 & 928/15586.67/11892.05 & 0.99/1.36/1.18 & 4381.33/24385.57/18487.79\\
v9.4.p01 & ANAIS(1) & 0.06 & 0.92/1.21/1.08 & 963.6/5090,30/2320.05 & 0.90/1.16/1.03 & 3088.95/6368.29/2979.72\\
v9.4.p01 & ANAIS(2) & 0.06 & 1.02/1.34/1.20 & 420.62/11220.76/7166.66 &  0.95/1.25/1.11 & 3477.74/11862.63/9025.02\\
v9.4.p01 & ANAIS(3) & 0.06 & 0.99/1.30/1.16 & 474.27/8901.21/5106.19 & 0.94/1.22/1.09 & 3066.22/9691.20/6307.79\\
v9.4.p01 & Tretyak & 0.06 & 1.08/1.41/1.27 & 1429.74/18710.54/15235.87 & 0.98/1.30/1.14 & 5193.62/19096.89/18204.72\\
v9.4.p01 & COSINUS & 0.06 & 0.95/1.24/1.11 & 516.79/5700.48/2469.34 & 0.94/1.23/1.09 & 3079.12/8276.28/4701.72 \\
v9.4.p01 & ANAIS(1) & 0.09 & 0.95/1.30/1.14 & 1088.07/10478.09/5817.32 & - & - \\
v9.4.p01 & ANAIS(2) & 0.09 & 1.04/1.42/1.25 & 502.63/16686.46/10782.85 & - & - \\
v9.4.p01 & ANAIS(1) & QF\textsubscript{I}(E) & 0.92/1.14/1.04 & 846.77/2527.45/1139.10 & 0.92/1.13/1.06 & 3409.24/4855.50/4808.70 \\
v11.1.1 & ANAIS(1) & QF\textsubscript{I}(E) & 1.00/1.20/1.11 & 380.29/4202.19/2417.76 & 0.95/1.14/1.06 & 4314.99/6078.82/5691.16 \\
v9.4.p01 / ANOD & ANAIS(1) & QF\textsubscript{I}(E) & 0.88/1.03/0.98 & 1968.95/1572.21/1693.12 & 0.93/1.02/1.01 & 3462.34/3873.67/3079.92\\
\bottomrule
\end{tabular}
\end{table}
   
\end{landscape}

The implementation of the ANOD DAQ system, featuring longer acquisition windows and dead-time-free operation, further reinforces the conclusions. The comparison between ANOD data and simulations using the selected QF models shows excellent agreement, even for multiple-hit events, providing an independent consistency check of the preferred QF models. For multiple-hit events, the simulation-to-data ratio improves from 1.14 in ANAIS to 1.03 in ANOD. Moreover, this study demonstrates that systematic effects related to the choice of the Geant4 version do not compromise the best performing QF models. The remaining underestimation of single-hit events below 3\,keV\textsubscript{ee} in ANOD is attributed to the event-selection procedure, for which an efficiency correction has not yet been estimated and applied.

Beyond the QF determination itself, this work has produced two additional results in testing the capability of Geant4 to deliver accurate results for neutron interactions in a complex, large-mass, multi-component detector system. First, the comparison with data required a
data-driven correction to the neutron capture cross-section for $^{128}$I production, found to
be overestimated by $(37.0\pm0.3)\%$ in Geant4 v9.4.p01 and by $(20.9\pm0.4)\%$ in v11.1.1.
This correction constitutes a relevant, largely unreported systematic
affecting neutron-capture predictions on NaI(Tl). Second, the systematic
comparison between Geant4 v9.4.p01 and v11.1.1 revealed non-negligible differences: the more recent version overestimates the elastic scattering rate
and predicts a spurious 295~keV line associated with a $^{127}$I de-excitation state not
expected to be populated via inelastic neutron scattering, while failing to reproduce the
inelastic peak properly described by the older version. 

This study did not explicitly address the modelling of the neutron multiplicity from $^{252}$Cf spontaneous fission in Geant4, i.e. the number and energy of the neutrons emitted per fission event. Since several neutrons from the same fission can interact in different modules within the coincidence window, this aspect mainly affects multiple-hit events, while single-hit events are much less sensitive to it. A mismodelling of the neutron multiplicity could therefore contribute to the discrepancies observed between single- and multiple-hit spectra, and to the worsening of the agreement with increasing event multiplicity. A dedicated assessment of this effect was beyond the scope of this work and is left for future studies, being also relevant for experiments relying on multi-neutron coincidence signatures. However, we find more plausible that incomplete knowledge of the detector response is responsible for the observed disagreement for high-multiplicity events, as ANOD measurement shows a much better agreement with simulations.

Beyond the ANAIS-112 results, this work illustrates how on-site neutron calibrations, combined with detailed simulations of neutron transport and detector response, can  help constrain quenching factor models for dark matter detectors.

\acknowledgments

This work has been financially supported by MCIN/AEI/10.13039/501100011033 under
grants PID2025-170770NB-C22, PID2022-138357NB-C21 and PID2019-104374GB-I00, as well as by the Consolider-Ingenio
2010 Programme through the MultiDark (CSD2009-00064) and CPAN (CSD2007-00042)
projects. Additional support was provided by the LSC Consortium, the Gobierno de Aragón,
and the European Social Fund (Group in Nuclear and Astroparticle Physics), as well as
funds from the European Union through the NextGenerationEU/PRTR initiative (Planes
Complementarios, Programa de Astrofísica y Física de Altas Energías). The authors gratefully
acknowledge the use of the Servicio General de Apoyo a la Investigación – SAI of the
Universidad de Zaragoza, as well as the technical support provided by the staff of LSC and
GIFNA.

\appendix{}
\section*{APPENDICES}
\addcontentsline{toc}{section}{APPENDICES}

\section{Comparison among different Geant4 versions and data libraries}
\label{app:Geant4libcomparison}

Different Geant4 versions have been used in the neutron simulations conducted in this work, ranging from v9.4.p01, the version used for the development of the ANAIS-112 background model\,\cite{Amare:2018ndh}, to the latest stable release at the time of performing this study, v11.1.1. Intermediate versions, including v10.07
and v11.0.3, were also considered in some test simulations.
The same modular physics list was implemented across all versions, comprising \textit{G4EmStandardPhysics\_option4} for low-energy electromagnetic interactions, \textit{G4Radioactive-DecayPhysics}, \textit{G4DecayPhysics}, \textit{G4HadronElasticPhysics}, and the \textit{NeutronHP} package for low-energy neutron transport (below 20\,MeV), including thermal scattering. 
However, these versions rely on different neutron data libraries which provide the relevant corresponding transport and cross-section information: G4NDL3.14 (based on ENDF/B-VII.1) for v9.4.p01, G4NDL4.6 for v10.07/v11.0.3, and G4NDL4.7 (mainly from JEFF-3.3) for v11.1.1.
 
A preliminary comparison of the simulation output showed that versions v10.07, v11.0.3, and v11.1.1 yield identical results, which differ significantly from those of v9.4.p01.
As a result, we will focus on comparing the performance of Geant4 versions v9.4.p01 and v11.1.1.

\begin{figure}[h!]
\begin{center}
\includegraphics[width=0.49\textwidth]{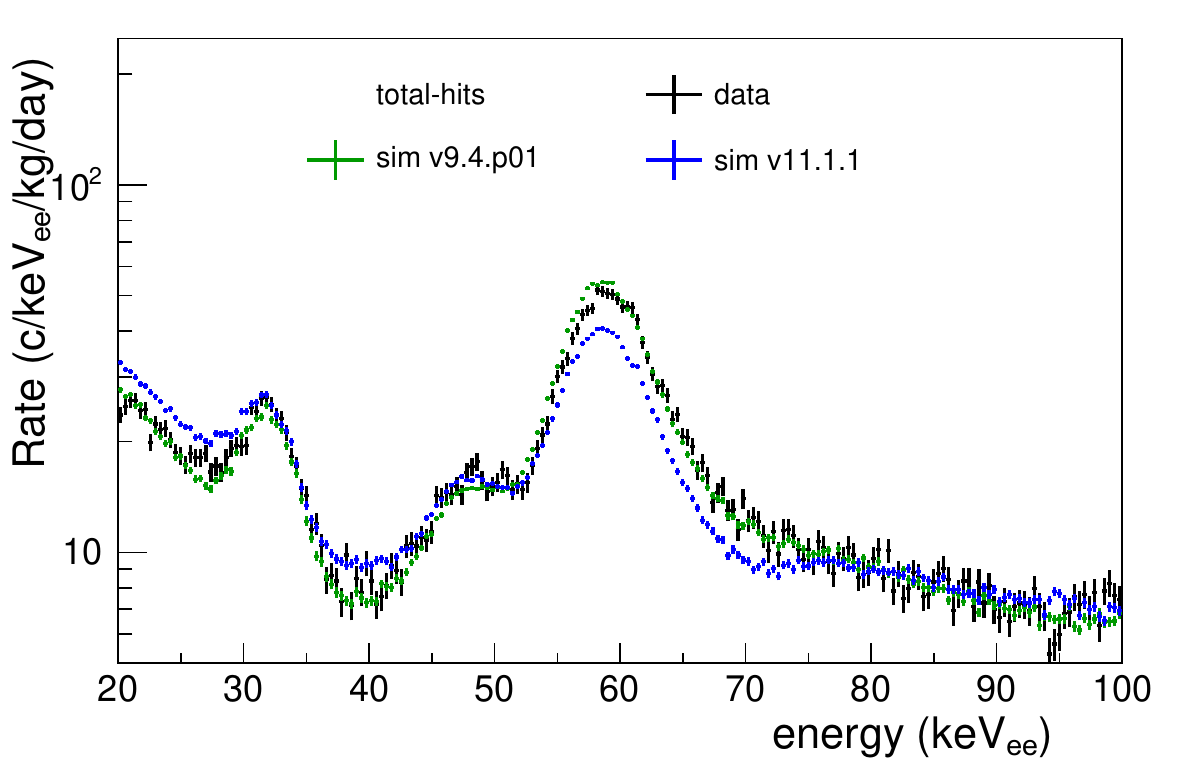}
\includegraphics[width=0.49\textwidth]{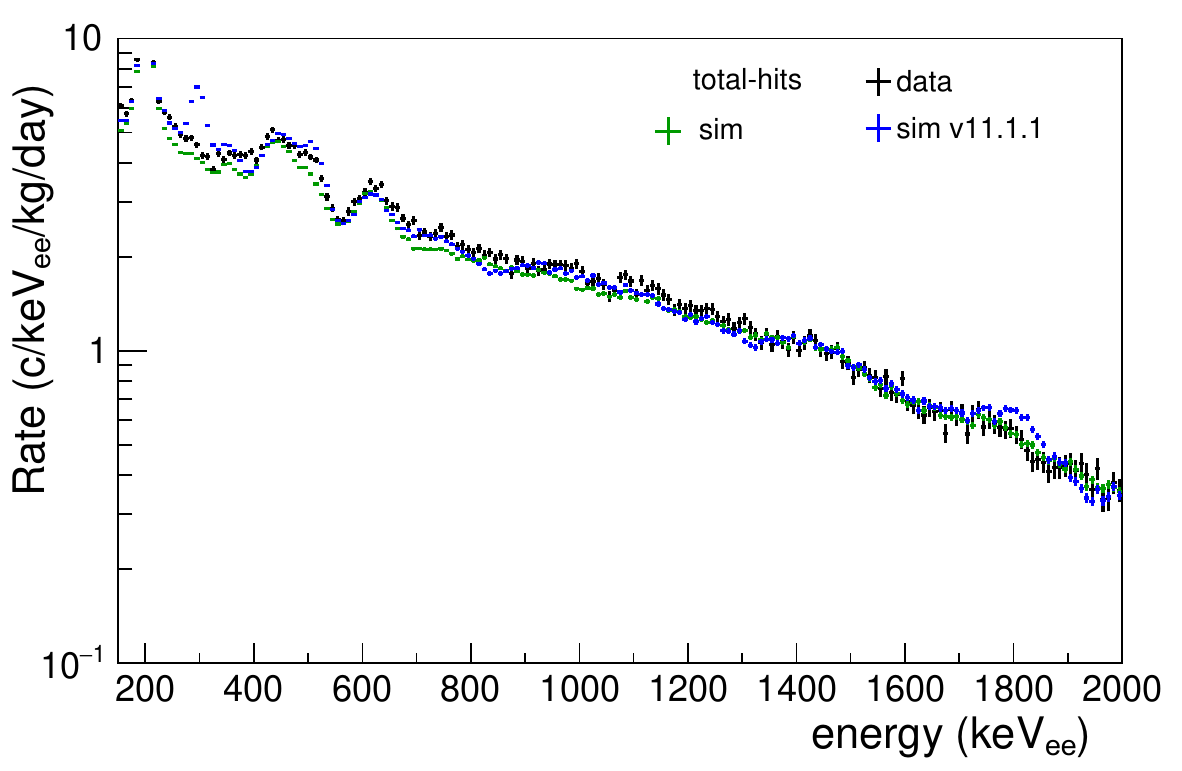}
\caption{\label{fig:compareversioncondatos} Comparison between neutron calibration averaged rate (black) and simulation results using Geant4 v9.4.p01 (green) and v11.1.1 (blue). The left panel shows the medium-energy region, while the right panel displays the high-energy region. The ANAIS(1) QF${_\textnormal{Na}}$ and QF${_\textnormal{I}}$=0.06 have been applied in both simulations, although in these regions the QF impact is expected to be minimal. In these plots, the capture cross section for the production of $^{128}$I has already been corrected (see Appendix\,\ref{app:I128prod} for further details). }
\end{center}
\end{figure}

Figure\,\ref{fig:compareversioncondatos} shows the comparison between the data and the simulations using the two Geant4
versions in the medium-energy (20--100)\,keV$_{\textnormal{ee}}$ and high-energy (200--2000)\,keV$_{\textnormal{ee}}$ regions. Data below 20\,keV$_{\textnormal{ee}}$ have been excluded
because within this range the choice of the QF model plays a significant role. 
It can be concluded that the simulated 57\,keV inelastic peak is not compatible with the ANAIS-112 data when using Geant4 v11.1.1, while it is properly reproduced when using v9.4.p01 version. In addition, the 295\,keV peak predicted by the v11.1.1 version is clearly incompatible with the ANAIS-112 data. This line corresponds to the deexcitation of an state of $^{127}$I, which, according to evaluated nuclear data, should not be populated by neutron inelastic scattering\,\cite{AUBLE197277}. The elastic scattering region is also clearly overestimated by the v11.1 simulation, although effects on the QF modelling can still be relevant in this energy range, and then, it will be further analyzed in following sections. The rest of the spectrum is well described by both simulations, 
after applying the correction to the neutron capture
cross-section for \textsuperscript{128}I production, which will be discussed in Appendix\,\ref{app:I128prod}.

Although the most recent versions of Geant4 are typically expected to include updates on nuclear data, they do
not necessarily guarantee a more accurate description of the neutron interactions in NaI(Tl).
Moreover, NaI(Tl) is not
a commonly studied target in neutron applications, which may explain why these updates have not been extensively validated by the scientific community. In light of the above, 
the G4NDL3.14 library has been used in this work to describe neutron physics if it is not otherwise stated.  

\begin{figure}[t!]
    \centering   
    {\includegraphics[width=0.45\textwidth]{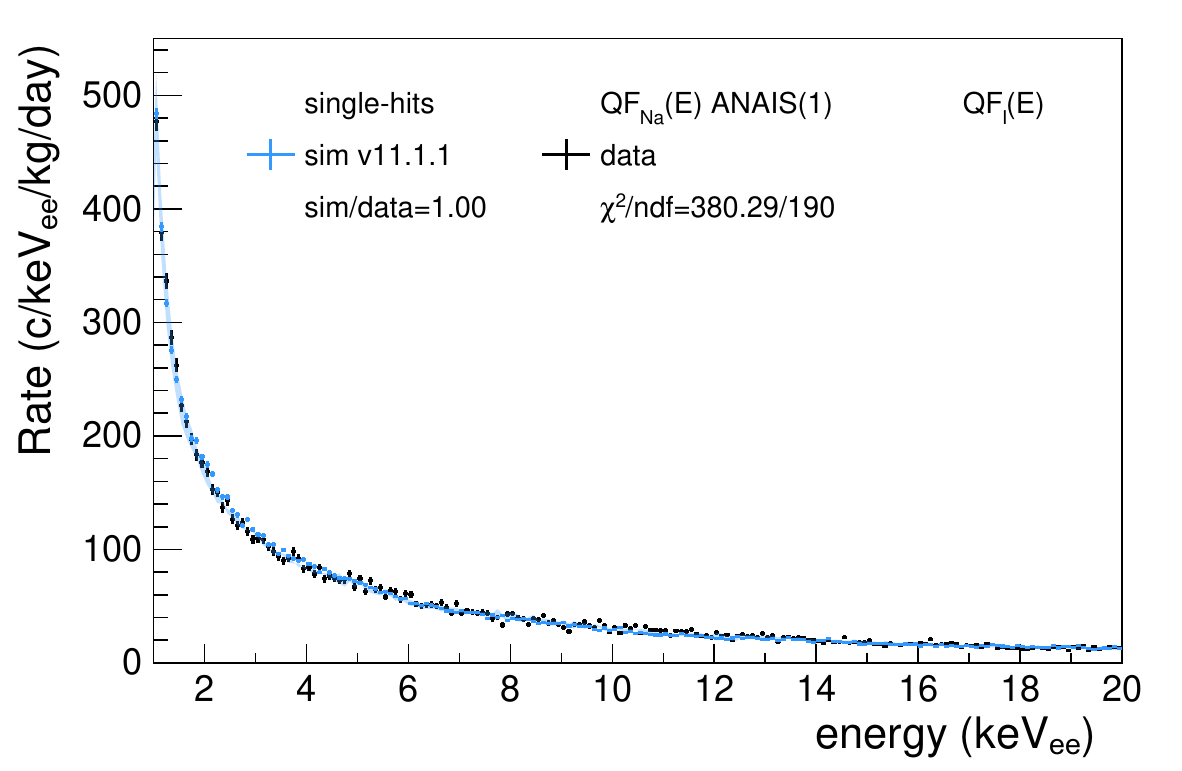}}
    {\includegraphics[width=0.45\textwidth]{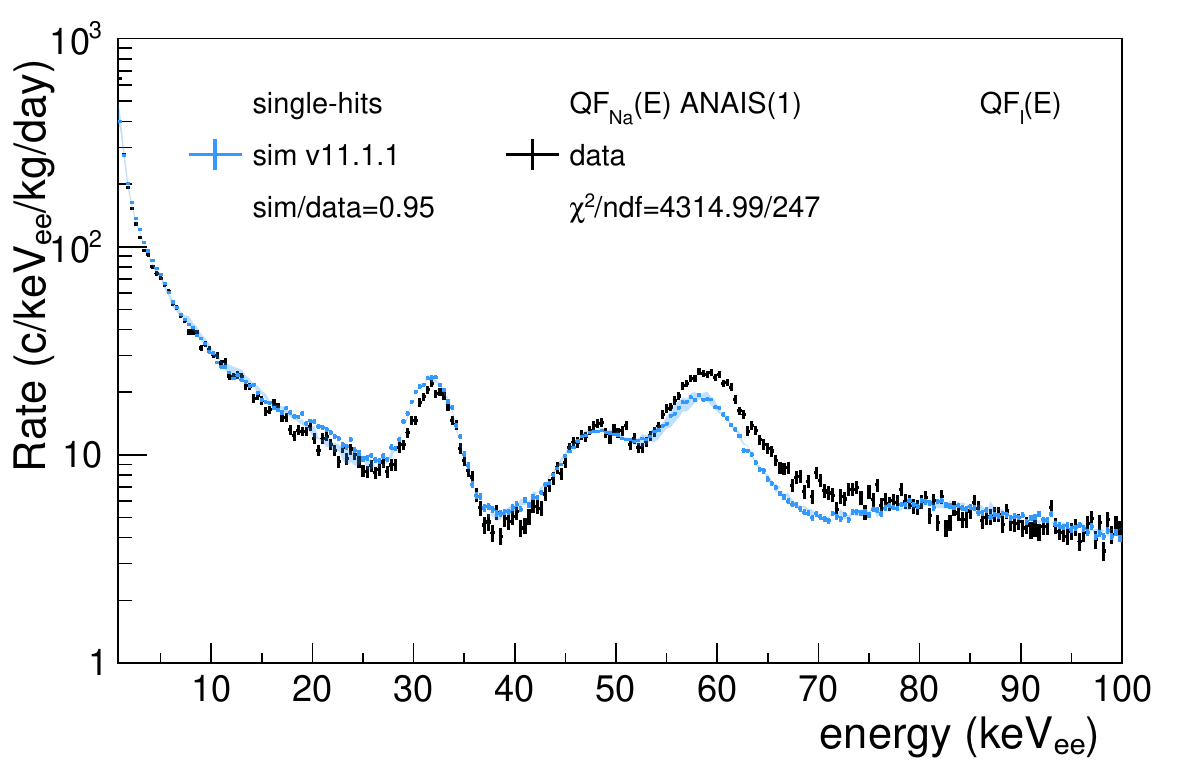}}
    {\includegraphics[width=0.45\textwidth]{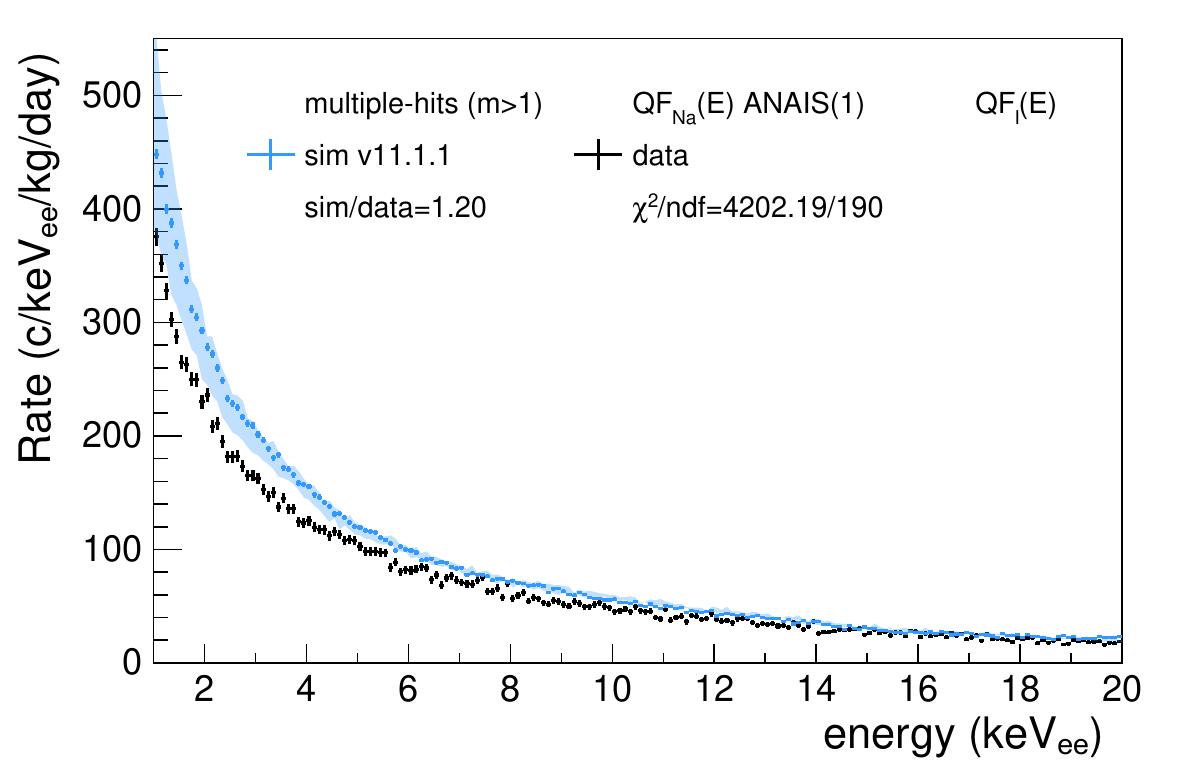}}
    {\includegraphics[width=0.45\textwidth]{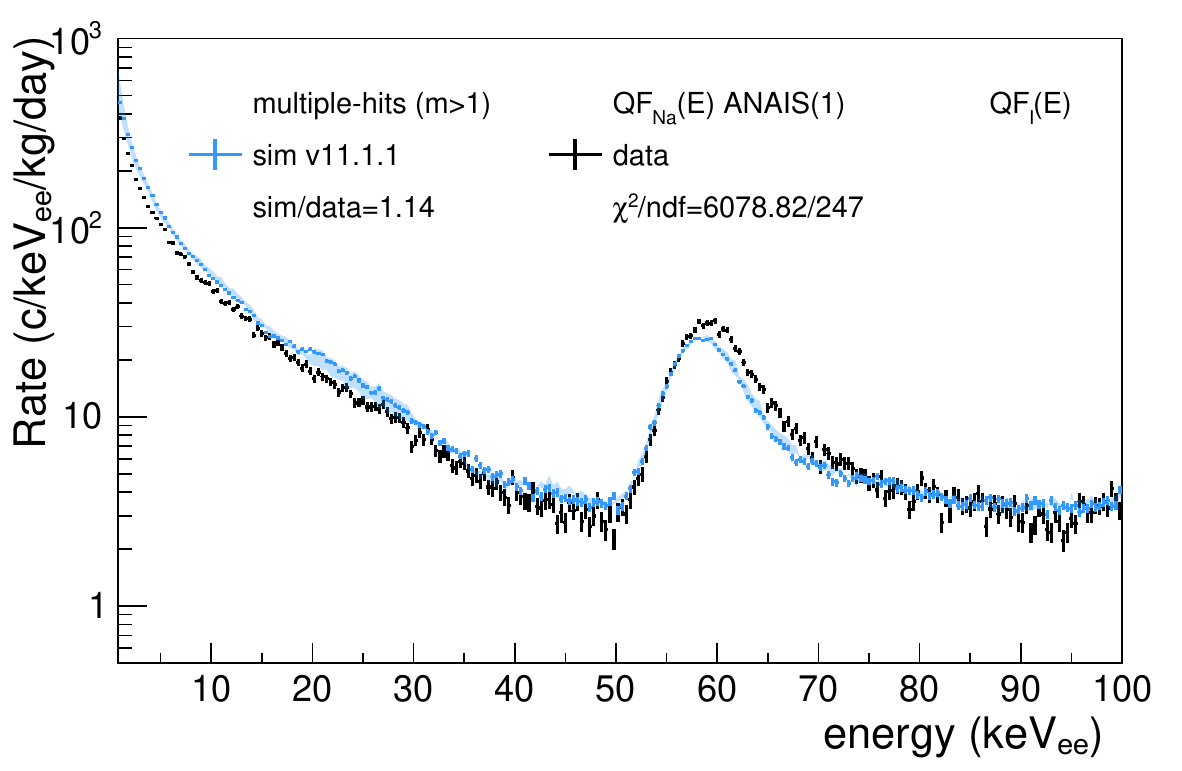}}
    {\includegraphics[width=0.45\textwidth]{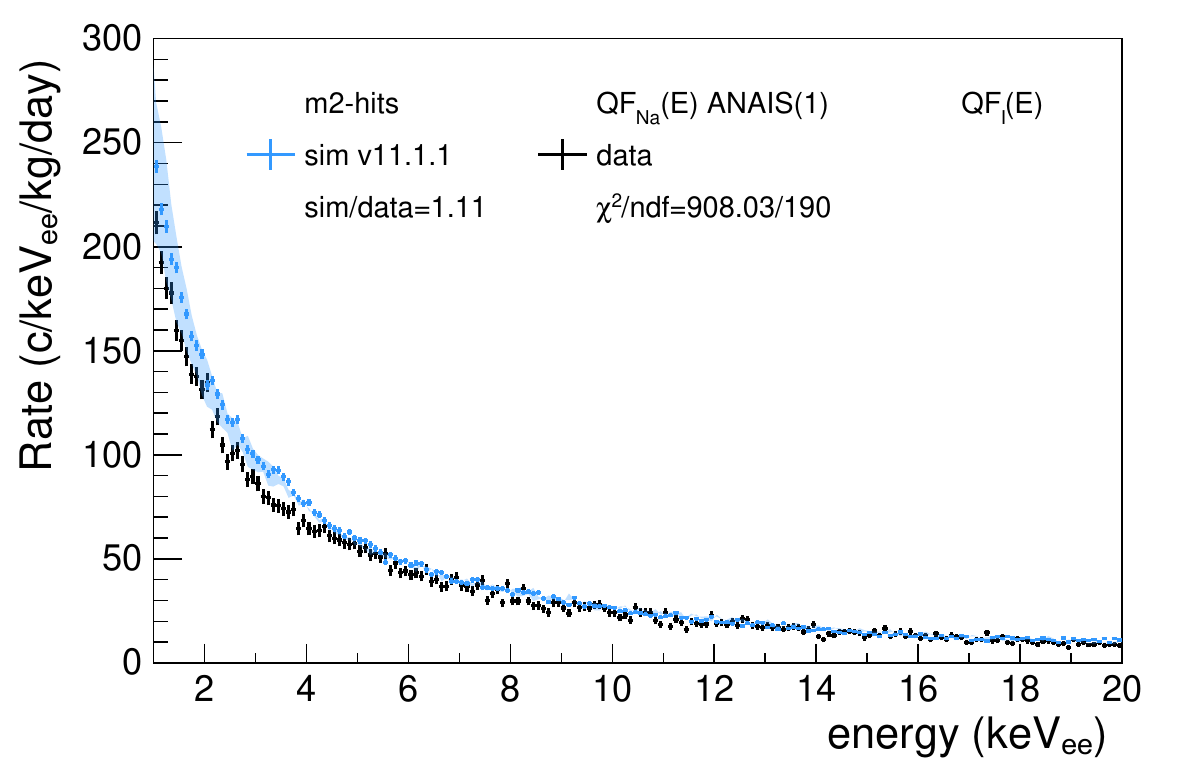}}
    {\includegraphics[width=0.45\textwidth]{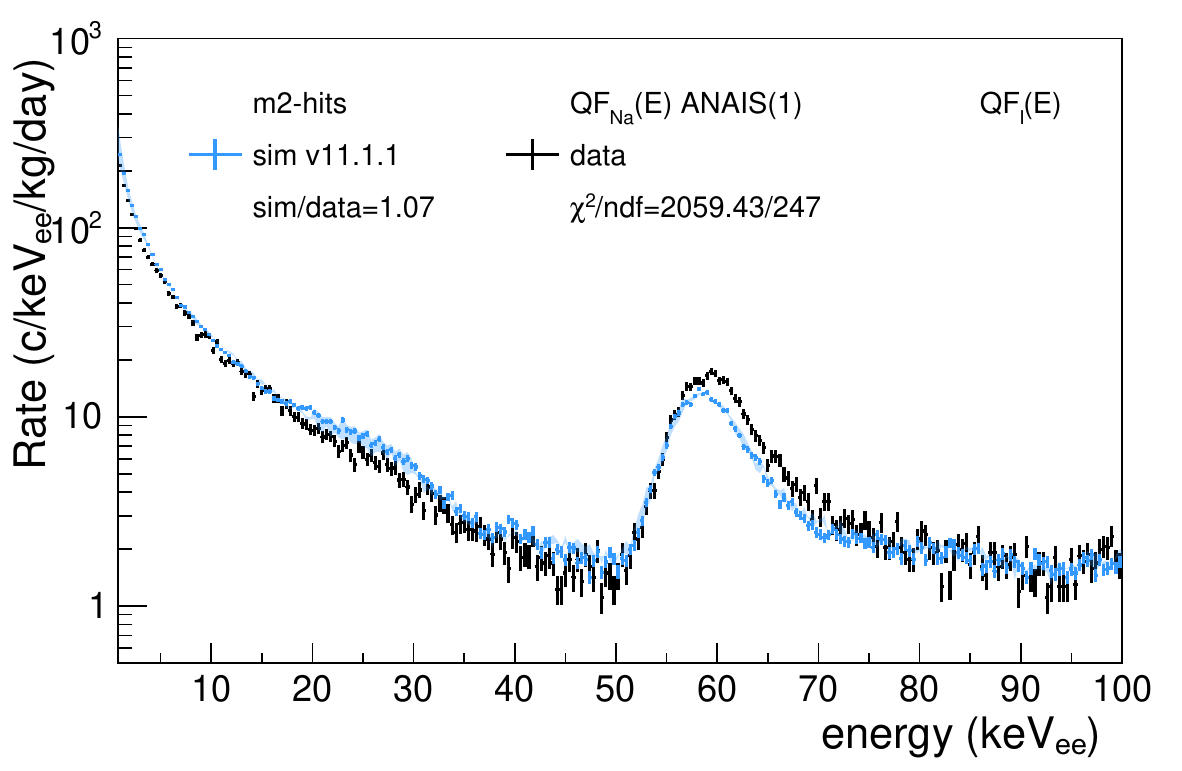}}
    \caption{Comparison between the averaged energy spectra measured in the west-face neutron calibration (black) and the corresponding simulations using Geant4 v11.1.1 (blue), using ANAIS(1)--Lindhard  QF\textsubscript{Na} and the energy-dependent QF\textsubscript{I} 
   for single-hit (upper panels), multiple-hit (middle panels) and double-hit events (lower panels). The 1$\sigma$ uncertainty bands are plotted.  
   } \label{fig:figurafina_v11} 
\end{figure}

Figure\,\ref{fig:figurafina_v11} shows the comparison between data and simulation using Geant4 v11.1.1 for the preferred QF models (see Section\,\ref{sec:QFbest}), to be compared with Figure\,\ref{fig:figurafinal} where Geant4 v9.4.p01 was used, which supports a good agreement in the NR-dominated region for both versions. Therefore, the QF-related conclusions presented in this paper are not affected by the choice of the Geant4 version. Moreover, the elastic cross-sections for Na and I nuclei implemented in Geant4 show higher consistency among versions than inelastic or capture ones, which makes the methodology followed in our work more reliable. 

\section{Data-driven adjustment of the \textsuperscript{128}I neutron capture cross-section}
\label{app:I128prod}

\begin{figure}[t!]
\begin{center}
\includegraphics[width=0.49\textwidth]{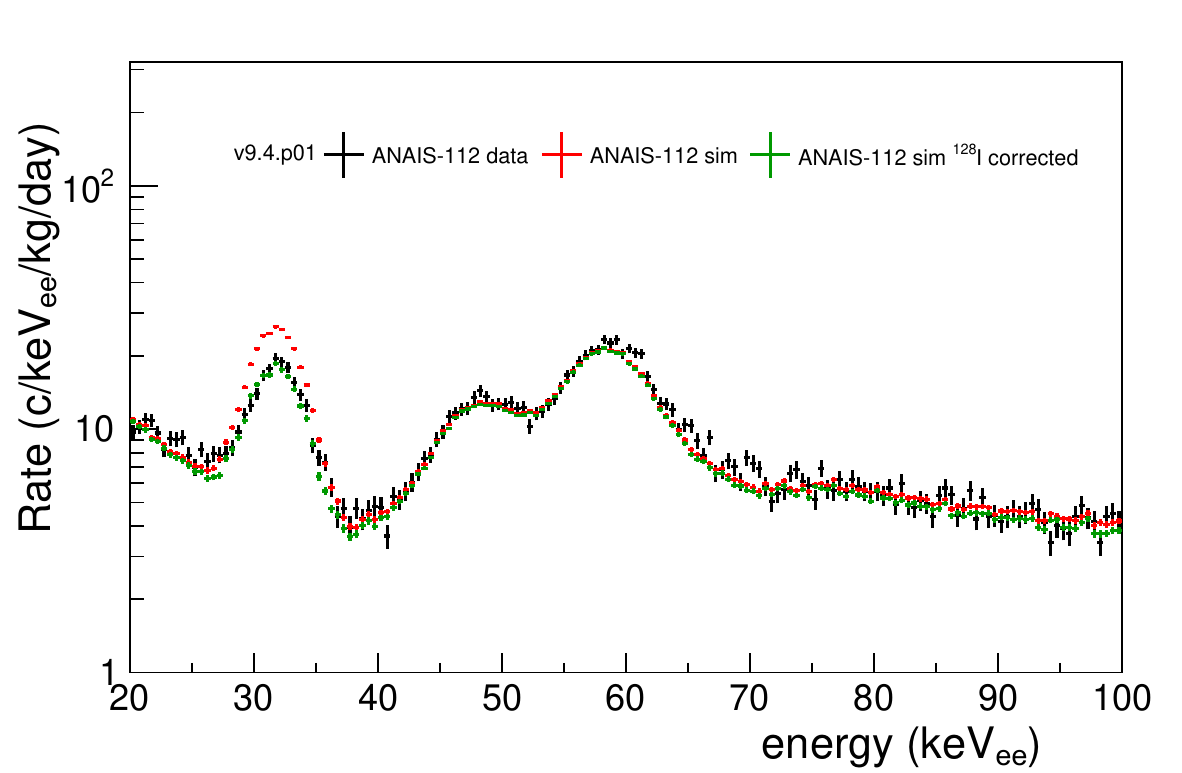}
\includegraphics[width=0.49\textwidth]{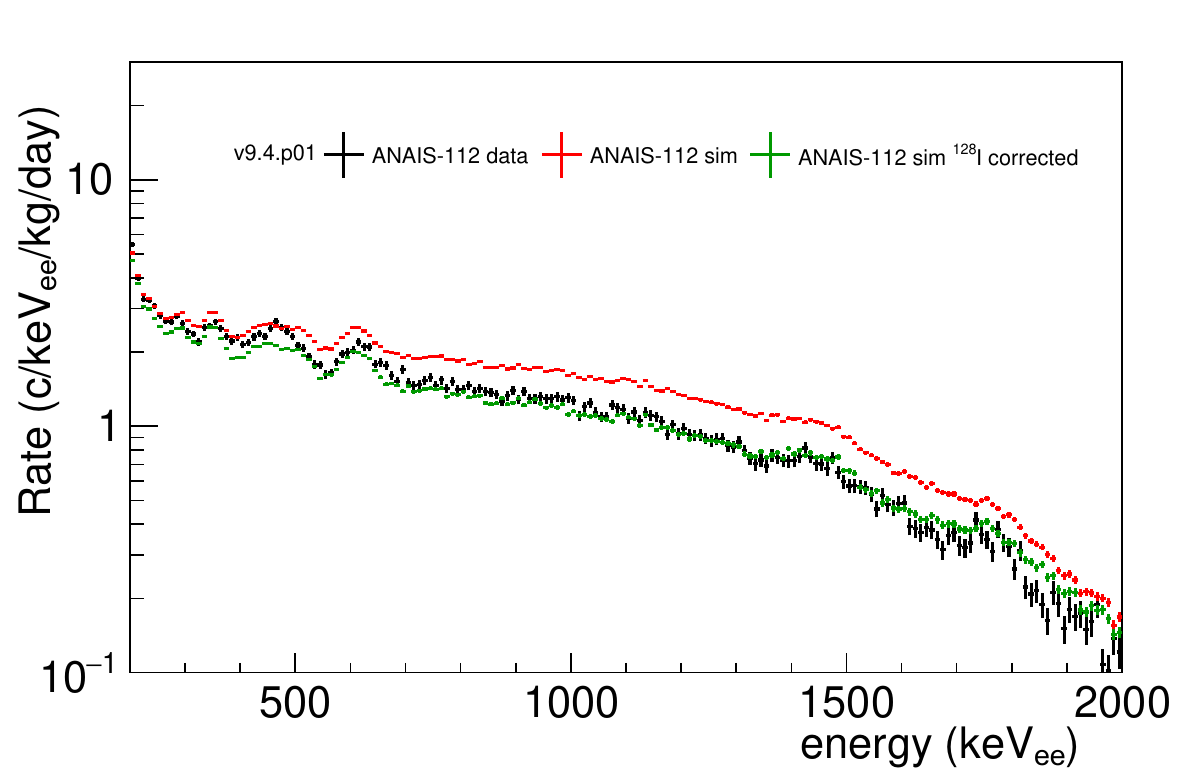}
\caption{\label{fig:resultadosmodificari128}  Comparison between neutron calibration averaged rate (black) and simulation results using version v9.4.p01 before (red) and after (green) applying the $^{128}$I contribution adjustment referred to in the text. Data and simulation correspond to single-hit spectra. The ANAIS(1) QF${_\textnormal{Na}}$ and QF${_\textnormal{I}}$=0.06 have been applied. The left panel displays the medium-energy region, and the right panel, the high-energy region.}
\end{center}
\end{figure}

Comparison with data revealed a significant excess in the simulated event rate, not only around the 32\,keV$_{\textnormal{ee}}$ region but also above 1\,MeV$_{\textnormal{ee}}$. This excess was consistently observed across all detectors, for all the source positions, and for both Geant4 versions, but only in the single-hit spectrum. All features shown by this excess were compatible with the signatures corresponding to the decay of $^{128}$I. 

$^{128}$I decays via $\beta^-$ (93.1\%) to $^{128}$Xe and via EC or $\beta^+$ (6.9\%) to $^{128}$Te. The total decay energy for the $\beta^-$ channel is 2.14\,MeV, resulting in a characteristic continuous $\beta$ spectrum. In the case of EC decay, 
a distinct peak at 31.8~keV, corresponding to the K-shell binding energy of Te, is expected due to atomic de-excitation following the EC process. The observed discrepancy indicates an overestimation of
the neutron capture cross section for the production of $^{128}$I. While elastic cross-sections are more extensively validated, neutron capture measurements and their verification
remain challenging. Recent experimental results for this cross-section
in particular suggest lower values than previous estimates\,\cite{gandhi2021neutron}.

To accurately reproduce the ANAIS-112 data, the contribution of $^{128}$I has been adjusted. The adjustment is based on the spectral
shape of the energy deposited following the decay of $^{128}$I, which, due to its 24.99\,min
half-life, does not overlap with the prompt elastic or inelastic neutron scattering events that the same neutron can produce. A
fit restricted to the high-energy region (200--1600)\,keV$_{\textnormal{ee}}$ was performed using the RooFit tool\,\cite{verkerke2006roofit}, introducing a single free-floating parameter to account for the excess of $^{128}$I in
the simulation. This parameter was determined in a simultaneous fit to all nine detectors of ANAIS-112, since any misinterpretation of the capture cross-section should result
in a consistent correction across all evaluated data.
The $^{128}$I contribution is overestimated by (37.0~$\pm$~0.3)\% in v9.4.p01 and (20.9~$\pm$~0.4)\% in v11.1.1 according to the fit results. The agreement between the data and the simulation before and after applying the correction is shown in Figure\,\ref{fig:resultadosmodificari128} for v9.4.p01. 
The validity of the hypothesis is well supported by the good agreement in the 32\,keV\textsubscript{ee} peak. 

The correction factor applied to the simulation in this work does not provide information on the energy dependence of the cross-section,  
but it is a global scaling of the convolution of the capture cross-section and the $^{252}$Cf neutron energy distribution at the detectors position.

\newpage 

\bibliographystyle{JHEP} 

\bibliography{bibliografia}

\end{document}